\documentclass[a4paper,11pt]{article}

\usepackage[
  left=2.8cm,
  right=2.8cm,
  top=2.2cm,
  bottom=3.2cm
]{geometry}

\usepackage[T1]{fontenc}
\usepackage{amsmath,amssymb,amsthm}
\usepackage{xcolor}
\usepackage{libertinus}
\ifPDFTeX\usepackage{libertinust1math}\fi
\usepackage{microtype}
\usepackage{fancyhdr}
\usepackage{bbm}

\makeatletter
\renewcommand\section{\@startsection{section}{1}{\z@}
  {-2.6ex \@plus -.8ex \@minus -.4ex}
  {1ex \@plus .2ex}
  {\normalfont\large\bfseries}}
\renewcommand\subsection{\@startsection{subsection}{2}{\z@}
  {-2.1ex \@plus -.6ex \@minus -.3ex}
  {.8ex \@plus .2ex}
  {\normalfont\normalsize\bfseries}}
\renewcommand\paragraph{\@startsection{paragraph}{4}{\z@}
  {1.5ex \@plus .4ex \@minus .2ex}{-1em}
  {\normalfont\normalsize\bfseries}}

\def\s@author{}
\def\splitauthor@and#1\and#2{%
  \g@addto@macro\s@author{#1}%
  \ifx#2\@nil\else\g@addto@macro\s@author{\qquad}\expandafter\splitauthor@and\expandafter#2\fi
}

\def\email#1{\gdef\@email{#1}}
\def\@email{}
\def\s@email{}
\def\splitemail@and#1\and#2{%
  \g@addto@macro\s@email{\href{mailto:#1}{#1}}%
  \ifx#2\@nil\else\g@addto@macro\s@email{\qquad}\expandafter\splitemail@and\expandafter#2\fi
}

\def\address#1{\gdef\@address{#1}}
\def\@address{\@latex@error{No \noexpand\address given}\@ehc}

\renewcommand{\maketitle}{
\expandafter\splitauthor@and\@author\and\@nil
\expandafter\splitemail@and\@email\and\@nil
\begingroup
  \parindent\z@\parskip\z@\raggedright
  {\normalfont\fontsize{18}{22}\fontseries{sb}\selectfont\@title\par}
  \vspace{36pt}
  {\normalsize\s@author} \hfill {\small\@date} \par
  \vspace{15pt}
  {\normalfont\small\@address} \par
  \vspace{5pt}
  {\normalfont\footnotesize\hypersetup{urlcolor=emailblue}\s@email} \par
  \vspace{12pt}
\endgroup
}

\makeatother

\renewenvironment{abstract}{
  \normalfont\small
  \setlength{\parskip}{5pt}
  \textbf{\abstractname.}\enspace\ignorespaces
}{
  \par\vspace{8pt}
}

\usepackage{tikz}
\usepackage{tikz-cd}
\usetikzlibrary{arrows.meta}
\definecolor{boundaryblue}{RGB}{26,83,139}
\definecolor{supportorange}{RGB}{188,81,20}
\definecolor{atomgreen}{RGB}{38,116,91}
\definecolor{atomviolet}{RGB}{115,71,144}

\usepackage{float}
\definecolor{emailblue}{HTML}{20416E}
\newcommand{\tp}[1]{^{\otimes #1}}
\DeclareMathOperator{\id}{id}
\DeclareMathOperator{\supp}{supp}
\newcommand{\Ran}{\operatorname{Ran}}
\newcommand{\Cl}{\mathbb{C}}
\newcommand{\Rl}{\mathbb{R}}
\newcommand{\Nl}{\mathbb{N}}
\newcommand{\M}{\mathcal{M}}
\newcommand{\N}{\mathcal{N}}
\newcommand{\CE}{\mathcal{E}}
\newcommand{\CG}{\mathcal{G}}
\newcommand{\CK}{\mathcal{K}}
\newcommand{\CP}{\mathcal{P}}
\newcommand{\CC}{\mathcal{C}}
\newcommand{\Om}{\Omega}
\newcommand{\om}{\omega}
\newcommand{\la}{\lambda}
\newcommand{\eps}{\varepsilon}
\usepackage[
  font=small,
  labelfont=bf,
  labelsep=period
]{caption}

\newcommand{\theoremheading}[3]{\thmname{#1}\thmnumber{ #2}\thmnote{ \textup{(#3)}}}
\newtheoremstyle{plain}{6pt}{6pt}{\itshape}{}
  {\bfseries}{.}{.5em}{\theoremheading{#1}{#2}{#3}}
\newtheoremstyle{definition}{6pt}{6pt}{}{}
  {\bfseries}{.}{.5em}{\theoremheading{#1}{#2}{#3}}

\theoremstyle{plain}
\newtheorem{theorem}{Theorem}[section]
\newtheorem{lemma}[theorem]{Lemma}
\newtheorem{proposition}[theorem]{Proposition}
\newtheorem{corollary}[theorem]{Corollary}

\theoremstyle{definition}
\newtheorem{definition}[theorem]{Definition}
\newtheorem{example}[theorem]{Example}

\newtheorem{remark}[theorem]{Remark}

\numberwithin{equation}{section}

\usepackage{enumitem}
\setlist[enumerate]{topsep=0pt,partopsep=0pt,parsep=0pt}
\setlist[enumerate,1]{
  label=\alph*),
  ref=\alph*),
  leftmargin=*,
  itemsep=4pt
}

\newcommand{\dd}{\mathop{}\!\mathrm{d}}
\newcommand{\spt}{\operatorname{s}}
\newcommand{\ext}{\operatorname{ext}}
\newcommand{\Di}{\operatorname{Di}}
\newcommand{\Sn}{S_{\mathrm{n}}}
\newcommand{\distH}{d_{\mathrm H}}

\newcommand{\stp}{_{*,+}}
\newcommand{\sth}{_{*,\mathrm{h}}}
\newcommand{\1}{\mathbbm{1}}
\newcommand{\mathe}{\mathrm{e}}

\makeatletter
\def\abs{\@ifnextchar[\abs@size\abs@nosize}
\def\abs@size[#1]#2{\mathopen{#1\lvert}{#2}\mathclose{#1\rvert}}
\def\abs@nosize#1{\left\lvert{#1}\right\rvert}
\def\norm{\@ifnextchar[\norm@size\norm@nosize}
\def\norm@size[#1]#2{\mathopen{#1\lVert}{#2}\mathclose{#1\rVert}}
\def\norm@nosize#1{\left\lVert{#1}\right\rVert}
\makeatother

\usepackage[
  colorlinks=true,
  linkcolor=black!73,
  citecolor=supportorange,
  urlcolor=supportorange
]{hyperref}

\title{IRIS: State distinguishability on von Neumann algebras and axiomatic characterisations of relative entropy}

\author{Markus B. Fröb\and Gandalf Lechner}
\address{Department Mathematik, FAU Erlangen-Nürnberg, Cauerstraße 11, 91058 Erlangen, Germany}
\email{markus.froeb@fau.de\and gandalf.lechner@fau.de}

\date{2 December 2026}

\begin{document}

\maketitle

\begin{abstract}
IRIS, the intrinsic relative information of states on arbitrary von Neumann algebras, assigns to each pair of normal states a compact convex region in the plane, consisting of pairs of expectation values. These comparison regions lie in a common metric space, and the IRIS map gives a canonical geometric description of relative information through the attainable outcomes of binary tests. It therefore is a relative entropy/information function that depends only on its von Neumann algebra and is free of choices. It is shown that every state distinguishability measure that aligns with quantum hypothesis testing (satisfying four natural axioms: monotonicity in the comparison region, definiteness and finiteness, affinity under direct sums, and lower semicontinuity) is a scalar evaluation of IRIS. We classify all of them, including Araki's relative entropy. The resulting family turns out to consist exactly of the definite quantum $f$-divergences, and the precise connection between state distinguishability measures and relative modular theory is established.

Independently of IRIS and $f$-divergences, we also characterise Araki's relative entropy on arbitrary von Neumann algebras axiomatically, that is, by data processing, two asymptotic tensor-power conditions, and a binary normalisation.
\end{abstract}

\section{Introduction}

The description of any physical system, classical or quantum, relies on its \emph{observables} (describing physically interesting quantities like energy, momentum, spin, field strength, etc.) and its \emph{states} (the states in which the system is prepared, e.g. an electron beam, a thermal equilibrium state, vacuum, etc.). When allowing for uncertainty, a probabilistic description is required. A well-tested mathematical framework for this is to take the observables to form a unital ${}^*$-algebra $\M$ and the states to be positive normalised evaluation functionals $\om \colon \M\to\Cl$ on it, mapping observables to their statistical expectation values.

Adopting the physical topology of the states on~$\M$, we may take $\M$ to be a von Neumann algebra \cite{Araki:1999,CirelliGallone:1973,PeresTerno:2004}.
As only normal states give rise to ($\sigma$-additive) probability measures when composed with the spectral measure of an observable, we restrict our attention to normal states, i.e. states that are given by density matrices when realising $\M$ on a Hilbert space. In this very general setup, comprising observable algebras $\M$ from various areas of classical and quantum physics, a natural question is how to \emph{distinguish} two normal states $\om_1,\om_2$.

A physicist's answer to this question might be to measure observables $a_1,a_2,\ldots,a_n\in\M$ of interest, and regard $\om_1,\om_2$ as similar in case they have the same, or almost the same, expectation values $\om_1(a_j)\approx\om_2(a_j)$ for these observables. An information theorist's answer might be to consider the relative entropy (relative information) of the two states as a well-established distinguishability measure, quantifying the amount of surprise, or information gained, when $\om_1$ is expected but $\om_2$ is found. But, depending on background and purpose, other quantities such as total variation, Hellinger distance, etc., may also be suggested as good ways of quantifying state distinguishability. A mathematician's answer to this question, on the other hand, might be to point out that the normal states are elements of a normed space (the predual of $\M$), and hence the norm difference $\norm{\om_1-\om_2}$ is a mathematically natural distinguishability measure for $(\om_1,\om_2)$.

These opinions are all meaningful, all well motivated from different angles, and all quite different from each other. It seems that a definite answer to the question of how to distinguish states depends on choices.

In this article we want to get to the heart of the question of how to distinguish states, and study it through the expectation values attainable in binary tests with effects, encoded by the \emph{intrinsic relative information of states} (IRIS). This is the map $C^\M$ that maps a pair $(\om_1,\om_2)$ of normal states on a von Neumann algebra~$\M$ to its \emph{comparison region}
\begin{align}
  C^\M(\om_1,\om_2) \coloneq \{(\om_1(a),\om_2(a)) \colon a\in\M,\ 0\leq a\leq1\}.
\end{align}
Independently of $\M$, these regions lie in a common metric space $\CC$ which can be described in various equivalent ways, for instance by support curves or slope measures. In the setting of classical comparison of statistical experiments (commutative von Neumann algebras),~$\CC$ is well known \cite{Blackwell:1953,Strasser:1985,Torgersen:1991}. For quantum states on matrix algebras, the comparison region and its boundary curve also occur explicitly in Buscemi and Gour's more recent work on quantum relative Lorenz curves \cite{BuscemiGour:2017}.

A crucial feature of the comparison region is that it only contains \emph{relative} information about the underlying state pair, and no information about the individual states or the effects giving rise to the expectation values stored in it. As we shall explain, $C^\M$ should be viewed as the intrinsic relative information of states, or IRIS, because of its properties: It detects state equality and orthogonality, satisfies generalised versions of the data processing inequality, convexity, and martingale properties familiar from relative entropies and other divergences, and is jointly weakly lower semicontinuous when~$\CC$ is equipped with the Hausdorff metric (\hyperref[theorem:PropertiesOfIRIS]{Theorem~\ref*{theorem:PropertiesOfIRIS}}). We also show that $C^\M$ determines the underlying von Neumann algebra $\M$ up to Jordan-${}^*$-isomorphism by applying a result of Leung, Ng, and Wong \cite{LeungNgWong:2016} (\hyperref[prop:RecoveryFromComparisonRegions]{Proposition~\ref*{prop:RecoveryFromComparisonRegions}}).

A useful analogy to have in mind is given by entanglement theory, where (for bipartite pure states) the possibility of conversion by local operations and classical communication is governed by majorisation as the intrinsic structure \cite{Nielsen:1999}, and various different entanglement measures quantifying it exist \cite{Vidal:2000,HollandsSanders:2017}.

In our investigation of distinguishability, we define number-valued (allowing $+\infty$) \emph{state distinguishability measures}, characterised by a minimal list of four natural axioms (\hyperref[def:SDM]{Definition~\ref*{def:SDM}}). A crucial axiom on that list is that such a measure must be monotone in the comparison region. As we shall explain, this property is inevitable from the perspective of hypothesis testing. It has recently been suggested and analysed by Gour for matrix algebras in~\cite{Gour:2026}. We adopt this principle for arbitrary von Neumann algebras and classify the measures satisfying it together with our other axioms.

All of these number-valued divergences are nothing but scalar evaluations of IRIS, emphasising its canonical and universal structure. They can be classified by a family of measures on the half-line (\hyperref[theorem:RegionDivergenceRepresentation]{Theorem~\ref*{theorem:RegionDivergenceRepresentation}}), and turn out to coincide with the (definite) $f$-divergences, including the classical $f$-divergences in the commutative case \cite{AliSilvey:1966,Csiszar:1967}. This provides a new perspective on general (quantum) $f$-divergences, which have been the subject of intense study in various recent investigations. In particular, the $f$-divergences emerging from IRIS include the divergences studied by Hirche and Tomamichel for matrix algebras \cite{HircheTomamichel:2024}, and their recent generalisation to general von Neumann algebras in our previous work~\cite{CorreaDaSilvaFroebLechnerSangaletti:2026}. They contain all previously mentioned state distinguishability measures such as relative entropy, total variation (norm distance), Hellinger distance, etc., and their properties follow as a simple corollary of the properties of IRIS (\hyperref[theorem:StateDivergenceProperties]{Corollary~\ref*{theorem:StateDivergenceProperties}}).

It was shown recently that Araki's relative entropy \cite{Araki:1977} is an $f$-divergence, namely the one based on the information function $f(t)=t\log t$ \cite{CorreaDaSilvaFroebLechnerSangaletti:2026,KossmannSchwonnekLiuCheng:2026} by generalising Frenkel's formula \cite{Frenkel:2023}. In the case of approximately finite-dimensional von Neumann algebras, this was also shown by \cite{VanLuijkWilming:2026} and \cite{HiaiMosonyiTomamichel:2026}. We here clarify the connection between Petz divergences and $f$-divergences in more detail and show that the only members that lie in both families are combinations of relative entropy and its reverse. These measures are also distinguished by additivity over tensor products (Theorem~\ref{thm:PetzIntegralCoincidence}). Other divergences such as sandwiched Rényi divergences and in particular Uhlmann fidelity violate the crucial monotonicity axiom and are therefore not state distinguishability measures in our sense.

Motivated by these results, we also consider the question of how to characterise relative entropy axiomatically, independently of IRIS and state distinguishability measures, but proceeding directly from functionals on state pairs. Building on Matsumoto's reverse tests \cite{Matsumoto:2010}, the axiomatic approach of Wilming, Gallego, and Eisert \cite{WilmingGallegoEisert:2017}, and recent developments for von Neumann algebras \cite{Gao:2026}, we characterise Araki relative entropy by data processing, two asymptotic tensor-power conditions, and a binary normalisation. The two asymptotic conditions compare the distinguishability of a single state pair with its distinguishability per copy in repeated experiments. They also control the effect of perturbing the first state by an amount tending to zero as the number of copies increases. Our proof uses tests and reverse tests to obtain matching lower and upper bounds, which identify the divergence with Araki’s relative entropy.

In independent concurrent work, a closely related result has been obtained by Longo \cite{Longo:2026}. Our arguments, however, show that no separate continuity axiom is necessary (\hyperref[thm:RelativeEntropyCharacterization]{Theorem~\ref*{thm:RelativeEntropyCharacterization}}), and we give examples proving that our list of axioms is minimal.

The purpose of this paper is to clarify the essence of state distinguishability and give axiomatic characterisations of state distinguishability measures in general and relative entropy in particular. Applications of our results to concrete physical systems, in particular in quantum field theory, will be presented in subsequent work.

\medskip

This paper is organised as follows: In \hyperref[sec:StructureOfC]{Section~\ref*{sec:StructureOfC}}, we review the space $\CC$ of testing regions. We focus on its metric, convex, and order structure, recall parametrisations of $\CC$ in terms of support curves and slope measures, and describe relevant spaces of functionals on it. This material is independent of quantum physics or von Neumann algebras, and much of it is familiar in statistics and related communities. As it is less commonly used in mathematical physics and operator algebras, we give details and make the translations explicit. Some of the proofs are moved to the appendices.

In \hyperref[sec:IntrinsicRelativeInformation]{Section~\ref*{sec:IntrinsicRelativeInformation}}, we introduce and discuss the intrinsic relative information of states (IRIS) and explain which state comparison parameters it contains and which it does not contain (for example, Uhlmann's root fidelity). The central results in this section are \hyperref[theorem:PropertiesOfIRIS]{Theorem~\ref*{theorem:PropertiesOfIRIS}} about the properties of IRIS and \hyperref[prop:RecoveryFromComparisonRegions]{Proposition~\ref*{prop:RecoveryFromComparisonRegions}} about the characterisation of $\M$ by $C^\M$.

\hyperref[sec:DivergencesAndRelativeEntropy]{Section~\ref*{sec:DivergencesAndRelativeEntropy}} introduces state distinguishability measures axiomatically (\hyperref[def:SDM]{Definition~\ref*{def:SDM}}) and classifies them (\hyperref[theorem:RegionDivergenceRepresentation]{Theorem~\ref*{theorem:RegionDivergenceRepresentation}}). We explain how these measures include familiar objects and how they can be expressed as integrals over hockeystick divergences, linking to our previous work \cite{CorreaDaSilvaFroebLechnerSangaletti:2026}. Theorem~\ref{thm:PetzIntegralCoincidence} explains the overlap between state distinguishability measures and relative modular theory, which consists precisely of combinations of relative entropy and its reverse.

In \hyperref[sec:RegionIndependentCharacterization]{Section~\ref*{sec:RegionIndependentCharacterization}}, we consider the axiomatic characterisation of relative entropy, independently of the previous material. The central result is \hyperref[thm:RelativeEntropyCharacterization]{Theorem~\ref*{thm:RelativeEntropyCharacterization}}, which we prove by constructing asymptotic tests and reverse tests that bound the candidate functional from below and above by Araki relative entropy. The construction uses relative modular operators and a zero--one law for hockeystick divergences of tensor powers to obtain the required testing and approximation bounds on arbitrary von Neumann algebras. Data processing and the two asymptotic tensor-power conditions then identify the functional, with its scale fixed by a single binary normalisation and without a separate continuity axiom.

\section{The space of comparison regions}
\label{sec:StructureOfC}

As explained in the introduction, we will be concerned with comparison regions of pairs of normal states on von Neumann algebras. In this section, we consider the family $\CC$ of all such regions, independently of von Neumann algebras and states, and explore its structure. It turns out that $\CC$ is a compact convex metric space and a complete lattice, and we review convenient descriptions of this space in terms of support curves and slope measures. Much of this is known, and we refer to \cite[Chapter~3]{Strasser:1985}, \cite[Chapter~10]{Torgersen:1991} for the statistical background on comparing binary experiments, and \cite[\S\S~1.7--1.8]{Schneider:2014} for the convex-geometric background. We then in particular identify the extreme points of $\CC$ and its continuous affine functionals. All these structures are important in our later discussion of state distinguishability measures.

\begin{definition}[Comparison regions]\label{def:ComparisonRegion}
A \emph{comparison region} is a subset $C\subseteq[0,1]^2$ that is compact, convex, contains $(0,0)$, and is \emph{centrally symmetric}, namely invariant under the reflection $(x,y)\mapsto(1-x,1-y)$ on $\Rl^2$. The family of all comparison regions is denoted $\CC$.
\end{definition}

\begin{figure}[htbp]
\centering
\begin{tikzpicture}[x=2.9cm,y=2.9cm,>=Stealth,
 region/.style={draw=boundaryblue,fill=boundaryblue!9,line width=.8pt},
 every node/.style={font=\small}]
 \pgfmathsetmacro{\flatR}{.18}
 \def\TestingRegionPath{(0,0)
   -- (\flatR,0)
   -- plot[domain=0:1,samples=257]
      ({\flatR+(1-\flatR)*\x},{.5*\x+.5*\x^12})
   -- ({1-\flatR},1)
   -- plot[domain=0:1,samples=257]
      ({(1-\flatR)*(1-\x)},{1-.5*\x-.5*\x^12})
   -- cycle}
 \def\RegionAxes{
   \draw[->,thin] (0,0)--(1.12,0);
   \draw[->,thin] (0,0)--(0,1.12);
   \node[below left,inner sep=2pt] at (0,0) {$0$};
   \draw[thin] (1,.012)--(1,-.012) node[below] {$1$};
   \draw[thin] (.012,1)--(-.012,1) node[left] {$1$};}
 \begin{scope}
   \draw[gray!25,line width=.4pt] (0,1)--(1,1)--(1,0);
   \path[region] \TestingRegionPath;
   \RegionAxes
 \end{scope}
 \begin{scope}[xshift=3.86cm]
   \draw[gray!25,line width=.4pt] (0,1)--(1,1)--(1,0);
   \path[region]
     (0,0)--(.70,.12)--(1,1)--(.30,.88)--cycle;
   \RegionAxes
 \end{scope}
 \begin{scope}[xshift=7.72cm]
   \draw[gray!25,line width=.4pt] (0,1)--(1,1)--(1,0);
   \draw[boundaryblue,line width=1pt] (0,0)--(1,1);
   \RegionAxes
 \end{scope}
 \begin{scope}[xshift=11.58cm]
   \path[region] (0,0) rectangle (1,1);
   \RegionAxes
 \end{scope}
\end{tikzpicture}
\caption{\small Four elements of $\CC$: a) a region with a curved boundary, b) a parallelogram, c) the diagonal $\Di$ of the unit square, d) the full unit square $[0,1]^2$.}
\label{fig:FourElementsOfComparisonRegionSpace}
\end{figure}
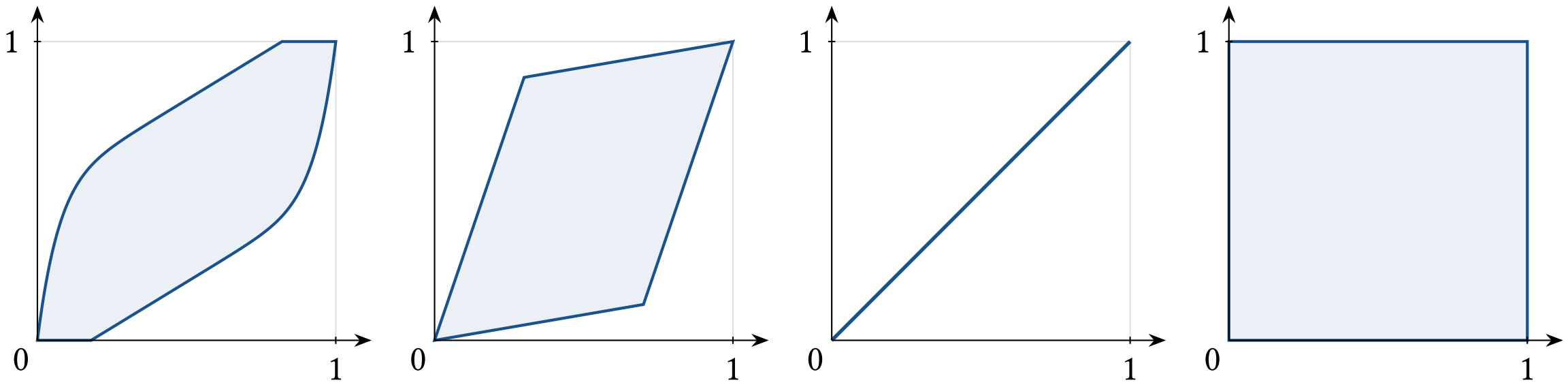

Note that the diagonal $\Di\coloneq \{(x,x) \colon 0\leq x\leq1\}$ of the square $[0,1]^2$ is contained in every $C\in\CC$. The reflection $(x,y)\mapsto(y,x)$ induces a non-trivial involution on $\CC$, i.e. $C\in\CC$ does not have to be invariant under reflection at the diagonal.

\subsection{Convex, metric, and order structure}

Given two comparison regions $C_0,C_1\in\CC$ and a parameter $0\leq\la\leq1$, their Minkowski convex combination
  \begin{align}
  C_\la\coloneq \la C_1+(1-\la)C_0
  =
  \{\la z_1+(1-\la)z_0 \colon z_0\in C_0,\ z_1\in C_1\}
  \label{eq:MinkowskiConvexCombination}
  \end{align}
is also an element of $\CC$: One directly sees $(0,0)\in C_\la\subset[0,1]^2$ and central symmetry of $C_\la$. Minkowski convex combinations of convex sets are convex, and compactness of $C_\la$ follows by continuity of the vector space operations.

Recall that the Hausdorff metric $\distH$ on the set of non-empty compact subsets of $\Rl^2$ is
\begin{align}
  \distH(X,Y) \coloneq \max\left\{ \sup_{x\in X} d(x,Y), \,\sup_{y\in Y} d(y,X) \right\},
\end{align}
where $d$ is the Euclidean metric on $\Rl^2$. We will use the following facts \cite[Sect.~1.8]{Schneider:2014}: The set $\CK$ of all non-empty compact convex subsets of $\Rl^2$ is a complete proper metric space with the Hausdorff metric, so its compact subsets are precisely its bounded closed subsets. The Hausdorff metric is compatible with Minkowski convex combinations in the sense that
\begin{align}\label{eq:dHAndConvexity}
  \distH(X+X',Y+Y') &\leq \distH(X,Y) + \distH(X',Y'), \quad \distH(cX,cY) = c \distH(X,Y), \quad c\geq0.
\end{align}
Hence $\CK$ can be regarded as an abstract convex metric space, i.e. a metric space in which one can form abstract convex combinations and the above compatibility holds \cite{CapraroFritz:2013}.

In the following proposition, we make use of the parallelograms in $\CC$. Given $v\in[0,1]^2$, they are defined as
\begin{align}\label{eq:Pv}
    P_v\coloneq [(0,0),v]+[(0,0),(1,1)-v]
    =\operatorname{conv}\{(0,0),v,(1,1),(1,1)-v\},
\end{align}
where $[u,w]=\{\la u+(1-\la)w\colon 0\leq\la\leq1\}$ denotes the straight line segment between two points $u,w\in\Rl^2$. The parallelogram $P_v$ is depicted in \hyperref[fig:FourElementsOfComparisonRegionSpace]{Figure~\ref*{fig:FourElementsOfComparisonRegionSpace}}\,b), with $v$ the vertex in the lower right. Panels~c) and d) show the special cases $P_{(0,0)}=\Di$ and $P_{(1,0)}=[0,1]^2$, respectively.

\begin{proposition}[The space of comparison regions as a compact convex space]
  \leavevmode
\label{proposition:CompactnessAndExtremeComparisonRegions}
\begin{enumerate}
\item\label{item:CompactConvexSpaceOfComparisonRegions}
  The family $\CC$, equipped with Minkowski convex combinations and the Hausdorff metric, is a convex compact metric space, called the \emph{space of comparison regions}.
\item\label{item:ExtremeComparisonRegionsAreParallelograms}
  The extreme points of $\CC$ are
  \begin{align}
    \label{eq:ExtremeComparisonRegionParallelograms}
    \ext\CC = \{P_v \colon v \in [0,1]^2\},
  \end{align}
  and the set $\ext\CC$ is compact.
\end{enumerate}
\end{proposition}
\begin{proof}
\ref{item:CompactConvexSpaceOfComparisonRegions} The set $\CC$ is a bounded subset of $\CK$ because every $C\in\CC$ is contained in the unit square. For closedness, let $(C_n)_n\subset\CC$ be a sequence converging to $C\in\CK$ in the Hausdorff metric. Then $(0,0)\in C\subseteq[0,1]^2$ by known properties of the Hausdorff metric \cite[Thm.~1.8.8]{Schneider:2014}. The limit set~$C$ is also centrally symmetric because the reflection $(x,y)\mapsto(1-x,1-y)$ is an isometry on $\Rl^2$ and therefore induces an isometry on $\CK$. Thus $C\in\CC$, i.e. $\CC$ is compact. The compatibility \eqref{eq:dHAndConvexity} between the metric and convex structures holds on $\CK$, so in particular on $\CC$.

\ref{item:ExtremeComparisonRegionsAreParallelograms} This statement can be proven directly, but it will be more convenient to give the proof a bit later when we have a more concrete description of $\CC$ available (Theorem~\ref{theorem:GeometricBijections}~\ref{item:ExtremeMeasuresAndSupportCurves}).
\end{proof}

The Krein--Milman theorem \cite[Thm.~3.23]{Rudin:1991} states that $\CC=\overline{\text{conv}}(\ext\CC)$, so every $C\in\CC$ is a Hausdorff limit of convex combinations of parallelograms. However, this decomposition is typically not unique. For example, $\frac12 P_{(\frac12,0)}+\frac12 P_{(0,\frac12)}=\frac14 P_{(1,0)}+\frac34 P_{(\frac13,\frac23)}$.

\medskip

Besides its metric and affine structure, $\CC$ carries also the partial order of set inclusion.

\begin{lemma}[Order and lattice structure of $\CC$]
\label{lemma:ComparisonRegionContainment}
$\CC$ is a complete bounded lattice with least element $\Di$ and greatest element $[0,1]^2$. Join and meet of any nonempty family $(C_i)_{i\in I}\subset\CC$ are
\begin{align}
 \bigwedge_{i\in I}C_i
 &=\bigcap_{i\in I}C_i,
 &\bigvee_{i\in I}C_i
   &=\overline{\operatorname{conv}}\left(\bigcup_{i\in I}C_i\right),
 \label{eq:ComparisonRegionLatticeOperations}
\end{align}
\end{lemma}
\begin{proof}
Nonempty intersections and closed convex hulls of nonempty unions preserve the defining properties of $\CC$, hence they agree with the lattice-theoretic infimum and supremum in $\CC$. It is clear that the least and greatest elements of $\CC$ are $\Di$ and $[0,1]^2$, respectively.
\end{proof}

\subsection{Parametrisations of \texorpdfstring{$\CC$}{C}}

\begin{figure}[htbp]
\centering
\begin{tikzpicture}[x=3.35cm,y=3.35cm,>=Stealth,
 region/.style={draw=boundaryblue,fill=boundaryblue!9,line width=.8pt},
 guide/.style={densely dashed,line width=.4pt},
 every node/.style={font=\small}]
 \pgfmathsetmacro{\flatR}{.18}
 \def\TestingRegionPath{(0,0)
   -- (\flatR,0)
   -- plot[domain=0:1,samples=257]
      ({\flatR+(1-\flatR)*\x},{.5*\x+.5*\x^12})
   -- ({1-\flatR},1)
   -- plot[domain=0:1,samples=257]
      ({(1-\flatR)*(1-\x)},{1-.5*\x-.5*\x^12})
   -- cycle}
 \def\RegionAxes{
   \draw[->,thin] (0,0)--(1.12,0);
   \draw[->,thin] (0,0)--(0,1.12);
   \node[below left,inner sep=2pt] at (0,0) {$0$};
   \draw[thin] (1,.012)--(1,-.012) node[below] {$1$};
   \draw[thin] (.012,1)--(-.012,1) node[left] {$1$};}
 \begin{scope}
   \draw[gray!25,line width=.4pt] (0,1)--(1,1)--(1,0);
   \path[region] \TestingRegionPath;
   \RegionAxes
   \draw[supportorange,line width=1.4pt]
     (0,0)--(\flatR,0)
     -- plot[domain=0:1,samples=257]
        ({\flatR+(1-\flatR)*\x},{.5*\x+.5*\x^12});
   \node[text=boundaryblue] at (.40,.60) {$C$};
   \node[text=supportorange] at (.66,.17) {$L_C$};
   \node[below,inner sep=2pt] at (1.12,-.02) {$x$};
   \node[left,inner sep=2pt] at (-.02,1.12) {$y$};
 \end{scope}
 \begin{scope}[xshift=5.05cm]
   \draw[gray!25,line width=.4pt] (0,1)--(1,1)--(1,0);
   \path[region] \TestingRegionPath;
   \RegionAxes
   \node[text=boundaryblue] at (.40,.60) {$C$};
   \foreach \tt/\idx/\clr/\row in
     {.5/1/supportorange/-.18,1/2/atomgreen/-.36,1.5/3/atomviolet/-.54}{
     \pgfmathsetmacro{\uu}{(((1-\flatR)/\tt-.5)/6)^(1/11)}
     \pgfmathsetmacro{\xx}{\flatR+(1-\flatR)*\uu}
     \pgfmathsetmacro{\yy}{.5*\uu+.5*\uu^12}
     \pgfmathsetmacro{\ee}{\xx-\tt*\yy}
     \draw[\clr,line width=.85pt]
       ({\ee-.025},{-.025/\tt})--(1.08,{(1.08-\ee)/\tt})
       node[right,inner sep=2pt] {$\ell_{t_{\idx}}$};
     \fill[\clr] (\xx,\yy) circle[radius=1.2pt];
     \fill[\clr] (\ee,0) circle[radius=1.2pt];
     \draw[guide,\clr!60] (\ee,0)--(\ee,\row);
     \draw[\clr,<->,line width=.75pt] (0,\row)--(\ee,\row)
       node[right,inner sep=3pt] {$E_C(t_{\idx})$};
   }
 \end{scope}
 \begin{scope}[xshift=10.50cm,x=2.0cm]
   \draw[->,thin] (0,0)--(1.90,0) node[right,inner sep=2pt] {$t$};
   \draw[->,thin] (0,0)--(0,1.10);
   \node[below left,inner sep=2pt] at (0,0) {$0$};
   \draw[thin] (.02,1)--(-.02,1) node[left] {$1$};
   \draw[gray!35,guide] (0,1)--(1.84,1);
   \draw[boundaryblue,line width=1pt]
     (0,0)--({(1-\flatR)/6.5},0)
     -- plot[domain=1:0,samples=401]
        ({(1-\flatR)/(.5+6*\x^11)},{1-.5*\x-.5*\x^12})
     --(1.84,1);
   \foreach \tt/\idx/\clr in
     {.5/1/supportorange,1/2/atomgreen,1.5/3/atomviolet}{
     \pgfmathsetmacro{\uu}{(((1-\flatR)/\tt-.5)/6)^(1/11)}
     \pgfmathsetmacro{\ff}{1-.5*\uu-.5*\uu^12}
     \draw[guide,\clr!65] (\tt,0)--(\tt,\ff);
     \fill[\clr] (\tt,\ff) circle[radius=1.3pt];
     \draw[thin,\clr] (\tt,.012)--(\tt,-.012)
       node[below,text=\clr] {$t_{\idx}$};
   }
   \node[font=\small,align=center] at (.90,-.36)
     {$\mu_C([0,t])=1+E'_{C,+}(t)$};
 \end{scope}
\end{tikzpicture}
\caption{\small a) The graph of the lower boundary curve $L_C$, b) three lower supporting lines of slopes $t_k^{-1}$ and their zeros $E_C(t_k)$, c) the distribution function of the slope measure $\mu_C$.
}
\label{fig:RegionLowerBoundarySupportAndMeasure}
\end{figure}
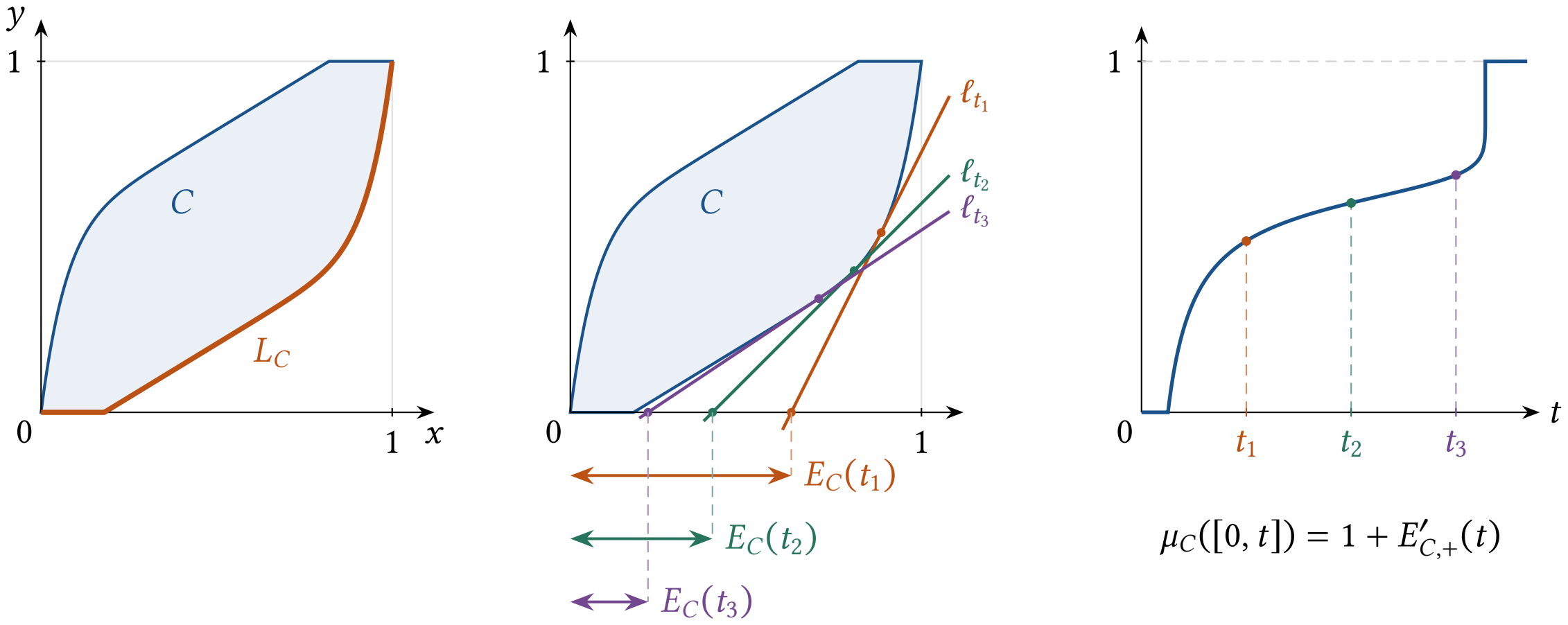

Our next aim is to review convenient descriptions of comparison regions $C\in\CC$, and the whole space~$\CC$, by associated curves and measures. These descriptions can be found in the statistics literature \cite[Chapter~3]{Strasser:1985}, \cite[Chapter~10]{Torgersen:1991}, \cite[Section~4]{GushchinBorzykh:2017}. The geometrically most obvious one is given by the \emph{lower boundary curve} of $C\in\CC$, defined as
\begin{align}
  L_C \colon [0,1]\to[0,1],\quad
  L_C(x) \coloneq \min\{y \colon (x,y)\in C\},
 \label{eq:LowerBoundaryDefinition}
\end{align}
see \hyperref[fig:RegionLowerBoundarySupportAndMeasure]{Figure~\ref*{fig:RegionLowerBoundarySupportAndMeasure}}\,a). Due to the central symmetry of $C$, one may recover $C$ from $L_C$ as
\begin{align}
  C=\{(x,y)\in[0,1]^2\colon L_C(x)\leq y\leq 1-L_C(1-x)\}.
\end{align}
For our purposes, these curves will however play only an auxiliary role in the description of~$C$. More important is the support function, defined (for any compact convex subset $C$ of~$\Rl^2$) as $h_C(u)\coloneq \max_{z\in C}\langle u,z\rangle$, $u\in\Rl^2$, which completely describes $C$ as \cite[Cor.~1.3.5]{Schneider:2014}
\begin{align}
\label{eq:CFromSupportFunction}
  C = \bigcap_{u \colon \|u\|=1} \{ z\in\Rl^2\colon \langle u,z\rangle \leq h_C(u) \} .
\end{align}
Its associated \emph{support curve} is
\begin{align}
  \label{eq:HockeyStickDefinition}
  E_C \colon [0,\infty)\to\Rl,\quad E_C(t) \coloneq h_C(1,-t)=\max_{(x,y)\in C}(x-ty).
\end{align}
Note that given $(x_0,y_0)\in C$ and $t>0$, the number $x_0-ty_0$ is the unique zero of the straight line $x\mapsto t^{-1}(x-x_0)+y_0$ of slope $t^{-1}$ that passes through $(x_0,y_0)$. Hence $E_C(t)$ is the zero of the unique straight line $\ell_t$ with slope $t^{-1}$ that is supporting $C$ from below, see \hyperref[fig:RegionLowerBoundarySupportAndMeasure]{Figure~\ref*{fig:RegionLowerBoundarySupportAndMeasure}}\,b).

We will also make use of the \emph{slope measure} $\mu_C$ on $[0,\infty)$ defined by its distribution function
\begin{align}
\label{eq:SlopeMeasureDistributionFunctionDefinition}
\mu_C([0,t]) \coloneq 1 + E_{C,+}'(t) , \quad t \geq 0 ,
\end{align}
where $E_{C,+}'$ is the right derivative of $E_C$ (we will see below that this is well-defined). This measure records changes in the slope of $E_C$, see \hyperref[fig:RegionLowerBoundarySupportAndMeasure]{Figure~\ref*{fig:RegionLowerBoundarySupportAndMeasure}}\,c), and we recover the support curve as
\begin{align}
\label{eq:SupportCurveFromSlopeMeasure}
E_C(t) = 1 - \int_{[0,\infty)} \min\{r,t\} \dd\mu_C(r) .
\end{align}

In the following definition and further below, we use the shorthand notations
\begin{align}
  a_+ &\coloneq \max\{0,a\},\quad a\in\Rl,\\
  m_1(\mu) &\coloneq \int_{[0,\infty)} t\dd\mu(t),\quad m_1^\perp(\mu)\coloneq 1-m_1(\mu),\quad \mu \text{ Borel measure on } [0,\infty).
\end{align}

\clearpage

\begin{definition}[The spaces of support curves and slope measures]\label{def:SupportCurveAndSlopeMeasureSpaces}
  \leavevmode
  \begin{enumerate}
   \item\label{item:SupportCurveSpaceStructure} The \emph{space of support curves} is
    \begin{align}
      \CE \coloneq \{ E\in C([0,\infty),\Rl) \colon E \text{ is convex}, \quad (1-t)_+ \leq E(t) \leq 1\},
    \label{eq:HockeyStickSpace}
    \end{align}
    equipped with the topology of uniform convergence on compact subsets of $[0,\infty)$.

  \item\label{item:MeasureSpaceStructure}
  The \emph{space of slope measures} is
  \begin{align}
  \CP\coloneq \left\{\mu \colon \mu\text{ is a Borel probability measure on }[0,\infty), \quad m_1(\mu)\leq1\right\},
  \label{eq:MeasureSpace}
  \end{align}
  equipped with the weak topology of measures, the $\sigma(M(\Rl_+),C_b(\Rl_+))$-topology, where convergence $\mu_\alpha\to\mu$ means $\int_{[0,\infty)}f\dd\mu_\alpha\to \int_{[0,\infty)}f\dd\mu$ for all $f\in C_b(\Rl_+)$.
  \end{enumerate}
\end{definition}

With the natural convex structures given by the pointwise operations on $C([0,\infty),\Rl)$ and mixing of measures, respectively, $\CE$ and $\CP$ are convex topological\footnote{Their topologies are metrisable. See Appendix~\ref{appendix:GeometricBijectionsProof} for corresponding metrics.} spaces. The following theorem states that we may identify $\CC$, $\CE$, and $\CP$. Most parts are known and can be proven by a combination of well-known facts from stochastics \cite{GushchinBorzykh:2017} and convex geometry \cite{Schneider:2014}. As notation and terminology are different from ours, we do give a proof in \hyperref[appendix:GeometricBijectionsProof]{Appendix~\ref*{appendix:GeometricBijectionsProof}} for the convenience of the reader. Note that part b) provides the postponed proof of \hyperref[proposition:CompactnessAndExtremeComparisonRegions]{Proposition~\ref*{proposition:CompactnessAndExtremeComparisonRegions}}\,\ref{item:ExtremeComparisonRegionsAreParallelograms}.

\begin{theorem}[Isomorphic descriptions of $\CC$]\label{theorem:GeometricBijections}
  \leavevmode
\begin{enumerate}
  \item\label{item:RegionSupportHomeomorphism}
  With the convex structures and topologies specified above, there exist affine homeomorphisms
  \begin{align}
    \CC\stackrel{\phi_1}{\longrightarrow}\CE\stackrel{\phi_2}{\longrightarrow}\CP\stackrel{\phi_3}{\longrightarrow}\CC,\qquad \phi_3\circ\phi_2\circ\phi_1=\id_\CC.
  \end{align}
  They can be chosen as
  \begin{align}
    \phi_1&\colon C\mapsto E_C, \qquad  E_C(t)\coloneq \max_{(x,y)\in C}(x-ty),
    \\
    \phi_2&\colon E\mapsto\mu_E, \qquad \mu_E([0,t])\coloneq 1+E'_+(t),
    \label{eq:DefmuE}
    \\
    \phi_3&\colon \mu\mapsto C_\mu,\\
    C_\mu
    &\coloneq
    \left\{\bigg(m_1^\perp(\mu) a+I_\mu(tf),\,
                I_\mu(f)\bigg) \colon
                0\leq a\leq1,\quad f\in L^\infty([0,\infty),\mu),\ 0\leq f\leq1\right\},
                \nonumber
  \end{align}
  where $I_\mu(f)\coloneq \int_{[0,\infty)} f(t)\dd\mu(t)$, $I_\mu(tf)\coloneq \int_{[0,\infty)} t f(t)\dd\mu(t)$.

  \item\label{item:ExtremeMeasuresAndSupportCurves}
  The extreme point sets of these spaces are compact. The extreme point set $\ext\CC$ of $\CC$ consists of the parallelograms in $\CC$, and the extreme points of $\CP$ are

  \begin{align}
  \ext\CP
  &=\{\delta_r \colon 0\leq r\leq1\}
    \cup\{\nu_{a,b} \colon 0\leq a<1<b<\infty\},\notag
  \\
  \nu_{a,b}
  &\coloneq \frac{b-1}{b-a}\delta_a+\frac{1-a}{b-a}\delta_b,
  \label{eq:ExtremeTwoPointSlopeMeasure}
  \end{align}

  \item\label{item:SupportCurveOrderIsomorphism}

  Under $\phi_1$, the inclusion order on $\CC$ of
  Lemma~\ref{lemma:ComparisonRegionContainment} corresponds to the
  pointwise order on $\CE$. That is, for $C,C'\in\CC$,
  \begin{align}
    C\subseteq C' \iff E_C(t) \leq E_{C'}(t),\quad t\geq0.
    \label{eq:ComparisonRegionSupportOrderIsomorphism}
  \end{align}
  With this order, $\CE$ is a complete lattice with least element
  $t\mapsto(1-t)_+$ and greatest element $t\mapsto 1$. For every nonempty
  family $(E_i)_{i\in I}$ in $\CE$, its join is $\sup_{i\in I}E_i$ and its
  meet is the greatest convex minorant of $\inf_{i\in I}E_i$, with both
  the supremum and the infimum taken pointwise.

\end{enumerate}
\end{theorem}

We remark that in the slope-measure parametrisation, the transported order on $\CP$ is the decreasing convex order of probability theory \cite[Section~2.3]{GushchinBorzykh:2017}, but give no details here.

\begin{figure}[H]
\centering
\begin{tikzpicture}[x=2.55cm,y=2.55cm,>=Stealth,
 region/.style={draw=boundaryblue,fill=boundaryblue!9,line width=.8pt},
 guide/.style={gray!65,densely dashed,line width=.45pt},
 quantity/.style={supportorange,line width=.9pt},
 every node/.style={font=\scriptsize}]
 \pgfmathsetmacro{\flatR}{.18}
 \def\TestingRegionPath{(0,0)
   -- (\flatR,0)
   -- plot[domain=0:1,samples=257] ({\flatR+(1-\flatR)*\x},{.5*\x+.5*\x^12})
   -- ({1-\flatR},1)
   -- plot[domain=0:1,samples=257] ({(1-\flatR)*(1-\x)},{1-.5*\x-.5*\x^12})
   -- cycle}
 \pgfmathsetmacro{\normU}{((.5-\flatR)/6)^(1/11)}
 \pgfmathsetmacro{\normX}{\flatR+(1-\flatR)*\normU}
 \pgfmathsetmacro{\normY}{.5*\normU+.5*\normU^12}
 \pgfmathsetmacro{\hockeyT}{4/3}
 \pgfmathsetmacro{\hockeyU}{(((1-\flatR)/\hockeyT-.5)/6)^(1/11)}
 \pgfmathsetmacro{\hockeyX}{\flatR+(1-\flatR)*\hockeyU}
 \pgfmathsetmacro{\hockeyY}{.5*\hockeyU+.5*\hockeyU^12}
 \pgfmathsetmacro{\hockeyE}{\hockeyX-\hockeyT*\hockeyY}
 \begin{scope}
  \draw[gray!25,line width=.4pt] (0,1)--(1,1)--(1,0);
  \path[region] \TestingRegionPath;
  \draw[guide] (0,0)--(1,1);
  \node[text=boundaryblue] at (.33,.55) {$C$};
  \draw[->,thin] (0,0)--(1.12,0);
  \draw[->,thin] (0,0)--(0,1.12);
  \node[below left,inner sep=2pt] at (0,0) {$0$};
  \draw[thin] (1,.012)--(1,-.012) node[below] {$1$};
  \draw[thin] (.012,1)--(-.012,1) node[left] {$1$};
  \draw[quantity,<->] (\normX,\normY)--(\normX,\normX)
    node[pos=.32,left=3pt] {$\delta_C$};
  \draw[quantity,<->] (\normY,\normY)--(\normX,\normY);
  \fill[supportorange] (\normY,\normY) circle[radius=1.2pt];
  \fill[supportorange] (\normX,\normY) circle[radius=1.2pt];
  \fill[supportorange] (\normX,\normX) circle[radius=1.2pt];
 \end{scope}
 \begin{scope}[xshift=3.65cm]
  \pgfmathsetmacro{\initialSlope}{.45}
  \pgfmathsetmacro{\joinHeight}{.5*\initialSlope+.125*(1-\initialSlope)}
  \pgfmathsetmacro{\joinSlope}{\initialSlope+.75*(1-\initialSlope)}
  \pgfmathsetmacro{\joinRemainder}{1-\joinHeight-.5*\joinSlope}
  \fill[supportorange!7] (0,0)--(1,\initialSlope)--(1,1)--(0,1)--cycle;
  \draw[gray!25,line width=.4pt] (0,1)--(1,1)--(1,0);
  \path[region]
    (0,0)
    -- plot[domain=0:1,samples=257]
       (\x,{\x<=.5 ? \initialSlope*\x+(1-\initialSlope)*\x^3
         : \joinHeight+\joinSlope*(\x-.5)+\joinRemainder*(2*\x-1)^6})
    -- plot[domain=0:1,samples=257]
       ({1-\x},{1-(\x<=.5 ? \initialSlope*\x+(1-\initialSlope)*\x^3
         : \joinHeight+\joinSlope*(\x-.5)+\joinRemainder*(2*\x-1)^6)})
    -- cycle;
  \node[text=boundaryblue] at (.43,.52) {$C$};
  \node[text=supportorange] at (.43,.94) {$y\geq\kappa_C x$};
  \draw[->,thin] (0,0)--(1.12,0);
  \draw[->,thin] (0,0)--(0,1.12);
  \node[below left,inner sep=2pt] at (0,0) {$0$};
  \draw[thin] (1,.012)--(1,-.012) node[below] {$1$};
  \draw[thin] (.012,1)--(-.012,1) node[left] {$1$};
  \draw[quantity,densely dashed,line width=1pt]
    (-.04,{-\initialSlope*.04})--(1.1,{\initialSlope*1.1});
  \node[text=supportorange,below right,inner sep=2pt]
    at (.44,{\initialSlope*.44}) {$y=\kappa_C x$};
  \fill[supportorange] (0,0) circle[radius=1.2pt];
 \end{scope}
 \begin{scope}[xshift=7.30cm]
  \pgfmathsetmacro{\flatR}{.32}
  \draw[gray!25,line width=.4pt] (0,1)--(1,1)--(1,0);
  \pgfmathsetmacro{\flatV}{.45}
  \path[region] (0,0)--(\flatR,0)
    -- plot[domain=0:1,samples=257]
       ({\flatR+(1-\flatR)*\x},{(1-\flatV)*(.5*\x+.5*\x^12)})
    -- (1,1)--({1-\flatR},1)
    -- plot[domain=0:1,samples=257]
       ({(1-\flatR)*(1-\x)},{1-(1-\flatV)*(.5*\x+.5*\x^12)})
    -- cycle;
  \node[text=boundaryblue] at (.4,.42) {$C$};
  \draw[->,thin] (0,0)--(1.12,0);
  \draw[->,thin] (0,0)--(0,1.12);
  \node[below left,inner sep=2pt] at (0,0) {$0$};
  \draw[thin] (1,.012)--(1,-.012) node[below] {$1$};
  \draw[thin] (.012,1)--(-.012,1) node[left] {$1$};
  \draw[quantity,line width=1.8pt] (0,0)--(\flatR,0);
  \fill[supportorange] (\flatR,0) circle[radius=1.2pt];
  \draw[guide] (0,0)--(0,-.18);
  \draw[guide] (\flatR,0)--(\flatR,-.18);
  \draw[quantity,<->] (0,-.18)--(\flatR,-.18)
    node[midway,below=2pt] {$\tau^{12}_C$};
  \draw[quantity,line width=1.8pt] (0,0)--(0,\flatV);
  \fill[supportorange] (0,\flatV) circle[radius=1.2pt];
  \draw[guide] (0,0)--(-.14,0);
  \draw[guide] (0,\flatV)--(-.14,\flatV);
  \draw[quantity,line width=.9pt,<->] (-.10,0)--(-.10,\flatV)
    node[midway,above=2pt,sloped] {$\tau^{21}_C$};
 \end{scope}

 \begin{scope}[xshift=10.95cm]
  \draw[gray!25,line width=.4pt] (0,1)--(1,1)--(1,0);
  \path[region] \TestingRegionPath;
  \node[text=boundaryblue] at (.4,.42) {$C$};
  \draw[->,thin] (0,0)--(1.12,0);
  \draw[->,thin] (0,0)--(0,1.12);
  \node[below left,inner sep=2pt] at (0,0) {$0$};
  \draw[thin] (1,.012)--(1,-.012) node[below] {$1$};
  \draw[thin] (.012,1)--(-.012,1) node[left] {$1$};
  \draw[quantity] ({\hockeyE-.06},{-.06/\hockeyT})--(1.1,{(1.1-\hockeyE)/\hockeyT})
    node[right,inner sep=2pt] {$\ell_t$};
  \fill[supportorange] (\hockeyX,\hockeyY) circle[radius=1.2pt];
  \fill[supportorange] (\hockeyE,0) circle[radius=1.2pt];
  \draw[guide] (\hockeyE,0)--(\hockeyE,-.13);
  \draw[quantity,<->] (0,-.13)--(\hockeyE,-.13)
      node[midway,below=2pt] {$E_C(t)$};
 \end{scope}
\end{tikzpicture}
\caption{\small a) $\delta_C$ is the maximal horizontal or vertical distance between points in $C$ and the diagonal, b) for a region with positive initial slope $\kappa_C=L'_{C,+}(0)>0$, the tangent $y=\kappa_C x$ at the origin bounds the shaded half-plane containing $C$, c) $\tau^{12}_C$ and $\tau^{21}_C$ are the lengths of the horizontal and vertical boundary segments starting at the origin, d) the zero of the lower supporting line $\ell_t$ of slope $\frac{1}{t}$ is the support curve value $E_C(t)$.}
\label{fig:ComparisonRegionNormAndHockeyStick}
\end{figure}
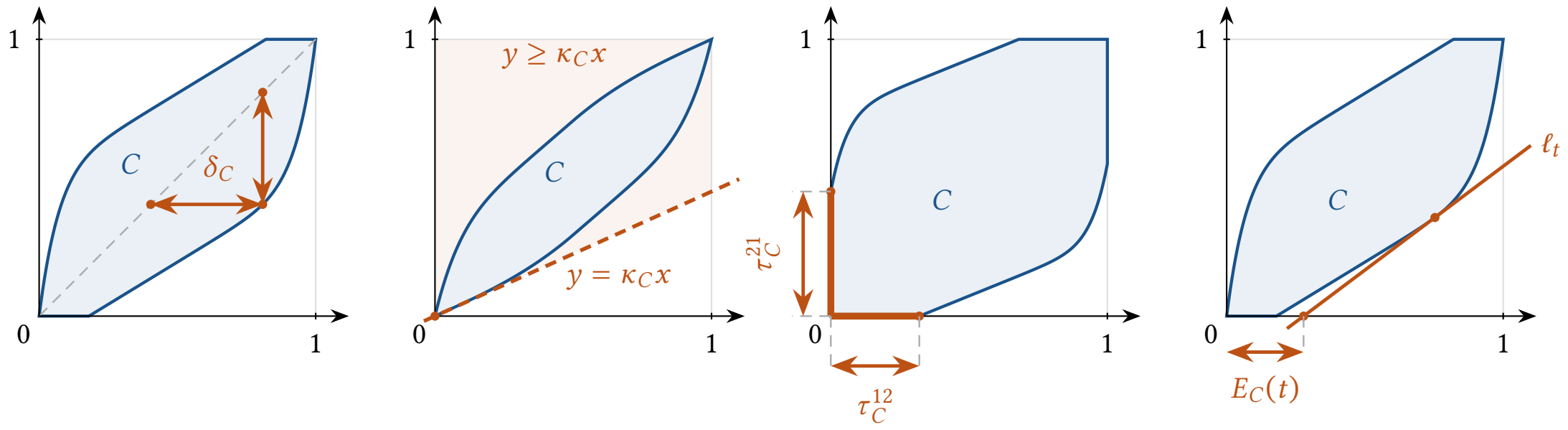

A consequence of this theorem is that the support curve $E_C$ (or the slope measure $\mu_C$) captures all geometric properties of $C$. As an illustration of this, and for later use for state comparison, we consider some geometric parameters (for given $C\in\CC$) together with their expressions in terms of~$E_C$. See \hyperref[fig:ComparisonRegionNormAndHockeyStick]{Figure~\ref*{fig:ComparisonRegionNormAndHockeyStick}} for the geometric meanings of these parameters.

\begin{example}[Geometric properties of $C$ expressed through $E_C$]
\label{example:GeometricParametersFromSupportCurve}
Let $C\in\CC$.
\begin{enumerate}
\item\label{item:GeometricMaximalGap}
The maximal horizontal or vertical distance of a point in $C$ to the
diagonal $\Di$ is
  \begin{align}
    \delta_C \coloneq \max\{ \abs{x-y} \colon (x,y)\in C\}=E_C(1).
      \label{eq:GeometricMaximalGap}
  \end{align}
\item\label{item:GeometricInitialSlope}
The initial slope of the lower boundary curve is
  \begin{align}
    \kappa_C \coloneq
    \inf\left\{\frac{y}{x} \colon (x,y)\in C,\ x>0\right\}
      =\bigl( \, \inf\{ t>0 \colon E_C(t)=0 \} \, \bigr)^{-1},
      \label{eq:GeometricInitialSlope}
  \end{align}
where $\inf\emptyset=\infty$ and $\frac{1}{\infty}=0$.
\item\label{item:GeometricHorizontalEdge}
The length of the horizontal boundary segment of $C$ starting at the
origin is
  \begin{align}
    \tau^{12}_C \coloneq \max\{x \colon (x,0)\in C\}=\lim_{t\to\infty}E_C(t).
      \label{eq:GeometricHorizontalEdge}
  \end{align}
\item\label{item:GeometricVerticalEdge}
The length of the vertical boundary segment of $C$ starting at the
origin is
  \begin{align}
    \tau^{21}_C \coloneq \max\{ y \colon (0,y)\in C\}=1+E'_{C,+}(0).
      \label{eq:GeometricVerticalEdge}
  \end{align}
\end{enumerate}
\end{example}
\begin{proof}
\ref{item:GeometricMaximalGap} In view of the central symmetry of $C$, we have $\max_{(x,y)\in C} \abs{x-y} = \max_{(x,y)\in C}(x-y)=E_C(1)$.

\ref{item:GeometricInitialSlope} For $t>0$, we have $E_C(t)=0$ precisely when $y\geq x/t$ for every $(x,y)\in C$, that is, when $1/t\leq\kappa_C$.

\ref{item:GeometricHorizontalEdge} Let
$\tau^{12}_C\coloneq \max\{x \colon (x,0)\in C\}$. As $E_C$ is non-increasing and non-negative, the limit $\ell\coloneq \lim_{t\to\infty}E_C(t)$ exists. Inserting the definition of $\tau^{12}_C$, we also see $\tau^{12}_C\leq\ell$. For each $n\in\Nl$ we choose a maximising pair $(x_n,y_n)$ for $E_C(n)=\max_{(x,y)}(x- ny)=x_n-ny_n\leq1$, thus $0\leq y_n\leq\frac1n(x_n-\tau^{12}_C)\to0$ as $n\to\infty$. By compactness of $C$, we find a convergent subsequence of $x_n$ (denoted by the same symbol), such that $x_n\to x$, $y_n\to0$, i.e. $x\leq\tau^{12}_C$. This implies $\ell\leftarrow E_C(n)\leq x_n\to x\leq\tau^{12}_C\leq\ell$, hence $\tau^{12}_C=\ell$ as claimed.

\ref{item:GeometricVerticalEdge} We use the representation $C=C_{\mu_C}$ from Theorem~\ref{theorem:GeometricBijections}\,\ref{item:RegionSupportHomeomorphism}. If a point $(x,y)\in C$ has $x=0$, then $t\mapsto tf(t)$ vanishes $\mu_C$-almost everywhere. In this case, its $y$-coordinate is $y=I_{\mu_C}(f)\leq\mu_C(\{0\})$, and equality holds for $a=0$ and $f=\chi_{\{0\}}$. By definition of the slope measure, $\mu_C(\{0\})=1+E'_{C,+}(0)$.
\end{proof}

\subsection{Affine functionals on \texorpdfstring{$\CC$}{C}}

Another important consequence of \hyperref[theorem:GeometricBijections]{Theorem~\ref*{theorem:GeometricBijections}} is that it allows us to describe spaces of functionals on $\CC\cong\CE\cong\CP$. We here consider two classes of affine functionals on $\CC$: the real-valued continuous ones, and the increasing lower semicontinuous ones that are finite on a family of parallelograms. For the continuous case we use the space
\begin{align}
\CG \coloneq \left\{ g \in C([0,\infty),\Rl) \colon \lim_{t \to \infty} \frac{g(t)}{t} = 0 \right\}.
\label{eq:SublinearIntegrands}
\end{align}

\begin{proposition}[Affine functionals on $\CC$]
\label{prop:ContinuousAffineFunctionals}
\leavevmode
\begin{enumerate}

\item\label{item:ContinuousAffineRegionRepresentation}
The family of continuous affine maps $F \colon \CP \to \Rl$ is in bijection with $\CG$ via
\begin{align}
\CG\ni g\mapsto F_g,\quad F_g(\mu)=\int_{[0,\infty)} g(t)\dd\mu(t),\quad \mu\in\CP.
\label{eq:ContinuousAffineIntegral}
\end{align}

\item\label{item:MonotoneAffineRegionRepresentation}
The family of all maps $F \colon \CC \to (-\infty,+\infty]$ that are affine, increasing under inclusion, lower semicontinuous in the Hausdorff metric, and finite on $P_v$ for $v\in(0,1)^2$ is in bijection with
pairs $(c,\nu)$ with $c\in\Rl$ and $\nu$ a positive Radon measure on $(0,\infty)$, via
\begin{align}
F_{c,\nu}(C) = c + \int_{(0,\infty)}\bigl(E_C(t)-(1-t)_+\bigr)\dd\nu(t) , \quad c = F_{c,\nu}(\Di) .
\label{eq:MonotoneAffineRegionSupportRepresentation}
\end{align}
Equivalently, there is a finite convex function
$f \colon (0,\infty)\to\Rl$ with $f(1)=0$ and $f''=\nu$ such that
\begin{align}
F_{c,\nu}(C) = F_{c,\nu}(\Di) + \int_{[0,\infty)} f(t)\dd\mu_C(t)+m_1^\perp(\mu_C)f_\infty .
\label{eq:MonotoneAffineRegionSlopeRepresentation}
\end{align}
Here $f(0) \coloneq \lim_{t\searrow 0} f(t)$, $f_\infty \coloneq \lim_{t\to\infty}\frac{f(t)}{t}$, and $0\cdot\infty=0$.
The function $f$ is unique up to addition of a multiple of $t-1$.

\end{enumerate}
\end{proposition}
The proof of this proposition is given in \hyperref[appendix:AffineFunctionalsProof]{Appendix~\ref*{appendix:AffineFunctionalsProof}}.

\section{The intrinsic relative information of normal states of a von Neumann algebra}
\label{sec:IntrinsicRelativeInformation}

With all preparations finished, we are now in a position to introduce and discuss state distinguishability concepts of normal states. In the following, $\M$ will denote an arbitrary (non-zero) von Neumann algebra unless mentioned otherwise, $\Sn(\M)\subset\M\stp$ its normal state space, and $\CP(\M)$ its lattice of projections.

\subsection{Comparison regions of normal states}

As already mentioned in the introduction, we define the \emph{comparison region} of a pair $(\om_1,\om_2)\in\Sn(\M)^2$ of normal states as
\begin{align}
    C^\M(\om_1,\om_2)
    \coloneq
    \{(\om_1(a),\om_2(a)) \colon a\in\M,\ 0\leq a\leq1\}
    .
    \label{eq:StateComparisonRegion}
\end{align}
As effects can be decomposed into spectral projections by the spectral theorem, the pairs $(\om_1(p),\om_2(p))$, $p\in\CP(\M)$, suffice to determine the comparison region, namely $C^\M(\om_1,\om_2)$ is the closed convex hull of $\{(\om_1(p),\om_2(p))\colon p\in\CP(\M)\}$. Hence the pairs of expectation values of the two states in projections (logical propositions, yes/no experiments) already determine $C^\M(\om_1,\om_2)$. Using $\CP(\M)=\ext[0,1]_\M$ with the effect interval $[0,1]_\M \coloneq \{a\in \M \colon 0\leq a\leq1\}$, one can also check that every extreme point $z\in\ext C^\M(\om_1,\om_2)$ has a projection representative $z=(\om_1(p),\om_2(p))$, $p\in\CP(\M)$.

As the name suggests, these regions are comparison regions in the sense of \hyperref[def:ComparisonRegion]{Definition~\ref*{def:ComparisonRegion}}.

\begin{lemma}[Comparison regions of normal states are comparison regions]
\label{lemma:NormalStatesDefineRegions} For any pair $(\om_1,\om_2)\in\Sn(\M)^2$, one has $C^\M(\om_1,\om_2)\in\CC$.
\end{lemma}
\begin{proof}
  The effect interval $[0,1]_\M$ is ultraweakly compact and convex. As $\om_1,\om_2$ are normal (ultraweakly continuous) and linear, it follows that $C^\M(\om_1,\om_2)$ is compact and convex, and contains the origin. By normalisation of states, it lies in the unit square. Central symmetry of $C^\M(\om_1,\om_2)$ follows by considering the involution $a\mapsto1-a$ on $[0,1]_\M$.
\end{proof}

We will see a bit later that also the converse is true: Given $C\in\CC$, there exists a von Neumann algebra $\M$ and a normal state pair $(\om_1,\om_2)\in\Sn(\M)^2$ such that $C=C^\M(\om_1,\om_2)$ (\hyperref[lemma:ComparisonRegionRealization]{Lemma~\ref*{lemma:ComparisonRegionRealization}}). For now, we consider the simplest non-trivial example.

\begin{example}[The comparison regions of $\Cl^2$]\label{example:BinaryClassicalComparisonRegions}
  The comparison regions of all state pairs of the two-dimensional von Neumann algebra $\M=\Cl^2$ are precisely all parallelograms $P_v$, $v\in[0,1]^2$  \eqref{eq:Pv}, i.e. $\Ran C^{\Cl^2}=\ext\CC$ (\hyperref[proposition:CompactnessAndExtremeComparisonRegions]{Proposition~\ref*{proposition:CompactnessAndExtremeComparisonRegions}}).
\end{example}
\begin{proof}
  We denote effects in $\Cl^2$ as $a=(a_1,a_2)$, with $0\leq a_1,a_2\leq1$, and states as $\om_j=(p_j,1-p_j)$, $0\leq p_j\leq1$. Then $(\om_1(a),\om_2(a))=(p_1a_1+(1-p_1)a_2,p_2a_1+(1-p_2)a_2)$ varies over the parallelogram $\operatorname{conv}\{(0,0),(p_1,p_2),(1-p_1,1-p_2),(1,1)\}=P_{(p_1,p_2)}$.
\end{proof}

To justify the name ``comparison region'', we now revisit \hyperref[example:GeometricParametersFromSupportCurve]{Example~\ref*{example:GeometricParametersFromSupportCurve}} and show that the geometric parameters considered there for any $C\in\CC$ represent state comparison parameters in case $C=C^\M(\om_1,\om_2)$.

In preparation for that, we agree to write $\spt(\om)$ for the support projection of a normal state $\om$, and recall that the min/max relative entropies are defined as
\begin{align}
  D_{\min}(\om_1,\om_2)
  &\coloneq -\log\om_2(\spt(\om_1)),
  \label{eq:SupportRelativeEntropyDefinition}
  \\
  D_{\max}(\om_1,\om_2)
  &\coloneq \log\inf\{c>0 \colon \om_1\leq c\om_2\},
 \label{eq:MaxRelativeEntropyDefinition}.
\end{align}
The quantity $\om_1(\spt(\om_2)) = \mathe^{-D_{\min}(\om_2,\om_1)}$ is also called the \emph{asymmetric transition probability} of $(\om_1,\om_2)$ \cite{LeungNgWong:2016}.

\begin{proposition}[State comparison parameters encoded in $C^\M(\om_1,\om_2)$]
\label{prop:ComparisonRegionDistinguishability}
  Let $\M$ be a von Neumann algebra, $\om_1,\om_2\in\Sn(\M)$, and $C\coloneq C^\M(\om_1,\om_2)$. Then, with the parameters $\delta_C,\kappa_C,\tau^{12}_C,\tau^{21}_C$ of \hyperref[example:GeometricParametersFromSupportCurve]{Example~\ref*{example:GeometricParametersFromSupportCurve}},
  \begin{enumerate}
    \item\label{item:ComparisonRegionNormDistance} $\norm{\om_1-\om_2}=2\delta_C$ (norm distance of states),
    \item\label{item:ComparisonRegionIdenticalStates} $C=\Di\iff\om_1=\om_2$ (identical states),
    \item\label{item:ComparisonRegionOrthogonalStates} $C=[0,1]^2\iff\om_1\perp\om_2$ (perfectly distinguishable states),
    \item\label{item:ComparisonRegionTransitionProbabilities} $\om_1(\spt(\om_2))=1-\tau^{12}_C$ and $\om_2(\spt(\om_1))=1-\tau^{21}_C$ (asymmetric transition probabilities), and
  \begin{align}
    \spt(\om_1)\leq\spt(\om_2) \iff\tau^{12}_C=0
  \label{eq:SupportInclusionFromRegion}
  \end{align}

\item\label{item:ComparisonRegionDomination}
$\kappa_C=\sup\{c\geq0\colon c\om_1\leq\om_2\} = \mathe^{-D_{\max}(\om_1,\om_2)}$ (state domination\footnote{State domination $c\om_1\leq\om_2$ is equivalent to $\om_2$ being a mixture of $\om_1$ and another state.}).
  \end{enumerate}
\end{proposition}
\begin{proof}
  \ref{item:ComparisonRegionNormDistance} The norm distance of $\om_1$ and $\om_2$ is
  \begin{align*}
    \norm{\om_1-\om_2}
    =
    2\sup_{0\leq a\leq 1} \abs{\om_1(a)-\om_2(a)}-\abs{\om_1(1)-\om_2(1)}
    =
    2\sup_{(x,y)\in C} \abs{x-y}
    =
    2\delta_C.
  \end{align*}

  \ref{item:ComparisonRegionIdenticalStates} is clear from \ref{item:ComparisonRegionNormDistance}. For \ref{item:ComparisonRegionOrthogonalStates}, we note that $\om_1\perp\om_2$ is equivalent to $\norm{\om_1-\om_2}=2$, namely to the existence of a point in $C$ at vertical distance $1$ from the diagonal. By convexity and central symmetry, this is equivalent to $C=[0,1]^2$.

  \ref{item:ComparisonRegionTransitionProbabilities} An effect $a\in[0,1]_\M$ satisfies $\om_2(a)=0$ if and only if $a\leq1-\spt(\om_2)$. Consequently,
    \begin{align*}
      \tau^{12}_C=
      \max\{x \colon (x,0)\in C\}
      &=
      \max\{\om_1(a) \colon a\in\M,\quad 0\leq a\leq1-\spt(\om_2)\}
      =
      1-\om_1(\spt(\om_2)).
  \end{align*}
  This proves the identity for $\tau^{12}_C$, and the identity for $\tau_{21}$ follows by realising that $C^\M(\om_2,\om_1)$ arises from $C^\M(\om_1,\om_2)$ by reflection at the diagonal. To prove \eqref{eq:SupportInclusionFromRegion}, note that $\om_1(p)=1$ holds for a projection $p$ exactly when $\spt(\om_1)\leq p$. Applying this to $p=\spt(\om_2)$ and using \ref{item:ComparisonRegionTransitionProbabilities} proves the equivalence.

\ref{item:ComparisonRegionDomination} For $c\geq0$, the inequality $c\om_1\leq\om_2$ is equivalent to $C$ being contained in $\{(x,y)\colon cx\leq y\}$, i.e. to $c\leq\kappa_C$ by \hyperref[example:GeometricParametersFromSupportCurve]{Example~\ref*{example:GeometricParametersFromSupportCurve}}~\ref{item:GeometricInitialSlope}.
\end{proof}

We emphasise that the information about the state pair $(\om_1,\om_2)$ that is contained in $C^\M(\om_1,\om_2)$ is only \emph{relative} information. For instance, \hyperref[item:ComparisonRegionIdenticalStates]{item~\ref*{item:ComparisonRegionIdenticalStates}} shows that $C^{\M}(\om_1,\om_2)$ is equivalent to the two states coinciding, with no information about which state $\om_1=\om_2$ is. We also emphasise that the state comparison parameters listed above are by no means a complete description of the information content of $C^\M(\om_1,\om_2)$, as will become clear later. Furthermore, we note that $C^\M(\om_1,\om_2)$ is typically different from $C^\M(\om_2,\om_1)$, as is evident from \hyperref[item:ComparisonRegionTransitionProbabilities]{items~\ref*{item:ComparisonRegionTransitionProbabilities}} and~\ref{item:ComparisonRegionDomination} above.

\medskip

As $C^\M(\om_1,\om_2)$ is faithfully encoded in its support curve $E_{C^\M(\om_1,\om_2)}$, one should ask about the significance of this function for state comparison purposes. This is best described in terms of Bayesian hypothesis tests and will now be recalled (see \cite{CorreaDaSilvaFroebLechnerSangaletti:2026} and the literature cited there).

Consider the two hypotheses that the system modelled by $\M$ is in state $\om_1$ (the null hypothesis) or~$\om_2$ (the alternative). A projection $p\in\CP(\M)$ can be used as a test to distinguish $\om_1$ from $\om_2$: We agree that in case $p$ takes the expectation value $1$ in the state we accept the hypothesis, and that we reject it (accept the alternative) in case $p$ takes the expectation value $0$. The associated error probabilities for a type I error (false positive) and a type II error (missed detection) are
\begin{align}
  \operatorname{err}_I(p)=1-\om_1(p)=\om_1(p^\perp),
  \quad
  \operatorname{err}_{II}(p)=\om_2(p).
\end{align}
If a prior probability $q_1\in(0,1)$ for the hypothesis is given (hence prior probability $q_2=1-q_1$ for the alternative), the success probability of the test $p$ is
\begin{align}
  \mathbb{P}_{\om_1,\om_2;t}
  =
  q_1\om_1(p)+q_2\om_2(p^\perp)
  =
  q_2+q_1\left[\om_1(p)-t \om_2(p)\right],
\end{align}
where $t\coloneq \frac{q_2}{q_1}$ is the prior odds. Optimising over all $p\in\CP(\M)$ yields the optimal success probability (\emph{Helstrom bound})
\begin{align}
  \mathbb{P}^\M_{\om_1,\om_2;t}
  \coloneq
  \sup_{p\in\CP(\M)}{\mathbb P}_{\om_1,\om_2;t}
  =
  q_2+q_1\, E^\M_t(\om_1,\om_2)
  ,
  \quad
  E^\M_t(\om_1,\om_2)
  \coloneq
  \sup_{p\in\CP(\M)}\left[\om_1(p)-t \om_2(p)\right].
\end{align}
As $q_2$ is the success probability using the trivial test $p=0$ (meaning always accepting the alternative), the quantity $E_t^\M(\om_1,\om_2)$ measures the excess optimal success probability above the trivial strategy at prior odds $t\coloneq \frac{q_2}{q_1}$, normalised by the prior $q_1$. It turns out to coincide with the \emph{hockeystick divergence}
\begin{align}
  E^\M_t(\om_1,\om_2)
  \coloneq
  \norm{ (\om_1-t \om_2)_+ },
\end{align}
where $(\om_1-t \om_2)_+$ is the positive part in the Jordan decomposition of the selfadjoint normal functional $\om_1-t \om_2\in\M_*$ \cite{CorreaDaSilvaFroebLechnerSangaletti:2026}.

\begin{lemma}[The support curve is the hockeystick divergence]\label{lemma:ECvsEM}
  For any $(\om_1,\om_2)\in\Sn(\M)^2$,
  \begin{align}
    E_{C^\M(\om_1,\om_2)}(t)
    =
    E^\M_t(\om_1,\om_2),\qquad t\geq0.
  \end{align}
\end{lemma}
\begin{proof}
  The hockeystick divergence can also be written as \cite[Prop.~2.7]{CorreaDaSilvaFroebLechnerSangaletti:2026}
  \begin{align*}
    E^\M_t(\om_1,\om_2)
    &=
    \sup_{p\in\CP(\M)}\left[\om_1(p)-t \om_2(p)\right]
    =
    \sup_{a\in[0,1]_\M}\left[\om_1(a)-t \om_2(a)\right]
    =
    \frac12\bigl(\norm{\om_1-t\om_2}+1-t\bigr),
  \end{align*}
  The second expression coincides with $E_{C^\M(\om_1,\om_2)}(t)$.
\end{proof}
This lemma establishes the state comparison significance of the support curve of the testing region $C^\M(\om_1,\om_2)$. In particular, we conclude that if $\M$, $\N$ are von Neumann algebras and $(\om_1,\om_2)\in\Sn(\M)^2$, $(\varphi_1,\varphi_2)\in\Sn(\N)^2$ pairs of normal states, then the inclusion of comparison regions, $C^\M(\om_1,\om_2)\subseteq C^\N(\varphi_1,\varphi_2)$, equivalent to $E^{\M}_t(\om_1,\om_2)\leq E^{\N}_t(\varphi_1,\varphi_2)$ for all $t\geq0$ by \hyperref[lemma:ComparisonRegionContainment]{Lemma~\ref*{lemma:ComparisonRegionContainment}}, is equivalent to the statement that the optimal success probability for every binary hypothesis test in $\N$ to distinguish $\varphi_1$ and $\varphi_2$ is at least as large as the optimal success probability for every binary hypothesis test in $\M$ to distinguish $\om_1$ and $\om_2$, regardless of the prior. Succinctly:
\begin{align}
\label{eq:LargerRegionBetterDistinguishability}
\text{\emph{``The larger the comparison region, the higher the distinguishability of the state pair.''}}
\end{align}
These observations underline the importance of the comparison region $C^\M(\om_1,\om_2)$ (or its hockeystick divergences) for state comparison questions. There exist however also state comparison parameters that are \emph{not} encoded in $C^\M(\om_1,\om_2)$. An example of that is (the square root of) Uhlmann's fidelity \cite{Uhlmann:1976}, which can be expressed as \cite{Alberti:1983}
\begin{align}
\mathbb{F}^\M(\om_1,\om_2)
 =\inf_{\substack{a\in[0,1]_\M\\a^{-1}\in\M}}
       \sqrt{\om_1(a)\om_2(a^{-1})},
 \label{eq:IntrinsicRootFidelity}
\end{align}
and restricts to the square root of the usual transition probability, $\mathbb{F}^{M_n(\Cl)}(\om_{1},\om_2) = \abs{\langle v_1,v_2\rangle}$ for vector states $\om_j=\langle v_j,\,\cdot\,v_j\rangle$, $j=1,2$, on matrix algebras.

\begin{example}[Uhlmann's fidelity is not encoded in the comparison region]
Let $v_1,v_2$ be two unit vectors in $\Cl^2$, with vector states $\om_j=\langle v_j,\,\cdot\,v_j\rangle$, $j=1,2$, on $M_n(\Cl)$, such that $s\coloneq \abs{ \langle v_1,v_2\rangle }^2\in (0,1)$, i.e. $\mathbb{F}^{M_n(\Cl)}(\om_1,\om_2)=\sqrt{s}$. As the support projections $p_j$ of these vector states are the orthogonal projections onto $\Cl v_j$, $j=1,2$, both asymmetric transition probabilities are $\om_1(p_2)=\om_2(p_1)=s$.

We now consider an abelian von Neumann algebra $\N$ and two normal states $\varphi_1,\varphi_2$ on it such that $C^\N(\varphi_1,\varphi_2)=C^{M_2(\Cl)}(\om_1,\om_2)$ (Lemma~\ref{lemma:ComparisonRegionRealization}\,\ref{item:DiffuseComparisonRegionRangeFull}). Setting $q_j\coloneq \spt(\varphi_j)\in\CP(\N)$, we then have $\varphi_1(q_2)=\varphi_2(q_1)=s$ (Proposition~\ref{prop:ComparisonRegionDistinguishability}\,\ref{item:ComparisonRegionTransitionProbabilities}).

Let $\eps\in(0,1)$. As $q_1$ and $q_2$ are commuting projections ($\N$ is abelian!), $a_\eps\coloneq \eps q_1q_2+\eps^2 q_1q_2^\perp+q_1^\perp$ is an effect in $\N$ with spectrum $\{\eps^2,\eps,1\}$, hence invertible. Its expectation values are $\varphi_1(a_\eps)=\eps s+\eps^2(1-s)$ and $\varphi_2(a_\eps^{-1})=\eps^{-1}s+(1-s)$. Inserted into \eqref{eq:IntrinsicRootFidelity}, these values give the upper fidelity bound
\begin{align*}
\mathbb{F}^\N(\varphi_1,\varphi_2) \leq \sqrt{\varphi_1(a_\eps)\varphi_2(a_\eps^{-1})} = s+\eps(1-s),
\end{align*}
and in the limit $\eps\to0$ we obtain $\mathbb{F}^\N(\varphi_1,\varphi_2) \leq s < \sqrt{s} = \mathbb{F}^{M_2(\Cl)}(\om_1,\om_2)$.

Hence we have constructed two von Neumann algebras with state pairs that have the same comparison region but different fidelities.\hfill$\qed$
\end{example}

\subsection{The intrinsic relative information of states}

Given a von Neumann algebra $\M$, we have a map from pairs of normal states to comparison regions. This map is the object of interest in this section.

\begin{definition}[IRIS]\label{def:IRIS}
The \emph{intrinsic relative information of states} (IRIS) of a von Neumann algebra~$\M$ is the map
\begin{align}
\label{eq:RegionMap}
C^\M \colon \Sn(\M)\times\Sn(\M) \to \CC,
\quad (\om_1,\om_2) \mapsto C^\M(\om_1,\om_2).
\end{align}
\end{definition}

The name of this map is suggested by its significance: $C^\M$ captures the relative information (in the sense of state comparison) that is intrinsic to $\M$. We have already seen in examples that $C^\M(\om_1,\om_2)$ contains relative information about the ordered state pair $(\om_1,\om_2)$. Below, we will put forward the idea that $C^\M$ can be viewed as an intrinsic relative entropy, or intrinsic relative information, of $\M$, and often shorten its name to ``relative information''. It is not number-valued, but exhibits nonetheless basically all structural properties of the usual relative entropy. We will then pass to various number-valued (non-intrinsic) evaluations of it.

Thanks to \hyperref[theorem:GeometricBijections]{Theorem~\ref*{theorem:GeometricBijections}} we may view the codomain of this map equivalently as $\CC$, $\CE$, or $\CP$. As we may move between these spaces without changing metric, convex, or order properties, we have some flexibility for studying the properties of IRIS. In the following theorem we stick to the set-valued formulation. For lower semicontinuity of set-valued maps, we use the \emph{Kuratowski lower limit}
\cite[Section~4.A]{RockafellarWets:1998}: For a net $(C_\alpha)$ in $\CC$, it is defined as
\begin{align}
 \liminf_\alpha C_\alpha
 \coloneq
 \{z\in[0,1]^2 \colon d(z,C_\alpha) \to 0\}.
 \label{eq:KuratowskiLowerLimitOfRegions}
\end{align}

\begin{theorem}[Properties of IRIS]
\label{theorem:PropertiesOfIRIS}
Let $\M,\N$ be von Neumann algebras and $\om_1,\om_2,\varphi_1,\varphi_2 \in \Sn(\M)$.
\begin{enumerate}
\item\label{item:IRISStateEqualityOrthogonalityExchange}\emph{(State equality, orthogonality, and exchange)} We have $\om_1=\om_2$ if and only if $C^\M(\om_1,\om_2)=\Di$, and $\om_1\perp\om_2$ if and only if $C^\M(\om_1,\om_2)=[0,1]^2$. The comparison regions $C^\M(\om_1,\om_2)$ and $C^\M(\om_2,\om_1)$ differ by reflection at the diagonal.

  \item\label{item:IRISNormContinuity}\emph{(Joint norm continuity)} $C^\M$ is jointly norm continuous, more specifically
  \begin{align}
    \distH\left(C^\M(\om_1,\om_2),C^\M(\varphi_1,\varphi_2)\right)
    \leq\frac12
    \left( \norm{ \om_1-\varphi_1 }^2 + \norm{ \om_2-\varphi_2 }^2 \right)^{\frac12}.
    \label{eq:PositiveRegionNormContinuity}
  \end{align}

  \item\label{item:IRISWeakLowerSemicontinuity} \emph{(Weak lower semicontinuity)} $C^\M$ is jointly weakly lower semicontinuous: For weakly convergent nets $\om_{j,\alpha}\to\om_j$ in $\Sn(\M)$, $j=1,2$,
  \begin{align}
    C^\M(\om_1,\om_2) \subseteq \liminf_\alpha C^\M(\om_{1,\alpha},\om_{2,\alpha}).
    \label{eq:ComparisonRegionWeakKuratowskiSemicontinuity}
  \end{align}

  \item\label{item:IRIS-DPI} \emph{(Data processing inequality)} For a normal positive unital map $T \colon \N\to\M$,
  \begin{align}
    C^\N(\om_1\circ T,\om_2\circ T) \subseteq C^\M(\om_1,\om_2).
    \label{eq:ComparisonRegionDataProcessing}
  \end{align}
  Equality holds if $T([0,1]_\N)=[0,1]_\M$. If $p\in\M$ is a projection dominating both support projections $\spt(\om_1)$ and $\spt(\om_2)$, then
  \begin{align}
    C^{p\M p}(\om_1 \rvert_{p\M p}, \om_2 \rvert_{p\M p}) = C^\M(\om_1,\om_2).
    \label{eq:ComparisonRegionSupportCompression}
  \end{align}

  \item\label{item:IRIS-Ancilly} \emph{(Coupling an ancillary state)} Let $\varphi\in\Sn(\N)$. Then
  \begin{align}
    C^{\M\otimes\N}(\om_1\otimes\varphi,\om_2\otimes\varphi) = C^\M(\om_1,\om_2).
  \end{align}

\item\label{item:IRIS-JointConvexity} \emph{(Joint convexity)}
$C^\M$ is jointly convex: For every $0\leq\la\leq1$,
\begin{align}
 C^\M\left(\la\om_1+(1-\la)\varphi_1,\la\om_2+(1-\la)\varphi_2\right) \subseteq \la C^\M(\om_1,\om_2)+(1-\la)C^\M(\varphi_1,\varphi_2).
 \label{eq:ComparisonRegionMixtureInclusion}
\end{align}

\item\label{item:IRIS-Martingale}\emph{(Martingale property)} Let $(\M_i)$ be an increasing net of von Neumann subalgebras of $\M$ with $1_{\M_i} = 1_\M$ for all $i$, whose union is ultraweakly dense in $\M$. Then the regions
\begin{align*}
C_i \coloneq C^{\M_i}\left( \om_1 \rvert_{\M_i}, \om_2 \rvert_{\M_i} \right)
\end{align*}
form an increasing net of regions, and
\begin{align}
C^\M(\om_1,\om_2) = \overline{\bigcup_i C_i}, \distH(C_i,C^\M(\om_1,\om_2)) \to 0.
\label{eq:ComparisonRegionIncreasingAlgebras}
\end{align}

\item\label{item:IRIS-DirectSums}\emph{(Direct sums)} For $\eta_1,\eta_2\in\Sn(\N)$, and $0<\la<1$,
\begin{align}
C^{\M\oplus\N}\left(\la\om_1\oplus(1-\la)\eta_1,\la\om_2\oplus(1-\la)\eta_2\right) = \la C^\M(\om_1,\om_2)+(1-\la)C^\N(\eta_1,\eta_2).
\label{eq:DirectSumOfPositiveRegions}
\end{align}
\end{enumerate}
\end{theorem}
\begin{proof}
\ref{item:IRISStateEqualityOrthogonalityExchange}
See \hyperref[prop:ComparisonRegionDistinguishability]{Proposition~\ref*{prop:ComparisonRegionDistinguishability}},
\hyperref[item:ComparisonRegionIdenticalStates]{items~\ref*{item:ComparisonRegionIdenticalStates}} and~\ref{item:ComparisonRegionOrthogonalStates}. The state exchange identity is obvious.

\ref{item:IRISNormContinuity}
For an effect $a$ and normal states $\om,\varphi$, we have
\begin{align*}
\abs{ (\om-\varphi)(a) } = \frac12 \abs{ (\om-\varphi)(2a-1) } \leq \frac12 \norm{ \om-\varphi }.
\end{align*}
Inserted into the definition of the Hausdorff metric, this yields \eqref{eq:PositiveRegionNormContinuity}.

\ref{item:IRISWeakLowerSemicontinuity} Let $C\coloneq C^\M(\om_1,\om_2)$ and $C_\alpha \coloneq C^\M(\om_{1\alpha},\om_{2,\alpha})$. For every effect $a$, the point $z=(\om_1(a),\om_2(a))\in C$ is the limit of $z_\alpha=(\om_{1,\alpha}(a),\om_{2,\alpha}(a))\in C_\alpha$ because the state nets converge weakly. Hence $d(z,C_\alpha) \to 0$, i.e. $C \subseteq \liminf_\alpha C_\alpha$, as claimed.

\ref{item:IRIS-DPI} By the properties of $T$, we have $T([0,1]_\N) \subseteq [0,1]_\M$, and hence the claimed inclusion of comparison regions. The other statements follow immediately.

\ref{item:IRIS-Ancilly} The map $\id_\M \otimes \varphi \colon \M \otimes \N \to \M$ is normal, positive, and unital, and maps the effect interval of $\M \otimes \N$ onto that of $\M$ because it sends $a\otimes1$ to $a$. Hence the claim follows from~\ref{item:IRIS-DPI}.

\ref{item:IRIS-JointConvexity} The inclusion follows immediately by inserting the definition of the comparison region. It can be strict because on the right hand side, the effects leading to points in $C^\M(\om_1,\om_2)$ and $C^\M(\varphi_1,\varphi_2)$ can be chosen independently.

\ref{item:IRIS-Martingale} It is clear that the net $(C_i)_i$ of regions is increasing. By Kaplansky's density theorem, the selfadjoint elements in the unit ball of $\bigcup_i\M_i$ are strongly dense in the selfadjoint elements of the unit ball of $\M$, hence $\bigcup_i[0,1]_{\M_i}$ is strongly dense in $[0,1]_\M$. As a strongly convergent bounded net is also ultraweakly convergent, normality of the states yields the closure identity in \eqref{eq:ComparisonRegionIncreasingAlgebras}.

We now show the Hausdorff limit $\distH(C_i,C) \to 0$, where $C \coloneq C^\M(\om_1,\om_2)$. Let $\eps>0$. By the closure identity and compactness of $C$, we find finitely many points $z_k\in C_{i_k}$, $k=1,\ldots,n$, such that $\bigcup_{k=1}^n B_\eps(z_k) \supseteq C$. By the directedness of the index set, there exists $i\geq i_1,\ldots,i_n$, so every point in $C$ has at most distance $\eps$ from $C_i$. As $C_i\subset C$ by construction, the claim about the Hausdorff limit follows.

\ref{item:IRIS-DirectSums} An effect in $\M\oplus\N$ is a pair $(a,b)$ of independently chosen effects in $\M$ and $\N$. Evaluating the two direct sum states on $(a,b)$ therefore gives exactly the Minkowski sum in \eqref{eq:DirectSumOfPositiveRegions}.
\end{proof}

We interpret this collection of properties as ample motivation for calling $C^\M$ the intrinsic relative information of states. Most items are clear analogues of number-valued state distinguishability measures such as relative entropies, replacing inequalities by inclusions and limits by Hausdorff limits. The term ``Martingale property'' in g) comes from the classical case, where densities of the restricted probability measures form martingales under a common reference measure. The intrinsic relative information expresses the corresponding approximation property through increasing comparison regions and their Hausdorff convergence.

Regarding the continuity properties of $C^\M$, joint norm continuity might appear to be a property that is too strong for relative information. However, $C^\M$ maps into a compact space. When composed with discontinuous functions into non-compact spaces, it will lead to the expected (dis-)continuity properties of information measures. We also note that $C^\M$ is not even separately weakly continuous if $\M$ is not atomic: Suppose $(\om_n)_n$ is a sequence of normal states on $\M$ converging weakly to~$\om$. If $C^\M$ were separately weakly continuous, the continuity of the isomorphism $\CC\cong\CE$ would imply $E^\M_1(\om_n,\om) = \frac12 \norm{ \om_n-\om } \to 0$. But by non-atomicity, there exists a sequence of normal states $\om_n\in\Sn(\M)$ converging weakly to $\om\in\Sn(\M)$ such that $\norm{ \om_n-\om } \not\to 0$~\cite[Lemma~2.1]{HoudayerUeda:2016}.

\medskip

The purpose of the intrinsic relative information is the comparison of state pairs on a given von Neumann algebra $\M$. We may however also wonder to what extent it is characteristic of $\M$, i.e. how much information about the observable algebra $\M$ is contained in it. To investigate this question, we first consider the range of $C^\M$.

\begin{lemma}[The range of the relative information]
\label{lemma:ComparisonRegionRealization}
\leavevmode
\begin{enumerate}
  \item\label{item:DiffuseComparisonRegionRangeFull} If $\M$ has no nonzero minimal projections (i.e. $\M$ is diffuse), then $\Ran C^\M=\CC$.
  \item\label{item:InfiniteDimensionalComparisonRegionRangeDense} If $\M$ is infinite-dimensional, then $\Ran C^\M$ contains every polygon in $\CC$ and is dense in $\CC$ for the Hausdorff metric.
\end{enumerate}
\end{lemma}
\begin{proof}
\ref{item:DiffuseComparisonRegionRangeFull}
We first show the claim for $\M=L^\infty((0,1))$ (with Lebesgue measure). Let $C\in\CC$. On the abelian von Neumann algebra
$\N_\mu\coloneq L^\infty([0,\infty),\mu_C)\oplus\Cl$, define the normal states
\begin{align}
 \om_1(f,a) \coloneq I_{\mu_C}(tf)+m_1^\perp(\mu_C)a, \quad \om_2(f,a) \coloneq I_{\mu_C}(f).
 \label{eq:CommutativeRealization}
\end{align}
By the formula for $C_{\mu_C}=C$ in
\hyperref[theorem:GeometricBijections]{Theorem~\ref*{theorem:GeometricBijections}}\,\ref{item:RegionSupportHomeomorphism},
we have $C^{\N_\mu}(\om_1,\om_2)=C$.
Coupling both states to the Lebesgue state on $L^\infty((0,1))$ preserves
this region by
\hyperref[theorem:PropertiesOfIRIS]{Theorem~\ref*{theorem:PropertiesOfIRIS}}\,\ref{item:IRIS-Ancilly}.
The tensor product $\N_\mu\otimes L^\infty((0,1))$
is abelian, diffuse, and acts on a separable Hilbert space, hence is
isomorphic to $L^\infty((0,1))$ by \cite[Theorem~3.2.4]{Sorin:}.
Transporting the product states through this normal isomorphism gives
normal states on $L^\infty((0,1))$ with comparison region $C$.

We now consider a general diffuse von Neumann algebra $\M$. The idea is to find a copy of $L^\infty((0,1))$ in a corner of $\M$, and use a normal conditional expectation to transfer the classical state pair constructed above. Choose a nonzero $\sigma$-finite projection $p\in\M$
and set $\mathcal{B} \coloneq p\M p$. By \cite[Lemma~2.1]{HoudayerUeda:2016}, the diffuse corner $\mathcal{B}$ admits a faithful normal state $\varphi$ with diffuse centraliser $\mathcal{B}_\varphi$.
Its restriction $\tau=\varphi\rvert_{\mathcal{B}_\varphi}$ is a faithful
normal tracial state, so the von Neumann algebra generated by its GNS construction is isomorphic to $\mathcal{B}_\varphi$ and diffuse.
By \cite[Theorem~5.4, (2)$\Rightarrow$(5)]{Thiel:2024}, there is a
positive element $h\in\mathcal{B}_\varphi$ with
$\tau(f(h))=\int_0^1 f(x) \dd x$ for every bounded Borel function
$f$ on $[0,1]$. Faithfulness of $\tau$ and spectral calculus identify
$L^\infty((0,1))$ with the von Neumann algebra $\N$ generated by $h$ and $p$.
Since $\N$ lies in the centraliser, Takesaki's theorem gives a normal
conditional expectation $E \colon \mathcal{B}\to\N$, and \hyperref[theorem:PropertiesOfIRIS]{Theorem~\ref*{theorem:PropertiesOfIRIS}}\,\ref{item:IRIS-DPI} applied to $T \colon \M\to\N$, $T(x)\coloneq E(pxp)$, yields $C^\M(\om_1\circ T,\om_2\circ T)=C^{L^\infty((0,1))}(\om_1,\om_2)=C$.

\ref{item:InfiniteDimensionalComparisonRegionRangeDense} As in \hyperref[example:BinaryClassicalComparisonRegions]{Example~\ref*{example:BinaryClassicalComparisonRegions}}, one sees that the range of $C^{\Cl^n}$, $n\in\Nl$, consists of all polygons with at most $2n$ vertices. If $\M$ is infinite-dimensional, its identity splits into $n$ nonzero pairwise orthogonal projections. This yields a normal conditional expectation from $\M$ onto their span $\Cl^n$, and \hyperref[theorem:PropertiesOfIRIS]{Theorem~\ref*{theorem:PropertiesOfIRIS}}~\ref{item:IRIS-DPI} implies that each polygon lies in $\Ran C^\M$. The polygons are dense in $\CC$ (see \cite[Theorem~1.8.16]{Schneider:2014}), which finishes the proof.
\end{proof}

This lemma has several important messages: First of all, it shows that every $C\in\CC$ is the comparison region of a pair of normal states on a von Neumann algebra, as mentioned before. This realisation is highly non-unique by part \ref{item:DiffuseComparisonRegionRangeFull} and can, for example, be given on a maximal abelian von Neumann algebra $L^\infty((0,1))$. In particular, every $C\in\CC$ has a classical model. Alternatively, any $C\in\CC$ can also be realised by state pairs on an arbitrary type II or type III algebra, both of which are diffuse.

The conclusion of this discussion is that the range of $C^\M$ contains only little information about~$\M$. The full relative information (the comparison region \emph{map}) contains much more information, as we show next. In preparation, recall that a Jordan ${}^*$-isomorphism is a linear bijection preserving the ${}^*$-operation and the symmetrised (Jordan) product $a\circ b = (ab+ba)/2$. Jordan ${}^*$-isomorphisms are positive, normal and preserve the unit \cite[proof of Theorem~3.4, Claim~2]{DoringHarding:2016}. The following result makes use of a theorem of Leung, Ng, and Wong \cite[Theorem~3.2]{LeungNgWong:2016}.

\begin{proposition}[The relative information $C^\M$ characterises $\M$ up to Jordan ${}^*$-isomorphism]
\label{prop:RecoveryFromComparisonRegions}
Let $\M$ and $\N$ be von Neumann algebras. A bijection $\Phi \colon \Sn(\M)\to \Sn(\N)$ satisfies
\begin{align}
C^\N(\Phi(\om_1),\Phi(\om_2)) = C^\M(\om_1,\om_2) \quad(\om_1,\om_2\in\Sn(\M))
\label{eq:IndexedComparisonRegionPreservation}
\end{align}
if and only if there is a Jordan ${}^*$-isomorphism
$\alpha \colon \N\to\M$ such that $\Phi(\om)=\om\circ\alpha$ for every
$\om\in\Sn(\M)$. This isomorphism is unique.
\end{proposition}
\begin{proof}
  Let $\alpha \colon\N\to\M$ be a Jordan ${}^*$-isomorphism. As it is normal, positive and unit-preserving, its pullback $\om\mapsto\om\circ\alpha$ is a bijection $\Sn(\M)\to\Sn(\N)$. These properties also imply $\alpha([0,1]_\N)=[0,1]_\M$, and \eqref{eq:IndexedComparisonRegionPreservation} follows.

  Conversely, consider a bijection $\Phi \colon \Sn(\M)\to\Sn(\N)$ satisfying \eqref{eq:IndexedComparisonRegionPreservation}. In view of \hyperref[prop:ComparisonRegionDistinguishability]{Proposition~\ref*{prop:ComparisonRegionDistinguishability}}\,\ref{item:ComparisonRegionTransitionProbabilities}, in particular all asymmetric transition probabilities between normal states are preserved by~$\Phi$. By \cite[Theorem~3.2(b)]{LeungNgWong:2016}, $\Phi$ is induced by a Jordan ${}^*$-isomorphism $\alpha \colon \N\to\M$. Uniqueness follows because normal states separate the points of $\M$.
\end{proof}

Every Jordan ${}^*$-isomorphism $\alpha \colon\M\to\N$ admits a central projection $z\in\N$ such that $a\mapsto z\alpha(a)$ is a ${}^*$-homomorphism and $a\mapsto(1-z)\alpha(a)$ is a ${}^*$-antihomomorphism. Hence in the case of factors, a Jordan ${}^*$-isomorphism is either a ${}^*$-isomorphism or a ${}^*$-anti-isomorphism \cite[Lemma~3.2]{Stormer:1965}. In the case of finite-dimensional von Neumann algebras, Jordan ${}^*$-isomorphism $\M\to\N$ implies the existence of a ${}^*$-isomorphism $\M\to\N$. So in this case, the full structure of $\M$ can be recovered from $C^\M$.
In general, however, $\M$ is not characterised up to ${}^*$-isomorphism by its relative information: The opposite algebra $\M^{\mathrm{op}}$ of $\M$ has the same positive cone, unit, and ultraweak topology as $\M$, hence the same normal states and effect interval. By composing states with the canonical map $\alpha \colon \M\to\M^{\mathrm{op}}$, we may identify $C^{\M^{\mathrm{op}}}$ and $C^\M$ as in \hyperref[prop:RecoveryFromComparisonRegions]{Proposition~\ref*{prop:RecoveryFromComparisonRegions}}, but there exist von Neumann algebras for which $\M^{\mathrm{op}}$ is not ${}^*$-isomorphic to~$\M$ \cite{Connes:1975}.

\section{State distinguishability measures}
\label{sec:DivergencesAndRelativeEntropy}

We now turn to the definition and characterisation of state distinguishability measures. These measures will be number-valued and hence more concrete than the intrinsic relative information. However, they will not be intrinsic themselves, but dependent on choices.

\subsection{Axioms and characterisation}

The basic idea is to consider families $(D^\M)_\M$ of maps
\begin{align}
\label{eq:SDM}
D^\M \colon \Sn(\M)^2 \to [0,+\infty] ,
\end{align}
one for each von Neumann algebra $\M$, such that $D^\M(\om_1,\om_2)$ can be interpreted as quantifying how well $\om_1$ can be distinguished from $\om_2$. This distinguishability does not have to be symmetric, i.e. $D^\M(\om_1,\om_2)\neq D^\M(\om_2,\om_1)$ in general. Let us consider the following axioms.

\clearpage

\begin{definition}[State distinguishability measures]
\label{def:SDM}
  A \emph{state distinguishability measure} is a family $(D^\M)_\M$ of maps \eqref{eq:SDM} satisfying the following conditions for arbitrary von Neumann algebras $\M,\N$ and arbitrary pairs $(\om_1,\om_2)\in\Sn(\M)^2$, $(\varphi_1,\varphi_2)\in\Sn(\N)^2$ of normal states:

\begin{enumerate}[label={(D\arabic*)},ref={(D\arabic*)}]
\item\label{item:StateRegionOrder} \emph{(Monotonicity in the comparison region)}
\begin{align}
C^\N(\varphi_1,\varphi_2)\subseteq C^\M(\om_1,\om_2)
\quad\Longrightarrow\quad
D^\N(\varphi_1,\varphi_2)\leq D^\M(\om_1,\om_2).
\label{eq:ComparisonRegionOrderForDivergences}
\end{align}

\item\label{item:StateRegionFiniteBinary} \emph{(Definiteness and finiteness on $\Cl^2$)} $D^\M(\om_1,\om_2)=0$ if and only if $\om_1=\om_2$, and
$D^{\Cl^2}(\om_1,\om_2)<\infty$ for any two faithful states $\om_1,\om_2\in\Sn(\Cl^2)$.

\item\label{item:StateRegionFlags} \emph{(Affinity under direct sums)}
For $0<\la<1$,
\begin{align*}
 D^{\M\oplus\N}(\la\om_1\oplus(1-\la)\varphi_1,\la\om_2\oplus(1-\la)\varphi_2)
 =\la D^\M(\om_1,\om_2)+(1-\la)D^\N(\varphi_1,\varphi_2).
\end{align*}

\item\label{item:StateRegionLSC} \emph{(Lower semicontinuity)} If $(\M_n)$ is a sequence of von Neumann algebras and $(\om_1^{(n)},\om_2^{(n)})$ a sequence of pairs of normal states such that $C^{\M_n}(\om_1^{(n)},\om_2^{(n)})\to C^\M(\om_1,\om_2)$ as $n\to\infty$ (in the Hausdorff metric), then
\begin{align}
D^\M(\om_1,\om_2) \leq \liminf_{n\to\infty} D^{\M_n}(\om_1^{(n)},\om_2^{(n)}) .
\end{align}
\end{enumerate}

\end{definition}

\paragraph{Justification of the axioms.} The first \hyperref[item:StateRegionOrder]{axiom \ref*{item:StateRegionOrder}} of monotonicity in the comparison region is crucial and natural: A larger comparison region $C^\M(\om_1,\om_2)$ is equivalent to better distinguishability of the state pair $(\om_1,\om_2)$ \eqref{eq:LargerRegionBetterDistinguishability}, so a state distinguishability measure ought to assign a larger value to state pairs with larger comparison regions. For matrix algebras, this is Gour's quantum Lorenz monotonicity axiom \cite{Gour:2026}, which is the starting point for his characterisation of quantum relative entropy. We adopt the same comparison principle for arbitrary von Neumann algebras and connect it to the IRIS map. The first part of the second \hyperref[item:StateRegionFiniteBinary]{axiom \ref*{item:StateRegionFiniteBinary}} demands that a state distinguishability measure ought to be able to detect when a state pair $(\om_1,\om_2)$ consists of two identical states, which clearly is a desirable feature. The second part of this axiom is required to rule out the trivial case that $D^\M(\om_1,\om_2)=+\infty$ whenever $\om_1\neq\om_2$.

The direct sum affinity \hyperref[item:StateRegionFlags]{axiom \ref*{item:StateRegionFlags}} demands that when classically mixing two state pairs $(\om_1,\om_2)$ and $(\varphi_1,\varphi_2)$, which can be tested by \emph{independent} tests (direct sum), their distinguishabilities should average. In quantum resource theory
\cite[Sec.~II, Eq.~(1)]{LiuYuTong:2019}, this property is known as flag additivity. The lower semicontinuity \hyperref[item:StateRegionLSC]{axiom \ref*{item:StateRegionLSC}} expresses stability under approximation:
If the distinguishability of a state pair exceeds a finite value $D^\M(\om_1,\om_2)>\delta$, then every pair with a sufficiently close comparison region also has distinguishability greater than $\delta$.

\medskip

Our perspective is that these four axioms are minimal requirements on a state distinguishability measure, as motivated by hypothesis tests. Depending on the desired properties, one may however well add additional axioms. Two prominent examples are the following.

\begin{enumerate}[start=5,label={(D\arabic*)},ref={(D\arabic*)}]
\item\label{item:StateTensorAdditivity} \emph{(Tensor additivity)}
For arbitrary von Neumann algebras $\M,\N$ and normal states
$\om_1,\om_2\in\Sn(\M)$ and $\varphi_1,\varphi_2\in\Sn(\N)$,
\begin{align}
 D^{\M\otimes\N}(\om_1\otimes\varphi_1,\om_2\otimes\varphi_2)
 =D^\M(\om_1,\om_2)+D^\N(\varphi_1,\varphi_2).
 \label{eq:TensorAdditivityAxiom}
\end{align}

\item\label{item:StateExpectationChainRule} \emph{(Conditional-expectation chain rule)}
Let $\N\subseteq\M$ be a unital inclusion of von Neumann algebras and
$T \colon \M\to\N$ a normal conditional expectation. For
$\om_1,\om_2\in\Sn(\M)$ with $\om_2\circ T=\om_2$,
\begin{align}
 D^\M(\om_1,\om_2)
 =D^\M(\om_1,\om_1\circ T)+D^\M(\om_1\circ T,\om_2).
 \label{eq:ConditionalExpectationChainRule}
\end{align}
\end{enumerate}
\ref{item:StateTensorAdditivity} expresses that $(D^\M)_\M$ is an extensive quantity that adds over coupled systems, and \ref{item:StateExpectationChainRule} splits distinguishability into what is visible on the subalgebra and what is lost under a coarse-graining that preserves the reference state \cite{Petz:1991}; see also \cite[Theorem~1.13]{OhyaPetz:2004} for the finite-dimensional case. We however define state distinguishability measures by the minimal list \ref{item:StateRegionOrder}--\ref{item:StateRegionLSC}, and mention \ref{item:StateTensorAdditivity} and \ref{item:StateExpectationChainRule} only sometimes as explicit additional features.

Having justified the physical meaning of the axioms, we now consider the mathematical implications of \ref{item:StateRegionOrder}--\ref{item:StateRegionLSC}. A direct and important consequence of \ref{item:StateRegionOrder} is that equal comparison regions $C^\N(\varphi_1,\varphi_2)=C^\M(\om_1,\om_2)$ give equal state distinguishability measures, i.e. $(D^\M)_\M$ factors through~$\CC$. That is, there exists a unique map $D \colon \CC\to[0,+\infty]$ such that
\begin{align}
\label{eq:FMFactorsThroughC}
\begin{tikzcd}[ampersand replacement=\&,column sep={3.5em,between origins},row sep={3em,between origins}]
 \Sn(\M)^2 \ar[rr, "D^{\M}"] \ar[dr, "C^{\M}"'] \& \& {[0,+\infty]} \\
 \& \CC \ar[ur, "D"'] \&
\end{tikzcd}
\qquad\qquad
 D^\M=D\circ C^\M.
\end{align}

In other words, a state distinguishability measure depends on $(\om_1,\om_2)\in\Sn(\M)^2$ only via their comparison region $C^\M(\om_1,\om_2)$ \cite{Gour:2026}, and it is apparent that the \emph{intrinsic} relative information $C^\M$ is the basic underlying structure, whereas $D^\M=D\circ C^\M$ is a scalar evaluation of it. The next theorem shows how we can easily rephrase the axioms \ref{item:StateRegionOrder}--\ref{item:StateRegionLSC} in terms of $D$ and classify all state distinguishability measures based on the information about $\CC$ collected in the previous section.

\begin{theorem}[Classification of state distinguishability measures by Radon measures]
\label{theorem:RegionDivergenceRepresentation}
State distinguishability measures $(D^\M)_\M$ are in bijection with positive
Radon measures $\nu$ on $(0,\infty)$ with $1\in\supp\nu$ via
\begin{align}
 D^\M(\om_1,\om_2)
 &=\int_{(0,\infty)}\bigl(E^\M_t(\om_1,\om_2)-E_{\Di}(t)\bigr)\dd\nu(t),
 \qquad \om_1,\om_2\in\Sn(\M),\quad E_{\Di}(t)=(1-t)_+.
 \label{eq:StateCurvatureRepresentation}
\end{align}
\end{theorem}
\begin{proof}
We consider the map $D \colon \CC\to[0,+\infty]$ coming from the factorisation $D^\M=D\circ C^\M$ in \eqref{eq:FMFactorsThroughC} and translate the \hyperref[item:StateRegionOrder]{axioms \ref*{item:StateRegionOrder}}--\ref{item:StateRegionLSC} into properties of $D$. By \hyperref[lemma:ComparisonRegionRealization]{Lemma~\ref*{lemma:ComparisonRegionRealization}}, every $C\in\CC$ is realised by a pair of normal states. Thus \ref{item:StateRegionOrder} is equivalent to $D$ being increasing under inclusion. By \hyperref[theorem:PropertiesOfIRIS]{Theorem~\ref*{theorem:PropertiesOfIRIS}}\,\ref{item:IRISStateEqualityOrthogonalityExchange}, the first part of \ref{item:StateRegionFiniteBinary} is equivalent to $D(C)=0\iff C=\Di$. By \hyperref[example:BinaryClassicalComparisonRegions]{Example~\ref*{example:BinaryClassicalComparisonRegions}}, the faithful binary states $\om_1=(v_1,1-v_1)$ and $\om_2=(v_2,1-v_2)$ realise precisely the parallelograms $P_v$ with $v\in(0,1)^2$. Hence the second part of \ref{item:StateRegionFiniteBinary} is equivalent to $D(P_v)<\infty$ for all such $v$. The direct sum identity in \hyperref[theorem:PropertiesOfIRIS]{Theorem~\ref*{theorem:PropertiesOfIRIS}}\,\ref{item:IRIS-DirectSums} shows that \ref{item:StateRegionFlags} is equivalent to affinity under Minkowski sums, namely
\begin{align*}
 D(\la C_1+(1-\la)C_0)=\la D(C_1)+(1-\la)D(C_0),
 \qquad C_0,C_1\in\CC,\quad 0<\la<1.
\end{align*}
Similarly, since every sequence $(C_n)$ in $\CC$ and its limit $C$ can be realised by normal state pairs, \ref{item:StateRegionLSC} is equivalent to Hausdorff lower semicontinuity of $D$.

We are therefore precisely in the situation of \hyperref[prop:ContinuousAffineFunctionals]{Proposition~\ref*{prop:ContinuousAffineFunctionals}}\,\ref{item:MonotoneAffineRegionRepresentation}, which implies that $D$ is of the form
\begin{align*}
 D(C)=\int_{(0,\infty)}\bigl(E_C(t)-E_{\Di}(t)\bigr)\dd\nu(t),
\end{align*}
with a unique positive Radon measure $\nu$ on $(0,\infty)$. Conversely, every such measure defines a map $D$ with these properties and hence a family satisfying \ref{item:StateRegionOrder}, the finiteness part of \ref{item:StateRegionFiniteBinary}, \ref{item:StateRegionFlags}, and \ref{item:StateRegionLSC}.

The only property that is not yet built into this characterisation is the definiteness $D(C)=0\iff C=\Di$. By construction, we have $D(\Di)=0$. Conversely, the function $E_C-E_{\Di}$ is nonnegative and has value
$\frac12 \norm{\om_1-\om_2}$ at $t=1$. If $1\in\supp\nu$, we therefore have $\om_1\neq\om_2\implies D^\M(\om_1,\om_2)>0$. If, on the other hand, $1\not\in\supp\nu$, choose $0<\eps<1$ small enough so that $\nu([1-\eps,1+\eps])=0$, and consider the states
$\om_1=(\frac{1-\eps}{2},\frac{1+\eps}{2})$ and $\om_2=(\frac12,\frac12)$ on $\M=\Cl^2$.
Then $E^\M_t(\om_1,\om_2)-E_{\Di}(t)=\frac12(\eps-\abs{t-1})_+$ has support $[1-\eps,1+\eps]$, hence $D^\M(\om_1,\om_2)=0$ although $\om_1\neq\om_2$. Thus definiteness of $D^\M$ is equivalent to $1\in\supp\nu$. This completes the proof.
\end{proof}

Given a convex function $f \colon (0,\infty)\to\Rl$, its second (distributional) derivative $\nu\coloneq f''$ is a Radon measure, and every Radon measure is of this form. The function $f$ is uniquely determined up to constant and linear terms. One may therefore express the state distinguishability measure given by $\nu$ also in terms of $f$, say with $f(1)=0$ to reduce the redundancy in this description. In case $f\in C^2((0,\infty))$, splitting the integral \eqref{eq:StateCurvatureRepresentation} at $t=1$ and substituting $t^{-1}\mapsto t$ in one integral allows us to rewrite \eqref{eq:StateCurvatureRepresentation} as
\begin{align}
  D^\M(\om_1,\om_2)
  &=
  \int_{[1,\infty)} f''(t)E^\M_t(\om_1,\om_2)\dd t
   +\int_{(1,\infty)}\frac{f''\!\left(\frac1t\right)}{t^3}E^\M_t(\om_2,\om_1)\dd t.
 \label{eq:SmoothTwoOrientedHockeySticks}
\end{align}
In case $f$ is not twice differentiable at $t=1$, an atom of $\nu=f''$ at that point contributes only to the first integral, not the second.

The integral formula \eqref{eq:SmoothTwoOrientedHockeySticks} is the definition of an \emph{$f$-divergence} put forward in \cite[Def.~2.11]{CorreaDaSilvaFroebLechnerSangaletti:2026} up to the point that $1\in\supp f''$ was not demanded there. Hence our \hyperref[def:SDM]{Definition~\ref*{def:SDM}} provides a characterisation of the definite (state distinguishing) $f$-divergences. It is customary to denote the state distinguishability measure given by a convex function $f$ by $D^\M_f$, although $D^\M_\nu$ would be more intrinsic.

\medskip

Sometimes one is interested in extending state distinguishability measures from normal states to normal positive functionals which are not necessarily normalised, i.e. extending $D_\nu^\M$ from $\Sn(\M)^2$ to $\M\stp^2$. The hockeystick divergences $E^\M_t$ extend to $\M\stp^2$ without changes, i.e. as $E^\M_t(\varphi_1,\varphi_2)=\sup_{0\leq a\leq 1}(\varphi_1(a)-t\varphi_2(a))$ (cf. Lemma~\ref{lemma:ECvsEM}). But while for states, $D_f^\M$ does not depend on affine terms in $f$, this changes when extended to functionals $\varphi_1,\varphi_2\in\M\stp$ with $\varphi_1(1)\neq\varphi_2(1)$. We here choose a convex
representative $f$ with $f''=\nu$, $f(1)=0$ and $f'_-(1)=1$. This defines the extension (still denoted by the same symbol)
\begin{align}\label{eq:DfMExtended}
  D_f^\M &\colon \M\stp \times \M\stp \to (-\infty,+\infty],
  \\
  D_f^\M(\varphi_1,\varphi_2)
  &\coloneq \varphi_1(1)-\varphi_2(1)
  +\int_{(0,1)}\bigl(E_t^\M(\varphi_1,\varphi_2)-\varphi_1(1)+t\varphi_2(1)\bigr)\dd\nu(t)
  +\int_{[1,\infty)}E_t^\M(\varphi_1,\varphi_2)\dd\nu(t).
  \nonumber
\end{align}
This extension is in agreement with \cite[Def.~2.11]{CorreaDaSilvaFroebLechnerSangaletti:2026}.

\begin{remark}[Alternative expressions for state distinguishability measures]
\label{remark:TwoHockeySticksAndClassicalFormula}
As any comparison region $C\in\CC$ can equivalently be described not only by its support curve $E_C$, but also by its slope measure $\mu_C$ or its lower boundary curve $L_C$, there are alternative ways of expressing \eqref{eq:StateCurvatureRepresentation} or its extension \eqref{eq:DfMExtended}, which we record here. Let $\varphi_1,\varphi_2\in\M\stp \setminus \{0\}$ and $f \colon (0,\infty)\to\Rl$ convex with $f(1)=0$, $f'_-(1)=1$. With the notation
\begin{align}\label{eq:fConventions}
  f(0)
  \coloneq
  \lim_{t\to0}f(t),\quad
  f_\infty\coloneq \lim_{t\to\infty}\frac{f(t)}{t}\in\Rl\cup\{+\infty\},\quad
  f^*(t)\coloneq tf\left(\tfrac1t\right),
\end{align}
and the comparison region $C\coloneq C^\M(\varphi_1/\varphi_1(1),\varphi_2/\varphi_2(1))$, we have
\begin{align}
 D_f^\M(\varphi_1,\varphi_2)
 &=\varphi_2(1)\int_{[0,\infty)}
 f\left(\frac{\varphi_1(1)}{\varphi_2(1)}r\right)\dd\mu_C(r)
   +\varphi_1(1)\bigl(1-m_1(\mu_C)\bigr)f_\infty,
 \label{eq:StateRegionGenerator}
 \\
 &=\varphi_1(1)\int_0^1
 f^*\left(\frac{\varphi_2(1)}{\varphi_1(1)}L_C'(x)\right)\dd x
   +\varphi_2(1)\bigl(1-L_C(1)\bigr)f(0).
\end{align}
At zero arguments the values are
$D_f^\M(\varphi_1,0)=\varphi_1(1)f_\infty$,
$D_f^\M(0,\varphi_2)=\varphi_2(1)f(0)$ and $D_f^\M(0,0)=0$,
with $0\cdot\infty=0$.
\end{remark}

Besides the defining properties \ref{item:StateRegionOrder}--\ref{item:StateRegionLSC} demanded in \hyperref[def:SDM]{Definition~\ref*{def:SDM}}, the properties of IRIS in \hyperref[theorem:PropertiesOfIRIS]{Theorem~\ref*{theorem:PropertiesOfIRIS}}, together with the representation in \hyperref[theorem:RegionDivergenceRepresentation]{Theorem~\ref*{theorem:RegionDivergenceRepresentation}}, imply the following additional properties of state distinguishability measures (see also \cite[Theorem~2.13]{CorreaDaSilvaFroebLechnerSangaletti:2026} for these properties of integral $f$-divergences):

\begin{corollary}[Properties of $f$-divergences]
\label{theorem:StateDivergenceProperties}

Let $f \colon (0,\infty)\to\Rl$ be convex with $f(1)=0$ and $f'_-(1)=1$, and let
$D_f^\M$ be given by \eqref{eq:DfMExtended} with $\nu=f''$.
For $\varphi_1,\varphi_2\in\M\stp$, with the conventions
\eqref{eq:fConventions}, we have:

\begin{enumerate}
\item \emph{(Bound)} We have
$\varphi_1(1)-\varphi_2(1)\leq D_f^\M(\varphi_1,\varphi_2)
\leq\varphi_2(1)f(0)+\varphi_1(1)f_\infty$.
Orthogonal positive normal functionals attain the upper bound.
\item \emph{(Convexity and semicontinuity)} The map $D_f^\M$ is jointly
convex and jointly weakly lower semicontinuous.
\item \emph{(State exchange)} $D_f^\M(\varphi_2,\varphi_1)
=D_{\widehat f}^\M(\varphi_1,\varphi_2)
+\bigl(2+\nu(\{1\})\bigr)\bigl(\varphi_2(1)-\varphi_1(1)\bigr)$.
Here $\widehat f(t)\coloneq f^*(t)+(2+\nu(\{1\}))(t-1)$ is the normalised dual generator, with $\widehat f(1)=0$ and $\widehat f'_-(1)=1$.
\item \emph{(Data processing)} If $T \colon \N\to\M$ is normal, unital and
positive, then
\begin{align*}
D_f^\N(\varphi_1\circ T,\varphi_2\circ T) \leq D_f^\M(\varphi_1,\varphi_2).
\end{align*}

Equality holds when $T$ is a normal conditional expectation from
$\N$ onto $\M\subseteq\N$.
\item \emph{(Martingale property)} Let $(\M_i)$ be an increasing net of
von Neumann subalgebras of $\M$ with the same unit and ultraweakly dense
union. Then
\begin{align*}
D_f^{\M_i}(\varphi_1\rvert_{\M_i},\varphi_2\rvert_{\M_i}) \to D_f^\M(\varphi_1,\varphi_2).
\end{align*}
\end{enumerate}
\end{corollary}
\begin{proof}

For the bound, use $E_t^\M(\varphi_1,\varphi_2)\leq\varphi_1(1)$
in \eqref{eq:DfMExtended}, together with
\begin{align*}
 f(0)=-1+\int_{(0,1)}t\dd\nu(t),\qquad
 f_\infty=1+\nu([1,\infty)).
\end{align*}
Orthogonal functionals have $E_t^\M(\varphi_1,\varphi_2)=\varphi_1(1)$
and hence attain the upper bound. Nonnegativity of the integrals gives
the lower bound.

Each integrand in \eqref{eq:DfMExtended} is nonnegative, convex and
jointly norm lower semicontinuous: the second is a supremum of continuous
linear functions, and the first can be written as $\sup_{0\leq a\leq1}\bigl(-\varphi_1(a)+t\varphi_2(a)\bigr)$ by replacing $a$ with $1-a$. Fatou's lemma implies joint norm lower semicontinuity of their sum. The epigraph of $D_f^\M$ is norm closed and convex, hence weakly closed by Hahn--Banach.

For exchange, note that $(f^*)'_-(1)=-f'_+(1)=-1-\nu(\{1\})$, so adding $(2+\nu(\{1\}))(t-1)$ gives $\widehat f$ and changes the generator integral by $(2+\nu(\{1\}))(\varphi_1(1)-\varphi_2(1))$, see also \cite[Thm.~2.13]{CorreaDaSilvaFroebLechnerSangaletti:2026}. The data processing inequality, including equality for conditional expectations, follows from \hyperref[theorem:PropertiesOfIRIS]{Theorem~\ref*{theorem:PropertiesOfIRIS}}. Also the Martingale property directly transfers from IRIS.
\end{proof}

\subsection{Classical and quantum divergences}

In the following examples and comparison theorem,
we restrict again to normal states. Generators differing by $c(t-1)$
therefore give the same divergence.

We now consider some explicit examples, and begin with the classical case of commutative von Neumann algebras. For a commutative von Neumann algebra $\M=L^\infty(X,\mu)$ given by a measure space $(X,\mu)$, the predual is given by non-negative functions $p\in L^1(X)$ as densities with respect to $\mu$. The quantities $D_f^\M$ then coincide with the classical $f$-divergences of their probability measures \cite[Def.~3]{SasonVerdu:2016}. More explicitly, if $\om_1,\om_2$ have probability densities $p_1,p_2$ with respect to $\mu$, then, for $f(1)=0$,
\begin{align}
 D_f^\M(\om_1,\om_2)
 =\int_{\{p_2>0\}}p_2(x) f\left(\frac{p_1(x)}{p_2(x)}\right)\dd\mu(x)
   +f_\infty\int_{\{p_2=0\}}p_1(x)\dd\mu(x),
 \label{eq:ClassicalDensityFdivergence}
\end{align}
with the conventions from \eqref{eq:fConventions} and $0\cdot\infty=0$. Hence the $f$-divergences discussed here are natural quantum generalisations of classical $f$-divergences.

\begin{example}[Examples of classical $f$-divergences]
\label{example:ClassicalFDivergences}
The following table lists some characteristic examples of $f$, with the classical integrals written for strictly positive probability densities $p_1,p_2$ as in \eqref{eq:ClassicalDensityFdivergence}. Each of the measures $\nu=f''$ has $1$ in its support and hence defines a state distinguishability measure on arbitrary von Neumann algebras.

\begin{table}[H]

\centering
\small

\renewcommand{\arraystretch}{1.5}
\setlength{\tabcolsep}{3pt}
\begin{tabular*}{\linewidth}{@{\extracolsep{\fill}}llll@{}}
\hline
\textbf{Classical divergence} & \textbf{Integral formula} & $\boldsymbol{f(t)}$ & $\boldsymbol{\nu=f''}$\\
\hline
Total variation & $\frac12\int_X \abs{p_1-p_2}\dd\mu$ & $(t-1)_+$ & $\delta_1$\\
Hellinger of order $\alpha$ & $\frac{1}{\alpha-1}\bigl(\int_X p_1^\alpha p_2^{1-\alpha}\dd\mu-1\bigr)$ & $\frac{t^\alpha-1}{\alpha-1}$ & $\alpha t^{\alpha-2}\dd t$\\
Squared Hellinger & $\int_X(\sqrt{p_1}-\sqrt{p_2})^2\dd\mu$ & $(\sqrt t-1)^2$ & $\frac{\dd t}{2t\sqrt t}$\\
Pearson $\chi^2$ & $\int_X\frac{(p_1-p_2)^2}{p_2}\dd\mu$ & $(t-1)^2$ & $2\dd t$\\
Kullback--Leibler & $\int_X p_1\log\big(\frac{p_1}{p_2}\big)\dd\mu$ & $t\log t$ & $\frac{\dd t}{t}$\\
Arimoto of order $\beta$ & $\frac{\beta}{\beta-1}\bigl(\int_X N_\beta(p_1,p_2)\dd\mu-2^{1/\beta}\bigr)$ & $\frac{\beta}{\beta-1}\bigl(N_\beta(t,1)-2^{1/\beta-1}(1+t)\bigr)$ & $\beta t^{\beta-2}(1+t^\beta)^{1/\beta-2}\dd t$\\
 & & $N_\beta(x,y)=(x^\beta+y^\beta)^{1/\beta}$ & \\
Perimeter & $2\bigl(\int_X\sqrt{p_1^2+p_2^2}\dd\mu-\sqrt{2}\bigr)$ & $2\sqrt{1+t^2}-\sqrt{2}(1+t)$ & $\frac{2\dd t}{(1+t^2)^{3/2}}$\\
\hline
\end{tabular*}
\label{tab:ClassicalFDivergenceExamples}
\end{table}

The parameters $\alpha$ and $\beta$ for the Hellinger and Arimoto divergences are positive and different from $1$.

\begin{itemize}
  \item \emph{(Hockey-stick divergences)} The hockeystick divergence at prior odds $t$ is related to the $f$-divergence with the measure $\nu=\delta_t$ by $D^\M_{\delta_t}(\om_1,\om_2)=E^\M_t(\om_1,\om_2)-(1-t)_+$. As $1$ lies in the support of $\nu$ only for $t=1$, only $E^\M_1$ is a state distinguishability measure. It is the total variation $\frac12 \norm{\om_1-\om_2}=E^\M_1(\om_1,\om_2)$.

  \item \emph{(Hellinger divergences)} The classical Hellinger divergence of order $\alpha>0$, $\alpha\neq1$, is a family of well-known classical divergences. The case $\alpha=\frac12$ is the squared Hellinger divergence, and the case $\alpha=2$ is the Pearson $\chi^2$ divergence. In the limit $\alpha\nearrow1$, the Hellinger divergence of order $\alpha$ converges to the Kullback--Leibler divergence, the classical relative entropy.

  Denoting the Hellinger divergence $H_\alpha$, the classical Rényi divergence is

\begin{align}
  R_\alpha(p_1,p_2)
  =
  \frac{1}{\alpha-1}\log\left(1+(\alpha-1)H_\alpha({p_1,p_2})\right).
\end{align}

In contrast to $H_\alpha$, the Rényi divergence is not an $f$-divergence because the nonlinear logarithm breaks the affinity \hyperref[item:StateRegionFlags]{axiom \ref*{item:StateRegionFlags}}.

\item \emph{(Arimoto divergences)} These divergences were constructed by Österreicher and Vajda \cite[p.~642]{OsterreicherVajda:2003} based on Arimoto’s entropy \cite{Arimoto:1971}. The functions $f_\beta=f_\beta^*$ are symmetric and have finite limiting values $f_\beta(0)=f_{\beta,\infty}<\infty$. Hence they define bounded symmetric quantum $f$-divergences with $D^\M_{f_\beta}(\om_1,\om_2)=D^\M_{f_\beta}(\om_2,\om_1)\leq 2f_\beta(0)$ (\hyperref[theorem:StateDivergenceProperties]{Corollary~\ref*{theorem:StateDivergenceProperties}}).

For $\beta=2$, the Arimoto divergence has an explicit geometrical meaning: It equals the perimeter of the comparison region minus the perimeter $2\sqrt{2}$ of the diagonal segment\footnote{The \emph{area} of $C$ does not define an $f$-divergence because it does not have the required affinity.}.
The formula for $C_{\mu_C}$ in \hyperref[theorem:GeometricBijections]{Theorem~\ref*{theorem:GeometricBijections}}\,\ref{item:RegionSupportHomeomorphism}
gives the width of the comparison region $C$ in a unit direction $u=(u_1,u_2)$ as
$m_1^\perp(\mu_C) \abs{u_1} + \int_0^\infty \abs{r u_1+u_2 } \dd\mu_C(r)$. Cauchy's perimeter formula
integrates this width over $u=(\cos\theta,\sin\theta)$,
$0\leq\theta\leq\pi$, and it follows that the perimeter of $C$ is $2m_1^\perp(\mu_C)+2\int_0^\infty\sqrt{1+r^2} \dd\mu_C(r)$.
The slope-measure formula \eqref{eq:MonotoneAffineRegionSlopeRepresentation} with $\beta=2$ then gives $D_{f_2}(C)=\abs{\partial C}-2\sqrt{2}$.\hfill$\qed$
\end{itemize}
\end{example}

We have already seen that all classical $f$-divergences have quantum extensions (i.e., extensions to arbitrary von Neumann algebras) by the integral formulas \eqref{eq:StateCurvatureRepresentation} or \eqref{eq:SmoothTwoOrientedHockeySticks}. An extension of a classical divergence to general von Neumann algebras is however not necessarily unique.
The \emph{Petz $f$-divergences} \cite{Petz:1985}
are alternative quantum extensions of classical divergences that are defined using relative modular operators \cite{Araki:1977}:
In the standard form of $\M$, let $\Om_j$ be the vector in the natural cone that implements $\om_j$, and denote the spectral measure of
$\Delta_{\om_2,\om_1}$ by $E^{\Delta_{\om_2,\om_1}}$. With the conventions from \eqref{eq:fConventions},
the Petz $f$-divergence takes the form
\cite[Definition~2.1 and Proposition~2.4]{Hiai:2018}
\begin{align}
  S_{f}^\M(\om_1,\om_2)
  &=\int_{(0,\infty)} f^*(t) \dd\langle\Om_1,E^{\Delta_{\om_2,\om_1}}(t)\Om_1\rangle +f(0)\,\om_2(1-\spt(\om_1))
         +f_\infty\,\om_1(1-\spt(\om_2)),
\end{align}
where $0\cdot\infty=0$. For commutative algebras, $S_f^\M=D_f^\M$.

This family includes in particular \emph{Araki's relative entropy}, given by the information function $f_0(t)=t\log t$,
\begin{align}
  S_{\mathrm{rel}}^\M(\om_1,\om_2)
  \coloneq S_{f_0}^\M(\om_1,\om_2)
  =\begin{cases}
     -\langle\Om_1,\log \Delta_{\om_2,\om_1} \,\Om_1\rangle,
       & \spt(\om_1)\leq\spt(\om_2),\\
     +\infty, & \spt(\om_1)\not\leq\spt(\om_2),
   \end{cases}
\end{align}
a quantum generalisation of the Kullback--Leibler divergence. A notable feature of relative entropy is that it is additive, i.e. satisfies \ref{item:StateTensorAdditivity}.

In the following theorem, we compare the Petz $f$-divergences and our $f$-divergences. The result shows that these two quantum generalisations of classical $f$-divergences are different from each other except for relative entropy and its reverse, and also shows that this discrepancy can be attributed to monotonicity \ref{item:StateRegionOrder} and additivity \ref{item:StateTensorAdditivity}.

In order to rule out the trivial case $f=0$, we here restrict to non-affine $f$.

\begin{theorem}[Comparison of Petz and integral $f$-divergences]
\label{thm:PetzIntegralCoincidence}
Let $f \colon (0,\infty)\to\Rl$ be non-affine and convex with $f(1)=0$. The following are equivalent:
\begin{enumerate}
  \item\label{item:PetzCoincidenceGenerators} There exist parameters $\alpha,\beta\geq0$, $\gamma\in\Rl$ with $\alpha+\beta>0$, such that $f(t)=\alpha f_0(t)+\beta f_0^*(t)+\gamma(t-1)$.
  \item\label{item:PetzCoincidenceEquality} $S_f^\M=D_f^\M$ on $\Sn(\M)^2$ for all von Neumann algebras $\M$.
  \item\label{item:PetzCoincidenceMonotonicity} $(S_f^\M)_\M$ satisfies the monotonicity \hyperref[item:StateRegionOrder]{axiom \ref*{item:StateRegionOrder}}.
  \item\label{item:PetzCoincidenceDistinguishability} $(S_f^\M)_\M$ is a state distinguishability measure.
  \item\label{item:PetzCoincidenceAdditivity} $(S_f^\M)_\M$ satisfies the additivity \hyperref[item:StateTensorAdditivity]{axiom \ref*{item:StateTensorAdditivity}}.
\end{enumerate}
\end{theorem}

The hardest part of this theorem is to show the implication \ref{item:PetzCoincidenceGenerators}\,$\Rightarrow$\,\ref{item:PetzCoincidenceEquality} for $\alpha=1$, $\beta=\gamma=0$, i.e. to show $S_{f_0}^\M=D_{f_0}^\M$. For matrix algebras, this follows from Frenkel's integral formula \cite{Frenkel:2023}, and the corresponding integral $f$-divergences were studied by Hirche and Tomamichel \cite{HircheTomamichel:2024}. For general von Neumann algebras, $S_{f_0}^\M=D_{f_0}^\M$ was proven independently in \cite[Theorem~3.19]{CorreaDaSilvaFroebLechnerSangaletti:2026} and \cite[Theorem~6.5]{KossmannSchwonnekLiuCheng:2026}, and, in the injective case, also by Van Luijk and Wilming \cite[Proposition~C.1]{VanLuijkWilming:2026}, and
Hiai, Mosonyi, and Tomamichel \cite[Section~V]{HiaiMosonyiTomamichel:2026}.

Gour \cite[Corollary~9]{Gour:2026} showed that for matrix algebras, relative entropy is characterised by (D1), (D5), a continuity property of its classical restriction, and a binary normalisation that breaks the symmetry between $f_0$ and $f_0^*$.

We now give the proof of the remaining implications in this theorem.

\begin{proof}
\ref{item:PetzCoincidenceGenerators}\,$\Rightarrow$\,\ref{item:PetzCoincidenceEquality} As explained above, this is known for $f=f_0$, and with the state exchange equality, it also follows for $f=f_0^*$. As affine terms in $f$ do not affect $\nu=f''$, \ref{item:PetzCoincidenceEquality} follows. As tensor additivity is a known property of the relative entropy and its reverse, also \ref{item:PetzCoincidenceGenerators}\,$\Rightarrow$\,\ref{item:PetzCoincidenceAdditivity} follows. For \ref{item:PetzCoincidenceGenerators}\,$\Rightarrow$\,\ref{item:PetzCoincidenceDistinguishability}, we note that $f''(t)=\tfrac{\alpha}{t}+\tfrac{\beta}{t^2}$ has $1$ in its support, so Theorem~\ref{theorem:RegionDivergenceRepresentation} gives \ref{item:PetzCoincidenceDistinguishability}, which implies \ref{item:PetzCoincidenceMonotonicity}.

\ref{item:PetzCoincidenceMonotonicity}\,$\Rightarrow$\,\ref{item:PetzCoincidenceEquality}: The monotonicity property \ref{item:PetzCoincidenceMonotonicity} implies that $S_f^\M$ factors through IRIS $C^\M$. As every $C\in\CC$ admits a classical model (Lemma~\ref{lemma:ComparisonRegionRealization}), and $S_f^\M=D_f^\M$ for commutative $\M$, we conclude \ref{item:PetzCoincidenceEquality}. It remains to show \ref{item:PetzCoincidenceEquality}\,$\Rightarrow$\,\ref{item:PetzCoincidenceGenerators} and \ref{item:PetzCoincidenceAdditivity}\,$\Rightarrow$\,\ref{item:PetzCoincidenceGenerators}. To this end, we note that \ref{item:PetzCoincidenceGenerators} is equivalent to $t^2 \dd\nu(t)=(\alpha t+\beta)\dd t$.

\ref{item:PetzCoincidenceEquality}\,$\Rightarrow$\,\ref{item:PetzCoincidenceGenerators}:
Fix an interval $0<a<b$. For $0\le \eps<\tfrac12$, take the states $\om_1,\om_{2,\eps}$ on $\M=M_2(\Cl)\oplus\Cl$ given by the density matrices
\begin{align*}
 \rho_1=\frac{1}{a+b+2}\left[\begin{pmatrix}a&0\\0&b\end{pmatrix}\oplus 2\right],
 \qquad
 \rho_{2,\eps}=\frac{1}{a+b+2}\left[\begin{pmatrix}1&\eps\\\eps&1\end{pmatrix}\oplus(a+b)\right].
\end{align*}
We will compare the two quantities $\delta_\eps F^\M=(a+b+2)\bigl[F^\M(\om_1,\om_{2,\eps})-F^\M(\om_1,\om_{2,0})\bigr]$, with $F^\M=S_f^\M,D_f^\M$, which coincide by \ref{item:PetzCoincidenceEquality}, to get information on $f$, namely to show $t^2 \dd\nu(t)=(\alpha t+\beta)\dd t$. On the matrix summand the relative modular operator acts as
\begin{align*}
 X\longmapsto
 \begin{pmatrix}1&\eps\\\eps&1\end{pmatrix}
 X\begin{pmatrix}a^{-1}&0\\0&b^{-1}\end{pmatrix},
\end{align*}
and an explicit calculation gives
\begin{align*}
 \delta_\eps S_f^\M
 =\frac12\sum_{x\in\{a,b\}}\left[
 (1+\eps)f\!\left(\frac{x}{1+\eps}\right)
 +(1-\eps)f\!\left(\frac{x}{1-\eps}\right)-2f(x)\right].
\end{align*}
By convexity, the right derivative $f'_+$ is differentiable on a set $R$ of full Lebesgue measure. At each $x\in R$, $\nu$ has no atom and $f$ admits a second-order Taylor expansion. In terms of the function $g(t) \coloneq t^2(f'_+)'(t)$, the quadratic coefficient of $(1+\eps)f(\tfrac{x}{1+\eps})$ at $\eps=0$ is $\tfrac12 g(x)$. Thus for $a,b\in R$,
\begin{align*}
 \lim_{\eps\downarrow0}\frac{\delta_\eps S_f^\M}{\eps^2}=\frac{g(a)+g(b)}{2}.
\end{align*}

We now compare this with the $f$-divergence $D^\M_f$. The matrix block of $(a+b+2)(\rho_1-t\rho_{2,\eps})$ is
$\left(\begin{smallmatrix}a-t&-\eps t\\-\eps t&b-t\end{smallmatrix}\right)$,
with eigenvalues $\frac12(a+b-2t\pm\sqrt{(b-a)^2+4\eps^2t^2})$. Summing their positive parts and subtracting the value at $\eps=0$ gives, by \eqref{eq:StateCurvatureRepresentation},
\begin{align*}
 \delta_\eps D_f^\M
 =
 \frac12\int_{(0,\infty)}
 \left(\sqrt{(b-a)^2+4\eps^2t^2}-\max\{b-a,\abs{2t-a-b}\}\right)_+ \dd\nu(t).
\end{align*}
By splitting this integral into integrals over $[a,b]$ and its complement, one calculates
\begin{align*}
 (b-a)\lim_{\eps\downarrow0}\frac{\delta_\eps D_f^\M}{\eps^2}
 =
 \int_{[a,b]}t^2 \dd\nu(t)
 =(b-a)\frac{g(a)+g(b)}{2},\qquad a,b\in R,\quad a<b,
\end{align*}
where we have used the assumption $D_f^\M=S_f^\M$. Splitting the interval at any $c\in R$ with $a<c<b$ yields
\begin{align*}
 g(c)=\frac{b-c}{b-a}g(a)+\frac{c-a}{b-a}g(b).
\end{align*}
This is the desired equation on $g(t) \coloneq t^2(f'_+)'(t)$. It expresses that the graph of $g$ is a straight line, i.e. $g(t)=\alpha t+\beta$ on $R$, and $t^2 \dd\nu(t)=(\alpha t+\beta) \dd t$ follows on all intervals with endpoints in the dense set $R$. This fixes the measure $\nu$ on $(0,\infty)$.

We have $x^2f''(x)=\alpha x+\beta$. Convexity on $(0,\infty)$ gives $\alpha,\beta\ge0$, and non-affineness gives $\alpha+\beta>0$. Integrating with $f(1)=0$ yields $f(x)=\alpha x\log x-\beta\log x+\gamma(x-1)$, as in \ref{item:PetzCoincidenceGenerators}.

\ref{item:PetzCoincidenceAdditivity}\,$\Rightarrow$\,\ref{item:PetzCoincidenceGenerators}:
On commutative algebras, $S_f^\M$ is the classical $f$-divergence, whose tensor additivity gives \ref{item:PetzCoincidenceGenerators} by \cite[Theorem~30, equation~(31)]{CruzCalmonYu:2026}.
\end{proof}

\begin{remark}[A sandwiched extension of the classical Hellinger divergences]\label{remark:Sandwich}
Let $\tfrac12\leq\alpha<\infty$, $\alpha\neq1$. For faithful density matrices on
$\M=M_d(\Cl)$, set
\begin{align*}
 \widetilde{H}_\alpha^{M_d(\Cl)}(\rho_1,\rho_2)
 \coloneq \frac{1}{\alpha-1}\left(
 \operatorname{Tr}\left[
 \bigl(\rho_2^{(1-\alpha)/(2\alpha)}\rho_1
       \rho_2^{(1-\alpha)/(2\alpha)}\bigr)^\alpha\right]-1\right).
\end{align*}
This expression is related to the sandwiched R\'enyi divergence $\widetilde{D}_\alpha^{M_d(\Cl)}$ \cite{MullerLennertDupuisSzehrFehrTomamichel:2013} by
\begin{align*}
 \widetilde{D}_\alpha^{M_d(\Cl)}
 =\frac{1}{\alpha-1}\log\!\bigl(1+(\alpha-1)\widetilde{H}_\alpha^{M_d(\Cl)}\bigr).
\end{align*}
For its extension to arbitrary von Neumann algebras using Araki--Masuda weighted $L^p$-spaces, we refer to the work of Berta, Scholz, and Tomamichel \cite[Sec.~4]{BertaScholzTomamichel:2018}. For an equivalent construction using Kosaki's $L^p$-spaces, see Jenčová \cite{Jencova:2018,Jencova:2021}. On $\M=L^\infty(X,\mu)$, this extension restricts exactly to the classical Hellinger divergence $H_\alpha$ of \hyperref[example:ClassicalFDivergences]{Example~\ref*{example:ClassicalFDivergences}}. At order $\tfrac12$, for general von Neumann algebras, it gives Uhlmann's root fidelity \eqref{eq:IntrinsicRootFidelity} as \cite[Lemma~9]{BertaScholzTomamichel:2018}.
\begin{align}
  \widetilde{H}_{1/2}^\M=2(1-\mathbb{F}^\M).
\end{align}
Here we point out that the sandwiched Hellinger divergences all violate the monotonicity \hyperref[item:StateRegionOrder]{axiom \ref*{item:StateRegionOrder}}. This can be seen from Gour's characterisation of relative entropy on matrix algebras as the unique divergence satisfying \ref{item:StateRegionOrder}, additivity under tensor products, normalisation to $\log 2$ on $\bigl((1,0),(\tfrac12,\tfrac12)\bigr)$ (diagonal density matrices), and a continuity requirement \cite[Corollary 9]{Gour:2026}. As the sandwiched Rényi divergence is additive, has the right normalisation, and satisfies the continuity requirement \cite[Lemma~13]{Gour:2026}, but does not coincide with relative entropy, it must violate \ref{item:StateRegionOrder}. The sandwiched Hellinger $\widetilde H_\alpha^{M_d(\Cl)}$ divergence is a strictly increasing function of $\widetilde{D}^{M_d(\Cl)}_\alpha$, and must therefore violate \ref{item:StateRegionOrder} as well. Moreover, $\widetilde{H}_\alpha$ cannot depend only on the comparison region. Otherwise, passing to a classical realisation of that region (\hyperref[lemma:ComparisonRegionRealization]{Lemma~\ref*{lemma:ComparisonRegionRealization}}) would give $\widetilde H_\alpha=D_{f_\alpha}$, with $f_\alpha(t)=(t^\alpha-1)/(\alpha-1)$, which satisfies \ref{item:StateRegionOrder}. At $\alpha=\tfrac12$, this shows that Uhlmann's root fidelity is not determined by the comparison region.\hfill$\qed$
\end{remark}

\section{A direct characterisation of relative entropy}
\label{sec:RegionIndependentCharacterization}

We now characterise Araki's relative entropy directly as a family of functions on normal states, independently of the comparison regions or IRIS. Already the classical Kullback--Leibler divergence is not only an $f$-divergence but also a Bregman divergence, and so it is useful to have an independent characterisation of relative entropy that does not rely on first characterising the class of divergences that one is interested in and then selecting the relative entropy from the class by an additional condition. To do so, we return to quantum hypothesis testing, and consider $n$ identical experiments, modelled by the tensor product algebra $\M\tp{n}$. By the quantum Stein lemma, relative entropy is the asymptotic rate of decay of the probability of a type-II error if the probability of a type-I error is bounded, i.e., for any $\eps \in (0,1)$ we have
\begin{align}
\lim_{n \to \infty} \left[ - \frac{1}{n} \ln \beta_\eps\left( \om_1\tp{n}, \om_2\tp{n} \right) \right] = S^{\M}_{\mathrm{rel}}(\om_1, \om_2) \,,
\end{align}
where $\beta_\eps$ is the minimal type-II error defined by
\begin{align}
\beta_\eps\left( \om_1\tp{n}, \om_2\tp{n} \right) \coloneq \inf_{p \in \CP(\M\tp{n}) \colon \om_1\tp{n}(\1-p) \leq \eps} \om_2\tp{n}(p) \,.
\end{align}
Note that collective testing is allowed, i.e., we do not require that the tests have tensor product form $p\tp{n}$.

The quantum Stein lemma has been shown for matrix algebras~\cite{HiaiPetz:1991,OgawaNagaoka:2000}, including for more general testing situations where the tensor product $\om_2\tp{n}$ is replaced by a state from a convex set~\cite{Lami:2025,HayashiYamasaki:2025} or where some of the factors in the tensor product $\om_1\tp{n}$ are replaced by other states~\cite{MazzolaSutterRenner:2026}, and generalised to general von Neumann algebras in a recent preprint~\cite{Gao:2026}. Conversely, the relative entropy for matrix algebras has been characterised by Matsumoto~\cite{Matsumoto:2010} as the unique quantity fulfilling asymptotic testing bounds, and the required conditions have been weakened by Wilming, Gallego and Eisert~\cite{WilmingGallegoEisert:2017}. Matsumoto's proof has been extended to arbitrary von Neumann algebras in a recent preprint~\cite{Longo:2026}, but the axioms assumed there can be weakened substantially. In particular, no separate (semi-)continuity assumption is required at all. Namely, we will show
\begin{theorem}[Axiomatic characterisation of relative entropy]
\label{thm:RelativeEntropyCharacterization}
For each von Neumann algebra $\M$, let $D^\M \colon \Sn(\M) \times \Sn(\M) \to [0,\infty]$ be a nonnegative functional of pairs of normal states $\om_1,\om_2$. Suppose the family $(D^\M)_\M$ satisfies the following conditions:
\begin{enumerate}
\item \emph{(Data processing inequality, DPI)} Let $T \colon \N \to \M$ be a normal unital completely positive map. Then
\begin{align}
D^\N\left( \om_1 \circ T, \om_2 \circ T \right) \leq D^\M(\om_1, \om_2) \,.
\end{align}

\item \emph{(Asymptotic tensor-power subadditivity, ATPS)}
\begin{align}
\liminf_{n \to \infty} \frac{1}{n} D^{\M\tp{n}}\left( \om_1\tp{n}, \om_2\tp{n} \right) \leq D^\M(\om_1, \om_2) \,.
\end{align}

\item \emph{(Asymptotic perturbed superadditivity, APSA)} Let $(\om_{1,(n)})_{n \in \Nl}$ be a sequence of normal states $\om_{1,(n)} \in \Sn(\M\tp{n})$ with $\lim_{n \to \infty} \norm{ \om_{1,(n)} - \om_1\tp{n} } = 0$. Then
\begin{align}
D^\M(\om_1, \om_2) \leq \liminf_{n \to \infty} \frac{1}{n} D^{\M\tp{n}}\left( \om_{1,(n)}, \om_2\tp{n} \right) \,.
\end{align}

\item \emph{(Normalisation)} For $\M = \Cl^2$, it holds that
\begin{align}
D^{\Cl^2}((1,0), (1/2,1/2)) = \ln 2 \,.
\end{align}
\end{enumerate}
Then $D^\M(\om_1, \om_2) = S^{\M}_{\mathrm{rel}}(\om_1, \om_2)$ is equal to Araki's relative entropy.
\end{theorem}
All of the conditions are very natural. The DPI condition expresses the principle that the distinguishability of two states cannot increase under a physical operation, which is described by such a map. The ATPS condition ensures that the asymptotic distinguishability per copy of independently prepared states does not exceed their single-copy distinguishability, and the APSA condition ensures that asymptotically vanishing perturbations of tensor-product states cannot reduce the asymptotic distinguishability per copy below its single-copy value. Choosing a tensor product $\om_{1,(n)} = \om_1\tp{n}$, DPI, ATPS and APSA imply tensor-power additivity: $D^{\M\tp{n}}\left( \om_1\tp{n}, \om_2\tp{n} \right) = n D^\M(\om_1, \om_2)$, but to obtain APSA from additivity also a semicontinuity condition would need to be imposed. Finally, the normalisation condition both excludes the trivial cases $D^\M \equiv \infty$ and $D^\M \equiv 0$ and fixes the overall scale.

Of course, Araki's relative entropy satisfies all conditions, with APSA following from norm lower semicontinuity and superadditivity $S^{\M \otimes \N}_\mathrm{rel}(\varphi, \psi_\M \otimes \psi_\N) \geq S^\M_\mathrm{rel}(\varphi_\M, \psi_\M) + S^\N_\mathrm{rel}(\varphi_\N, \psi_\N)$ (where $\varphi_\M \coloneq \varphi( \, \cdot \otimes 1_\N )$ and $\varphi_\N \coloneq \varphi( 1_\M \otimes \cdot \, )$ are the marginals of $\varphi$), which in turn is a simple consequence of the conditional-expectation chain rule \ref{item:StateExpectationChainRule} satisfied by relative entropy, see for example~\cite{Petz:1991,Hiai:2018}. On the other hand, our list is a minimal set of conditions: if any one of them is not fulfilled, there are divergences $D^\M$ different from relative entropy that satisfy all the other ones, and we show this in \hyperref[prop:MinimalityOfAxioms]{Proposition~\ref*{prop:MinimalityOfAxioms}} at the end of this section.

The main part of the proof of \hyperref[thm:RelativeEntropyCharacterization]{Theorem~\ref*{thm:RelativeEntropyCharacterization}} is the construction of two families of maps corresponding to tests and \emph{reverse tests} introduced by Matsumoto, which allow us to obtain upper and lower bounds on $D^\M$ in terms of Araki relative entropy. While various parts of the construction have already been generalised from matrix algebras to general von Neumann algebras, most of them make assumptions that are substantially stronger than necessary, and in particular stronger than what we would like to admit. One of the theorems that we can use was shown by Pautrat and Wang~\cite{PautratWang:2023}, who constructed tests satisfying given type-I and -II error bounds, generalising results for matrix algebras by Ke Li~\cite{Li:2014}. They proved
\begin{theorem}[{\cite[Theorem~1 and Remark~2]{PautratWang:2023}}]
\label{thm:TestChoice}
Let $\M$ be a von Neumann algebra, and $\om_1, \om_2 \in \Sn(\M)$ two normal states on $\M$. For any $\eps > 0$, there exists a projection $p \in \M$ such that
\begin{align}
\om_1(p) \leq \eps \,, \quad \om_2(\1-p) \leq \left\langle \Om_2, E^{\Delta_{\om_1,\om_2}}_{(\eps, \infty)} \Om_2 \right\rangle \,,
\end{align}
where $E^{\Delta_{\om_1,\om_2}}$ is the spectral measure of the relative modular operator $\Delta_{\om_1,\om_2}$ and $\Om_2$ is the implementing vector of $\om_2$ in the natural positive cone.
\end{theorem}
An almost immediate consequence of this theorem is the following lemma, which also enters the proof of the quantum Stein lemma (in the matrix case):
\begin{lemma}[Asymptotic testing bound]
\label{lemma:ProjectionExistence}
Let $\M$ be a von Neumann algebra and let $\om_1, \om_2 \in \Sn(\M)$ be two normal states on $\M$. Then there exists a sequence of projections $(p_n)_{n \in \Nl}$ with $p_n \in [0,1]_{\M\tp{n}}$ such that
\begin{align}
\lim_{n \to \infty} \om_1\tp{n}(p_n) = 1 \,, \quad \limsup_{n \to \infty} \frac{1}{n} \ln\left[ \om_2\tp{n}(p_n) \right] \leq - S^{\M}_{\mathrm{rel}}(\om_1, \om_2) \,.
\end{align}
Here, the inequality is understood in the extended-real sense, with the convention $\ln 0 = -\infty$.
\end{lemma}
\begin{proof}
If $\om_1 = \om_2$, the assertion is trivially satisfied for $p_n = \1$. Hence we may assume that $S^{\M}_{\mathrm{rel}}(\om_1, \om_2) \in (0,\infty]$. Let $\nu$ be the spectral measure of $\Delta_{\om_2,\om_1}$ in the implementing vector $\Om_1$ of $\om_1$, and let $X_1,X_2,\ldots$ be independent, identically distributed random variables whose common law is the pushforward of $\nu$ under the map $\la \mapsto - \ln \la$, with the convention $- \ln 0 = + \infty$.

By the definition of relative entropy, we have
\begin{align}
\mathbb{E} X_1 = S^{\M}_{\mathrm{rel}}(\om_1, \om_2) \,,
\end{align}
and the negative part $X_1^- \coloneq - \min(X_1,0)$ of $X_1$ is integrable, since
\begin{align}
\mathbb{E} X_1^- = \int_{(1,\infty)} \ln \la \dd \nu(\la) \leq \int_{[0,\infty)} \la \dd \nu(\la) = \om_2(\spt(\om_1)) \leq 1 \,.
\end{align}
Hence, also the truncations $\min(X_1,K)$ are integrable for any $K > 0$. Now choose $R \in \left( 0, S^{\M}_{\mathrm{rel}}(\om_1, \om_2) \right)$. By monotone convergence, we have
\begin{align}
\lim_{K \to \infty} \mathbb{E} \min(X_1,K) = \mathbb{E} X_1 = S^{\M}_{\mathrm{rel}}(\om_1, \om_2) \,,
\end{align}
and thus there exists some $K > 0$ with $\mathbb{E} \min(X_1,K) > R$. Since the truncations $\min(X_j,K)$ are independent, identically distributed and integrable, the weak law of large numbers yields
\begin{align}
\limsup_{n \to \infty} \mathbb{P}\left( \frac{1}{n} \sum_{j=1}^n X_j < R \right) \leq \limsup_{n \to \infty} \mathbb{P}\left( \frac{1}{n} \sum_{j=1}^n \min(X_j,K) < R \right) = 0 \,.
\end{align}
Employing the tensor product property of the relative modular operator and the spectral theorem, this implies
\begin{align}
\lim_{n \to \infty} \left\langle \Om_1\tp{n}, E^{\Delta_{\om_2\tp{n},\om_1\tp{n}}}_{(\mathe^{-nR},\infty)} \Om_1\tp{n} \right\rangle = \lim_{n \to \infty} \mathbb{P}\left( \frac{1}{n} \sum_{j=1}^n X_j < R \right) = 0 \,.
\end{align}
Applying \hyperref[thm:TestChoice]{Theorem~\ref*{thm:TestChoice}} with $\eps = \mathe^{-nR}$ to $\om_2\tp{n}$ and $\om_1\tp{n}$, we therefore obtain projections $p_n^{(R)}$ satisfying
\begin{align}
\om_2\tp{n}\left( p_n^{(R)} \right) \leq \mathe^{-nR} \,, \quad \om_1\tp{n}\left( p_n^{(R)} \right) \geq 1 - \left\langle \Om_1\tp{n}, E^{\Delta_{\om_2\tp{n},\om_1\tp{n}}}_{(\mathe^{-nR},\infty)} \Om_1\tp{n} \right\rangle \to 1 \quad (n \to \infty) \,.
\end{align}

To obtain the required projections $p_n$, we apply a diagonal argument. Choose a monotonically increasing sequence $(R_k)_{k \in \Nl}$ with $R_k \in \left( 0, S^{\M}_{\mathrm{rel}}(\om_1, \om_2) \right)$ for all $k \in \Nl$ and $\lim_{k \to \infty} R_k = S^{\M}_{\mathrm{rel}}(\om_1, \om_2)$, and a strictly increasing sequence $(N_k)_{k \in \Nl}$ of integers such that
\begin{align}
\om_1\tp{n}\left( p_n^{(R_k)} \right) \geq 1 - \frac{1}{k} \,, \quad n \geq N_k \,.
\end{align}
We set $p_n \coloneq p_n^{(R_k)}$ for $n \in [N_k, N_{k+1})$ and choose arbitrary projections for $n < N_1$. Then it holds that
\begin{align}
\lim_{n \to \infty} \om_1\tp{n}(p_n) = 1 \,, \quad \limsup_{n \to \infty} \frac{1}{n} \ln\left[ \om_2\tp{n}(p_n) \right] \leq - \lim_{k \to \infty} R_k = - S^{\M}_{\mathrm{rel}}(\om_1, \om_2) \,,
\end{align}
and we obtain the conclusion.
\end{proof}

This already concludes the construction of the required tests, which allow us to prove a lower bound on $D^\M$. The reverse tests which are needed for an upper bound are much harder to obtain, and need some preparatory work. First, we show that a small hockeystick divergence $E^\M_t(\om_1, \om_2) = \norm{ ( \om_1 - t \om_2 )_+ }$ allows us to construct a state $\widetilde{\om} \leq t \om_2$ that is close to $\om_1$ in norm, and second, we prove that hockeystick divergences for tensor products obey a 0-1 law. Both of these lemmas are needed to obtain a family of states whose asymptotic per copy max-relative entropy with respect to $\om_2$ is bounded by the relative entropy. Using this family, we then follow Matsumoto and construct reverse tests, which are maps from classical distributions on two outcomes to quantum states.
\begin{lemma}[Approximation by dominated functionals]
\label{lemma:FunctionalBoundedHockeystick}
Let $\M$ be a von Neumann algebra, $\om \in \Sn(\M)$ a normal state on $\M$, and $\psi \in \M\stp$ a normal positive linear functional. There exists $\widetilde{\om} \in \M\stp$ with
\begin{align}
1 - \delta \leq \widetilde{\om}(\1) \leq 1 \,, \quad \widetilde{\om} \leq \psi \,, \quad \norm{ \widetilde{\om} - \om } \leq 2 \sqrt{\delta} \,,
\end{align}
where $\delta = \norm{ (\om - \psi)_+ } = (\om - \psi)_+(\1)$. If $\psi(\1) \geq 1$, we may alternatively choose $\widetilde{\om}(\1) = 1$ together with the bound $\norm{ \widetilde{\om} - \om } \leq 2 \sqrt{\delta} + \delta$.
\end{lemma}
\begin{proof}
Let $\chi \coloneq \psi + ( \om - \psi )_+ = \om + ( \om - \psi )_-$, such that $\om, \psi \leq \chi$ and $\delta = \chi(\1) - \psi(\1)$. By Sakai's noncommutative Radon--Nikodým theorem, there exists a positive contraction $c \in [0,1]_\M$ such that $\psi(x) = \chi(c x c)$ for all $x \in \M$. Define $\widetilde{\om}(x) \coloneq \om(c x c)$, which clearly satisfies $\widetilde{\om}(\1) = \om(c^2) \leq 1$. Moreover, for every $x \in \M_+$ it holds that
\begin{align}
\widetilde{\om}(x) = \om(c x c) = \chi(c x c) - ( \om - \psi )_-(c x c) \leq \chi(c x c) = \psi(x) \,,
\end{align}
such that $\widetilde{\om} \leq \psi$. It follows also that $1 - \widetilde{\om}(\1) = \om(\1 - c^2) \leq \chi(\1 - c^2) = \chi(\1) - \psi(\1) = (\om - \psi)_+(\1) = \delta$. To show the norm bound, consider $x \in \M$ with $\norm{x} \leq 1$, and compute
\begin{align}
\abs{ \widetilde{\om}(x) - \om(x) } = \abs{ \om(c x c - x) } \leq \abs{ \om( (\1-c) x ) } + \abs{ \om( c x (\1-c) ) } \,.
\end{align}
By the Cauchy--Schwarz inequality, we obtain
\begin{align}
\abs{ \om( (\1-c) x ) }^2 \leq \om( (\1-c)^2 ) \om( x^* x ) \leq \om( \1-c^2 ) \om(\1) \leq \delta \,,
\end{align}
and analogously
\begin{align}
\abs{ \om( c x (\1-c) ) }^2 \leq \om(c^2) \om( (\1-c) x^* x (\1-c) ) \leq \om(\1) \om( (\1-c)^2 ) \leq \delta \,.
\end{align}
Combining both and taking the supremum, it follows that
\begin{align}
\norm{ \widetilde{\om} - \om } = \sup_{x \in \M \colon \norm{x} \leq 1} \abs{ \widetilde{\om}(x) - \om(x) } \leq 2 \sqrt{\delta} \,.
\end{align}
This shows the first part. For the second, assume $\psi(\1) \geq 1$ and $\widetilde{\om}(\1) < 1$, define $t \coloneq [ 1 -\widetilde{\om}(\1) ] / [ \psi(\1) - \widetilde{\om}(\1) ] \in (0,1]$, and set $\widehat{\om} \coloneq (1-t) \widetilde{\om} + t \psi$. It follows that
\begin{align}
\widetilde{\om} = (1-t) \widetilde{\om} + t \widetilde{\om} \leq (1-t) \widetilde{\om} + t \psi = \widehat{\om} \leq (1-t) \psi + t \psi = \psi
\end{align}
and $\widehat{\om}(\1) = (1-t) \widetilde{\om}(\1) + t \psi(\1) = 1$. Furthermore, we compute
\begin{align}
\norm{ \widehat{\om} - \widetilde{\om} } = \widehat{\om}(\1) - \widetilde{\om}(\1) = 1 - \widetilde{\om}(\1) \leq \delta \,,
\end{align}
and thus with the triangle inequality $\norm{ \widehat{\om} - \om } \leq 2 \sqrt{\delta} + \delta$, and the conclusion follows by taking $\widehat{\om}$ instead of $\widetilde{\om}$.
\end{proof}
This lemma is a variant of the smoothing lemma for the max-relative entropy~\cite[Lemma~4.5]{FawziGaoRahaman:2026}, which has both slightly different assumptions and different assertions.

The 0-1 law for hockeystick divergences is the following:
\begin{lemma}[Zero–one law for hockeystick divergences]
\label{lemma:Hockeystick01}
Let $\M$ be a von Neumann algebra, and $\om_1,\om_2 \in \Sn(\M)$ two normal states on $\M$. Then it holds that
\begin{align}
\lim_{n \to \infty} E_{\mathe^{n a}}\left( \om_1\tp{n}, \om_2\tp{n} \right) = \lim_{n \to \infty} \left( \om_1\tp{n} - \mathe^{n a} \om_2\tp{n} \right)_+(\1) = \begin{cases} 0 & a > S^{\M}_{\mathrm{rel}}(\om_1, \om_2) \,, \\ 1 & 0 \leq a < S^{\M}_{\mathrm{rel}}(\om_1, \om_2) \,. \end{cases}
\end{align}
\end{lemma}
\begin{proof}
Let $F_n(a) \coloneq E_{\mathe^{n a}}\left( \om_1\tp{n}, \om_2\tp{n} \right) \in [0,1]$, which is a monotonically decreasing function of $a$. For $a \in \left[ 0, S^{\M}_{\mathrm{rel}}(\om_1, \om_2) \right)$, choose $b \in \left( a, S^{\M}_{\mathrm{rel}}(\om_1, \om_2) \right)$. By \hyperref[lemma:ProjectionExistence]{Lemma~\ref*{lemma:ProjectionExistence}}, there exist projections $p_n \in \M\tp{n}$ such that
\begin{align}
\lim_{n \to \infty} \om_1\tp{n}(p_n) = 1 \,, \quad \om_2\tp{n}(p_n) \leq \mathe^{-n b}
\end{align}
for sufficiently large $n$. Hence, using the variational characterisation of the hockeystick divergence, we obtain
\begin{align}
1 \geq F_n(a) \geq \om_1\tp{n}(p_n) - \mathe^{n a} \om_2\tp{n}(p_n) \geq \om_1\tp{n}(p_n) - \mathe^{-n(b-a)} \to 1 \quad (n \to \infty) \,,
\end{align}
which is the second limit.

For $a > S^{\M}_{\mathrm{rel}}(\om_1, \om_2)$, the relative entropy is necessarily finite. By the upper bound \cite[Theorem~3.10]{CorreaDaSilvaFroebLechnerSangaletti:2026} and the additivity of relative entropy, we have
\begin{align}
\int_0^\infty F_n(t) \dd t = \frac{1}{n} \int_1^\infty \frac{1}{s} E_s\left( \om_1\tp{n}, \om_2\tp{n} \right) \dd s \leq \frac{1}{n} D^{\M\tp{n}}_{f_0} \left( \om_1\tp{n}, \om_2\tp{n} \right) \leq S^{\M}_{\mathrm{rel}}(\om_1, \om_2) + \frac{1}{n} \,,
\end{align}
where $D^\M_{f_0}$ is the $f$-divergence with the information function $f_0(t) = t \ln t$. Because $F_n$ is monotonically decreasing, this yields
\begin{align}
S^{\M}_{\mathrm{rel}}(\om_1, \om_2) + \frac{1}{n} \geq \int_0^a F_n(t) \dd t \geq \int_0^{S^{\M}_{\mathrm{rel}}(\om_1, \om_2)} F_n(t) \dd t + \left[ a - S^{\M}_{\mathrm{rel}}(\om_1, \om_2) \right] F_n(a) \,.
\end{align}
Moreover, since $F_n(t) \to 1$ for every $0 \leq t < S^{\M}_{\mathrm{rel}}(\om_1, \om_2)$ and $F_n(t) \in [0,1]$, dominated convergence yields
\begin{align}
\lim_{n \to \infty} \int_0^{S^{\M}_{\mathrm{rel}}(\om_1, \om_2)} F_n(t) \dd t = \int_0^{S^{\M}_{\mathrm{rel}}(\om_1, \om_2)} \dd t = S^{\M}_{\mathrm{rel}}(\om_1, \om_2) \,.
\end{align}
It follows that
\begin{align}
0 \leq \left[ a - S^{\M}_{\mathrm{rel}}(\om_1, \om_2) \right] \limsup_{n \to \infty} F_n(a) \leq S^{\M}_{\mathrm{rel}}(\om_1, \om_2) - \lim_{n \to \infty} \int_0^{S^{\M}_{\mathrm{rel}}(\om_1, \om_2)} F_n(t) \dd t = 0 \,,
\end{align}
and we obtain the first limit and the conclusion.
\end{proof}
The 0-1 law for hockeystick divergences is contained in~\cite[Theorem~1.2]{Gao:2026}, but the proof uses the identification of $D^\M_{f_0}$ with the relative entropy, which was shown in~\cite[Theorem~3.21]{CorreaDaSilvaFroebLechnerSangaletti:2026}. As we have seen, the upper bound~\cite[Theorem~3.10]{CorreaDaSilvaFroebLechnerSangaletti:2026} is in fact sufficient.

The following proposition is a part of the so-called \emph{asymptotic equipartition property}, which for general von Neumann algebras is only known under much more restrictive assumptions~\cite[Theorem~1.1]{FawziGaoRahaman:2026}.
\begin{proposition}[Asymptotic approximation in max-relative entropy]
\label{prop:DmaxApproximation}
Let $\M$ be a von Neumann algebra, and $\om_1,\om_2 \in \Sn(\M)$ two normal states on $\M$ with finite relative entropy $S^{\M}_{\mathrm{rel}}(\om_1, \om_2) < \infty$. There exists a normal state $\widetilde{\om}_{1,(n)} \in \Sn(\M\tp{n})$ such that $D^{\M\tp{n}}_{\max}\left( \widetilde{\om}_{1,(n)}, \om_2\tp{n} \right) < \infty$ for each $n \in \Nl$ and
\begin{align}
\lim_{n \to \infty} \norm{ \widetilde{\om}_{1,(n)} - \om_1\tp{n} } = 0 \,, \quad \limsup_{n \to \infty} \frac{1}{n} D^{\M\tp{n}}_{\max}\left( \widetilde{\om}_{1,(n)}, \om_2\tp{n} \right) \leq S^{\M}_{\mathrm{rel}}(\om_1, \om_2) \,,
\end{align}
where the max-relative entropy is defined by
\begin{align}
D^\M_{\max}(\om_1, \om_2) \coloneq \inf_{\la > 0 \colon \om_1 \leq \la \om_2} \ln \la \,,
\end{align}
and can be infinite if $\om_1$ is not dominated by any multiple of $\om_2$.
\end{proposition}
\begin{proof}
We construct a sequence of approximants from above. For $k \in \Nl$, let $S_k \coloneq S^{\M}_{\mathrm{rel}}(\om_1, \om_2) + 1/k$. By \hyperref[lemma:Hockeystick01]{Lemma~\ref*{lemma:Hockeystick01}} it holds that $\lim_{n \to \infty} E^{\M\tp{n}}_{\mathe^{n S_k}}\left( \om_1\tp{n}, \om_2\tp{n} \right) = 0$ for every $k \in \Nl$. Therefore, for each $k$ there exists $N_k$ such that $E^{\M\tp{n}}_{\mathe^{n S_k}}\left( \om_1\tp{n}, \om_2\tp{n} \right) \leq 1/k$ for all $n \geq N_k$. For $k = 1$ the condition is always fulfilled by normalisation of the hockeystick divergences, and we choose $N_1 = 1$. Moreover, we may choose the sequence $(N_k)_{k \in \Nl}$ to be strictly increasing. For each $n \in \Nl$, let $a_n = S_k$ whenever $N_k \leq n < N_{k+1}$. Since $(N_k)_{k \in \Nl}$ is strictly increasing, we obtain $\lim_{n \to \infty} a_n = \lim_{k \to \infty} S_k = S^{\M}_{\mathrm{rel}}(\om_1, \om_2)$. Moreover, by construction we have
\begin{align}
\delta_n \coloneq E^{\M\tp{n}}_{\mathe^{n a_n}}\left( \om_1\tp{n}, \om_2\tp{n} \right) \leq \frac{1}{k}
\end{align}
whenever $N_k \leq n < N_{k+1}$, and $\lim_{n \to \infty} \delta_n = 0$. \hyperref[lemma:FunctionalBoundedHockeystick]{Lemma~\ref*{lemma:FunctionalBoundedHockeystick}} applied to $\M\tp{n}$, $\om_1\tp{n}$ and $\psi = \mathe^{n a_n} \om_2\tp{n}$ (with $\psi(\1) = \mathe^{n a_n} \geq 1$) yields a normal state $\widetilde{\om}_{1,(n)}$ with
\begin{align}
\widetilde{\om}_{1,(n)} \leq \mathe^{n a_n} \om_2\tp{n} \,, \quad \norm{ \widetilde{\om}_{1,(n)} - \om_1\tp{n} } \leq 2 \sqrt{\delta_n} + \delta_n \,.
\end{align}
Hence $D^{\M\tp{n}}_{\max}\left( \widetilde{\om}_{1,(n)}, \om_2\tp{n} \right) \leq n a_n$ is finite for each $n \in \Nl$, and it follows that
\begin{align}
\frac{1}{n} D^{\M\tp{n}}_{\max}\left( \widetilde{\om}_{1,(n)}, \om_2\tp{n} \right) \leq \frac{1}{n} \ln \mathe^{n a_n} = a_n \,.
\end{align}
Finally, by taking the limit superior as $n \to \infty$ we obtain the conclusion.
\end{proof}

With these, we define the reverse tests, which are a quite straightforward adaptation of Matsumoto's asymptotic reverse tests~\cite[Sec.~5.1]{Matsumoto:2010} to general von Neumann algebras.
\begin{proposition}[Asymptotic binary reverse tests]
\label{prop:ReverseTest}
Let $\M$ be a von Neumann algebra, and $\om_1,\om_2 \in \Sn(\M)$ two normal states on $\M$ with finite relative entropy $S^{\M}_{\mathrm{rel}}(\om_1, \om_2) < \infty$. For all $n \in \Nl$, there exist states $q_{1,n} = (1,0), q_{2,n}$ on $\Cl^2$ with $\lim_{n \to \infty} q_{2,n} = (0,1)$ and normal unital completely positive maps $T_n \colon \M\tp{n} \to \Cl^2$ such that
\begin{align}
q_{2,n} \circ T_n = \om_2\tp{n} \,, \quad \lim_{n \to \infty} \norm{ q_{1,n} \circ T_n - \om_1\tp{n} } = 0 \,, \quad \limsup_{n \to \infty} \frac{1}{n} S^{\Cl^2}_\mathrm{rel}(q_{1,n}, q_{2,n}) \leq S^{\M}_{\mathrm{rel}}(\om_1, \om_2) \,.
\end{align}
\end{proposition}
\begin{proof}
By \hyperref[prop:DmaxApproximation]{Proposition~\ref*{prop:DmaxApproximation}}, there exist normal states $\widetilde{\om}_{1,(n)} \in \Sn(\M\tp{n})$ such that
\begin{align}
\lim_{n \to \infty} \norm{ \widetilde{\om}_{1,(n)} - \om_1\tp{n} } = 0 \,, \quad \limsup_{n \to \infty} \frac{1}{n} D^{\M\tp{n}}_{\max}\left( \widetilde{\om}_{1,(n)}, \om_2\tp{n} \right) \leq S^{\M}_{\mathrm{rel}}(\om_1, \om_2) \,,
\end{align}
and $D^{\M\tp{n}}_{\max}\left( \widetilde{\om}_{1,(n)}, \om_2\tp{n} \right)$ is finite for each $n \in \Nl$. We define
\begin{align}
t_n \coloneq \exp\left[ - D^{\M\tp{n}}_{\max}\left( \widetilde{\om}_{1,(n)}, \om_2\tp{n} \right) - \sqrt{n} \right] \in (0,1) \,,
\end{align}
where $t_n \in (0,1)$ follows from the fact that the max-relative entropy is nonnegative, and the functional
\begin{align}
\widetilde{\om}_{2,(n)} \coloneq \frac{\om_2\tp{n} - t_n \, \widetilde{\om}_{1,(n)}}{1 - t_n} \,,
\end{align}
which is easily checked to be a state, using that the max-relative entropy $D^{\M\tp{n}}_{\max}$ is non-negative.

The maps $T_n$ and the states $q_{1,n}$ and $q_{2,n}$ are then defined by
\begin{align}
T_n(x) \coloneq ( \widetilde{\om}_{1,(n)}(x), \widetilde{\om}_{2,(n)}(x) ) \,, \quad q_{1,n} = (1,0) \,, \quad q_{2,n} = (t_n,1-t_n) \,.
\end{align}
Since $\limsup_{n \to \infty} t_n \leq \lim_{n \to \infty} \mathe^{-\sqrt{n}} = 0$, we have $\lim_{n \to \infty} q_{2,n} = (0,1)$. $T_n$ is clearly unital and positive, and since $\Cl^2$ is commutative it is also completely positive. Furthermore, we have
\begin{align}
q_{2,n} \circ T_n = t_n \widetilde{\om}_{1,(n)} + (1-t_n) \widetilde{\om}_{2,(n)} = \om_2\tp{n} \,,
\end{align}
such that the second state is recovered exactly, and the asymptotic recovery of the first state follows from $\limsup_{n \to \infty} \norm{ q_{1,n} \circ T_n - \om_1\tp{n} } = \limsup_{n \to \infty} \norm{ \widetilde{\om}_{1,(n)} - \om_1\tp{n} } = 0$. Finally, we have as required
\begin{align}
\limsup_{n \to \infty} \frac{1}{n} S^{\Cl^2}_\mathrm{rel}(q_{1,n}, q_{2,n}) = \limsup_{n \to \infty} \frac{- \ln t_n}{n} = \limsup_{n \to \infty} \frac{D^{\M\tp{n}}_{\max}\left( \widetilde{\om}_{1,(n)}, \om_2\tp{n} \right) + \sqrt{n}}{n} \leq S^{\M}_{\mathrm{rel}}(\om_1, \om_2) \,.
\end{align}
\end{proof}

The first step in the proof of \hyperref[thm:RelativeEntropyCharacterization]{Theorem~\ref*{thm:RelativeEntropyCharacterization}} is then an expression for $D^{\Cl^2}$ for more states than the single one in the normalisation condition.
\begin{lemma}[Binary determination of the logarithm]
\label{lemma:RelativeEntropyBinary}
With the assumptions of \hyperref[thm:RelativeEntropyCharacterization]{Theorem~\ref*{thm:RelativeEntropyCharacterization}}, for $t \in (0,1]$ it holds that
\begin{align}
D^{\Cl^2}\left( (1,0), (t,1-t) \right) = - \ln t = S^{\Cl^2}_\mathrm{rel}\left( (1,0), (t,1-t) \right) \,.
\end{align}
\end{lemma}
\begin{proof}
Define $q_t \coloneq (t,1-t)$ and $f(t) \coloneq D^{\Cl^2}(q_1, q_t)$. For $0 < s \leq t < 1$, the map $T \colon \Cl^2 \to \Cl^2$ with
\begin{align}
T(x) \coloneq \left( q_1(x), \frac{q_t(x) - s q_1(x)}{1-s} \right)
\end{align}
is unital, completely positive, and satisfies $q_s \circ T = q_t$ and $q_1 \circ T = q_1$. Hence, by the DPI property, $f$ is nonincreasing. Similarly, the maps $T_n \colon (\Cl^2)\tp{n} \to \Cl^2$ and $U_n \colon \Cl^2 \to (\Cl^2)\tp{n}$ defined by
\begin{align}
T_n(x) \coloneq \left( q_1\tp{n}(x), \frac{q_t\tp{n}(x) - t^n q_1\tp{n}(x)}{1-t^n} \right) \,, \quad U_n(x) \coloneq (x_1,x_2,\ldots,x_2)
\end{align}
are unital and completely positive, and two applications of the DPI property yield
\begin{align}
D^{(\Cl^2)\tp{n}}\left( q_1\tp{n}, q_t\tp{n} \right) = f(t^n) \,.
\end{align}
Using the ATPS and APSA properties, the second with $\om_{1,(n)} = q_1\tp{n}$, it follows that $f(t) = \liminf_{n \to \infty} f(t^n)/n$. Since $f$ is nonincreasing, restricting to multiples of a fixed integer $m$ preserves the limit inferior, and we also obtain $f(t^m) = \liminf_{n \to \infty} f(t^{mn})/n = m f(t)$. Using the normalisation condition, it follows that
\begin{align}
f(2^{-m/k}) = \frac{m}{k} \ln 2 = - \ln 2^{-m/k} \,, \quad m,k \in \Nl \,,
\end{align}
and we obtain the conclusion for $t \in (0,1)$ by monotonicity and density of the rational numbers. The case $t = 1$ follows because $f$ is positive, nonincreasing and satisfies $\lim_{t \to 1} f(t) = 0$.
\end{proof}

With all these preparations, we can finally prove the characterisation of relative entropy.
\begin{proof}[Proof of {\hyperref[thm:RelativeEntropyCharacterization]{Theorem~\ref*{thm:RelativeEntropyCharacterization}}}]
We first show that $D^\M(\om_1, \om_2) \geq S^{\M}_{\mathrm{rel}}(\om_1, \om_2)$. If $S^{\M}_{\mathrm{rel}}(\om_1, \om_2) = 0$, there is nothing to show, so assume $S^{\M}_{\mathrm{rel}}(\om_1, \om_2) > 0$, and let $r \in \left( 0, S^{\M}_{\mathrm{rel}}(\om_1, \om_2) \right)$. By \hyperref[lemma:ProjectionExistence]{Lemma~\ref*{lemma:ProjectionExistence}}, there exist projections $p_n$ with $\lim_{n \to \infty} \om_1\tp{n}(p_n) = 1$ and $\om_2\tp{n}(p_n) \leq \mathe^{- n r}$ for sufficiently large $n$. For the finitely many remaining small $n$, set $p_n = 0$, such that $\om_2\tp{n}(p_n) \leq \mathe^{- n r}$ holds for all $n$.

We then define $q_0\coloneq(1,0)$ and $q_r \coloneq (\mathe^{-r}, 1 - \mathe^{-r})$ for $r>0$, using this exponential parametrisation throughout the present proof, and
\begin{align}
\tau_n \coloneq \frac{q_r\tp{n} - \om_2\tp{n}(p_n) q_0\tp{n}}{1 - \om_2\tp{n}(p_n)} \,,
\end{align}
which due to $q_r\tp{n} \geq \mathe^{-n r} q_0\tp{n}$ is a permutation-invariant state on $(\Cl^2)\tp{n}$. The map $T_n \colon (\Cl^2)\tp{n} \to \M\tp{n}$ defined by $T_n(x) = q_0\tp{n}(x) p_n + \tau_n(x) (\1-p_n)$ is normal, unital and completely positive, and satisfies $\om_2\tp{n} \circ T_n = q_r\tp{n}$. On the other hand, we have
\begin{align}
\norm{ \om_1\tp{n} \circ T_n - q_0\tp{n} } &= \norm{ \om_1\tp{n}(p_n) q_0\tp{n} + \om_1\tp{n}(\1-p_n) \tau_n - q_0\tp{n} } \\
&= \om_1\tp{n}(\1-p_n) \norm{ - q_0\tp{n} + \tau_n } \leq 2 \om_1\tp{n}(\1-p_n)
\end{align}
and thus $\lim_{n \to \infty} \norm{ \om_1\tp{n} \circ T_n - q_0\tp{n} } = 0$.

Using the ATPS, DPI and APSA properties and \hyperref[lemma:RelativeEntropyBinary]{Lemma~\ref*{lemma:RelativeEntropyBinary}} in the last equality, it then follows that
\begin{align}
D^\M(\om_1, \om_2) &\geq \liminf_{n \to \infty} \frac{1}{n} D^{\M\tp{n}}\left( \om_1\tp{n}, \om_2\tp{n} \right) \nonumber\\
&\geq \liminf_{n \to \infty} \frac{1}{n} D^{(\Cl^2)\tp{n}}\left( \om_1\tp{n} \circ T_n, \om_2\tp{n} \circ T_n \right) \geq D^{\Cl^2}(q_0, q_r) = r \,,
\end{align}
and since $r \in \left( 0, S^{\M}_{\mathrm{rel}}(\om_1, \om_2) \right)$ was arbitrary, this shows the lower bound.

The reverse inequality $D^\M(\om_1, \om_2) \leq S^{\M}_{\mathrm{rel}}(\om_1, \om_2)$ is thus only needed if the relative entropy is finite. In this case, by \hyperref[prop:ReverseTest]{Prop.~\ref*{prop:ReverseTest}} there exist states $q_{1,n} = (1,0), q_{2,n}$ on $\Cl^2$ and normal unital completely positive maps $T_n \colon \M\tp{n} \to \Cl^2$ such that
\begin{align}
q_{2,n} \circ T_n = \om_2\tp{n} \,, \quad \lim_{n \to \infty} \norm{ q_{1,n} \circ T_n - \om_1\tp{n} } = 0 \,, \quad \limsup_{n \to \infty} \frac{1}{n} S^{\Cl^2}_\mathrm{rel}(q_{1,n}, q_{2,n}) \leq S^{\M}_{\mathrm{rel}}(\om_1, \om_2) \,.
\end{align}
Using the APSA and DPI properties and \hyperref[lemma:RelativeEntropyBinary]{Lemma~\ref*{lemma:RelativeEntropyBinary}}, we obtain
\begin{align}
D^\M(\om_1, \om_2) &\leq \liminf_{n \to \infty} \frac{1}{n} D^{\M\tp{n}}\left( q_{1,n} \circ T_n, q_{2,n} \circ T_n \right) \leq \liminf_{n \to \infty} \frac{1}{n} D^{\Cl^2}\left( q_{1,n}, q_{2,n} \right) \\
&= \liminf_{n \to \infty} \frac{1}{n} S^{\Cl^2}_\mathrm{rel}\left( q_{1,n}, q_{2,n} \right) \leq S^{\M}_{\mathrm{rel}}(\om_1, \om_2) \,,
\end{align}
and thus the conclusion.
\end{proof}

\medskip

Finally, let us show that the list of conditions in \hyperref[thm:RelativeEntropyCharacterization]{Theorem~\ref*{thm:RelativeEntropyCharacterization}} is minimal.
\begin{proposition}[Minimality of characterising axioms]
\label{prop:MinimalityOfAxioms}
Consider the setting of \hyperref[thm:RelativeEntropyCharacterization]{Theorem~\ref*{thm:RelativeEntropyCharacterization}}. The following functionals satisfy all but one of the given conditions:
\begin{enumerate}
\item\label{item:MinimalityViolatingDPI} $D^\M(\om_1, \om_2) = S^{\mathcal{Z}(\M)}_\mathrm{rel}\left( \om_1 \rvert_{\mathcal{Z}(\M)}, \om_2 \rvert_{\mathcal{Z}(\M)} \right)$ with the centre $\mathcal{Z}(\M) = \M \cap \M'$ of $\M$ satisfies the ATPS, APSA and normalisation properties, but violates the DPI property.
\item\label{item:MinimalityViolatingATPS} $D^\M(\om_1, \om_2) = \left[ S^{\M}_{\mathrm{rel}}( \om_1, \om_2 ) \right]^2/\ln 2$ satisfies the DPI, APSA and normalisation properties, but violates the ATPS property.
\item\label{item:MinimalityViolatingAPSA} $D^\M(\om_1, \om_2) = \norm{ \om_1 - \om_2 }_{\M\sth} \ln 2$ satisfies the DPI, ATPS and normalisation properties, but violates the APSA property.
\item\label{item:MinimalityViolatingN} The constant functional $D^\M(\om_1, \om_2) = 0$ satisfies the DPI, APSA and ATPS properties, but violates the normalisation.
\end{enumerate}
\end{proposition}
\begin{proof}
For \hyperref[item:MinimalityViolatingDPI]{Part~\ref*{item:MinimalityViolatingDPI}}, the ATPS, APSA and normalisation properties follow directly from the corresponding properties of the relative entropy, using that $\mathcal{Z}\left( \M\tp{n} \right) = \mathcal{Z}(\M)\tp{n}$, that restriction to the centre is contractive for the predual norm, and that $\Cl^2$ is Abelian and equal to its centre. For DPI, consider the canonical embedding into diagonal matrices $T \colon \Cl^2 \to M_2(\Cl)$, and choose the normal states $\om_1, \om_2 \in \Sn(M_2(\Cl))$ with densities $h_1 = \left( \begin{smallmatrix} 1 & 0 \\ 0 & 0 \end{smallmatrix} \right)$ and $h_2 = \left( \begin{smallmatrix} 1/2 & 0 \\ 0 & 1/2 \end{smallmatrix} \right)$. The restrictions of both states to the centre $\mathcal{Z}( M_2(\Cl) ) = \Cl \1$ coincide. Hence we have $D^{M_2(\Cl)}(\om_1, \om_2) = 0 < \ln 2 = D^{\Cl^2}(\om_1 \circ T, \om_2 \circ T)$, and the DPI property is violated.

For \hyperref[item:MinimalityViolatingATPS]{Part~\ref*{item:MinimalityViolatingATPS}}, the DPI property follows because the relative entropy satisfies it and the function $x \mapsto x^2/\ln 2$ is monotonically increasing on $[0,\infty]$. The APSA property also follows from the one for relative entropy, and the normalisation is fulfilled by construction. However, for normal states $\om_1, \om_2$ with $S^{\M}_{\mathrm{rel}}(\om_1, \om_2) \in (0,\infty)$, using the tensor-power additivity of relative entropy we obtain $\liminf_{n \to \infty} \frac{1}{n} D^{\M\tp{n}}\left( \om_1\tp{n}, \om_2\tp{n} \right) = \liminf_{n \to \infty} \frac{n}{\ln 2} \left[ S^{\M}_{\mathrm{rel}}(\om_1, \om_2) \right]^2 = + \infty > D^\M(\om_1, \om_2)$, and the ATPS property is violated.

For \hyperref[item:MinimalityViolatingAPSA]{Part~\ref*{item:MinimalityViolatingAPSA}}, the DPI property follows because every unital completely positive map is contractive for the predual norm. The ATPS property is satisfied because the norm distance between two states is bounded by 2, and normalisation holds by construction. On the other hand, for any two distinct normal states $\om_1 \neq \om_2$, choosing $\om_{1,(n)} = \om_1\tp{n}$ shows that $\liminf_{n \to \infty} \frac{1}{n} D^{\M\tp{n}}\left( \om_{1,(n)}, \om_2\tp{n} \right) \leq \liminf_{n \to \infty} \frac{2 \ln 2}{n} = 0 < D^\M(\om_1, \om_2)$, and the APSA property is violated.

Finally, \hyperref[item:MinimalityViolatingN]{Part~\ref*{item:MinimalityViolatingN}} is obvious.
\end{proof}

\appendix

\section{Proof of \texorpdfstring{\hyperref[theorem:GeometricBijections]{Theorem~\ref*{theorem:GeometricBijections}}}{Theorem~\ref{theorem:GeometricBijections}}}\label{appendix:GeometricBijectionsProof}

\begin{proof}
\ref{item:RegionSupportHomeomorphism} We first show that for any $C\in\CC$, the function $E_C(t)\coloneq \max_{(x,y)\in C}(x-ty)$ lies in~$\CE$ \eqref{eq:HockeyStickSpace}: Using that $C\subseteq[0,1]^2$, we see $E_C(t)\leq1$, and using $(0,0),(1,1)\in C$, we see $E_C(t)\geq(1-t)_+$. As a supremum of convex (affine) functions, $E_C$ is convex, and the triangle inequality gives $|E_C(t)-E_C(s)|\leq|t-s|$, implying continuity of $E_C$. Thus $E_C\in\CE$, i.e. $\phi_1 \colon \CC\to\CE$ is well-defined.

We next show that for any $E\in\CE$, the measure $\mu_E$ \eqref{eq:DefmuE} is well-defined and lies in $\CP$. Convexity and the upper bound $E\leq1$ imply that
$E$ is nonincreasing. Since $E(0)=1$ and $E(t)\geq1-t$, its right
derivative satisfies
\begin{align}
 -1\leq E'_+(t)\leq0,\qquad
 E'_+(t)\to0\quad\text{as }t\to\infty.
 \label{eq:SupportDerivativeBoundsInBijectionProof}
\end{align}
Here existence, monotonicity and right continuity of $E'_+$ follow
from convexity. The limit must be zero because $E$ is bounded below.
The derivative bounds also show that $E$ is $1$-Lipschitz.
Consequently, $t\mapsto1+E'_+(t)$ is the distribution function of
a unique Borel probability measure $\mu_E$ on $[0,\infty)$,
including the atom $\mu_E(\{0\})=1+E'_+(0)$. Using the layer cake representation and absolute continuity of $E$, the first moment of this measure is
\begin{align}
 m_1(\mu_E)
 &=\int_0^\infty\mu_E((t,\infty))\dd t
   =-\int_0^\infty E'_+(t)\dd t
   =1-\lim_{t\to\infty}E(t)\leq1,
 \label{eq:FirstMomentFromSupportCurveInBijectionProof}\\
 E(t)
 &=1-\int_{[0,\infty)}\min\{r,t\}\dd\mu_E(r)
 =
 m_1^\perp(\mu_E)+\int_{[0,\infty)}(r-t)_+\dd\mu_E(r).
 \label{eq:SupportCurveFromTruncatedMomentsInBijectionProof}
\end{align}
The first line shows $\mu_E\in\CP$, i.e. $\phi_2 \colon \CE\to\CP$ is well-defined, and the second line can be read as a definition of $E=E_\mu$ if $\mu_E$ is replaced by $\mu\in\CP$ on the right hand side. This function $E$ is then bounded above by $1$, convex (it is an integral of convex functions) and $1$-Lipschitz (because the positive part function is $1$-Lipschitz). Furthermore, the inequality
$\int_{[0,\infty)}\min\{r,t\}\dd\mu\leq\min\{1,t\}$ shows $E_\mu(t)\geq(1-t)_+$, i.e. $E_\mu\in\CE$. By dominated convergence, one checks $E'_{\mu,+}(t)=-\mu((t,\infty))$. Hence
$\mu_{E_\mu}=\mu$, and we conclude that the maps $\phi_2:E\mapsto \mu_E$ and $\mu\mapsto E_\mu$ are inverses of each other. Formula
\eqref{eq:SupportCurveFromTruncatedMomentsInBijectionProof} also proves that $\phi_2$ is affine.

Next consider $C_\mu$ as specified in the theorem. The order interval
$\{f\in L^\infty(\mu):0\leq f\leq1\}$ of $L^\infty(\mu)$ is weak* compact by Banach--Alaoglu, and since $1,\id\in L^1(\mu)$, the map
$(a,f)\mapsto(m_1^\perp(\mu)a+I_\mu(tf),I_\mu(f))$ is continuous
from the product of the order interval with $[0,1]$ into $\Rl^2$. Its image $C_\mu$ is therefore compact and convex, lies in $[0,1]^2$, and contains
$(0,0)$. Replacing $(a,f)$ by $(1-a,1-f)$ proves that $C$ is centrally symmetric, i.e. $C_\mu\in\CC$. Thus $\phi_3:\mu\mapsto C_\mu$ is a well-defined map $\CP\to\CC$.

The support curve of $C_\mu$ is
\begin{align}
 E_{C_\mu}(t)
 &=
 \max_{0\leq a\leq1,0\leq f\leq 1}\bigg(m_1^\perp(\mu) a+I_\mu(\id f)-t
                I_\mu(f)\bigg)
                \\
 &=m_1^\perp(\mu)+\int_{[0,\infty)}(r-t)_+\dd\mu(r),
 \label{eq:SupportCurveOfCanonicalRegionInBijectionProof}
\end{align}
because the maximum is attained by the function
$f(r)=\chi_{\{r>t\}}(r)$. This coincides with $E_\mu(t)$ \eqref{eq:SupportCurveFromTruncatedMomentsInBijectionProof}, and we conclude $\phi_1\circ\phi_3=\phi_2^{-1}$; in particular $\phi_1$ is surjective.

To show that $\phi_1$ is injective, recall that $E_C$ determines the support function values $h_C(u,v)$ for $u>0$, $v\leq0$
through $h_C(u,v)=uE_C(-\frac vu)$. The central symmetry of $C$ implies
$h_C(u,v)=u+v+h_C(-u,-v)$, and on the two remaining quadrants we have
$h_C(u,v)=u+v$ for $u,v\geq0$, and $h_C(u,v)=0$ for $u,v\leq0$.
Thus $E_C$ determines all values of the support function of $C$, and therefore $C$ is fixed by \eqref{eq:CFromSupportFunction}. This shows that $\phi_1,\phi_2,\phi_3$ are bijections satisfying $\phi_3\circ\phi_2\circ\phi_1=\id_\CC$.

The affinity of $\phi_1$ is well-known in convex geometry, but can also be checked directly: For $0\leq\la\leq1$, $C_0,C_1\in\CC$, we have
\begin{align*}
 E_{\la C_1+(1-\la)C_0}(t)
 &=\max_{\substack{(x_1,y_1)\in C_1\\(x_0,y_0)\in C_0}}
   \big\{\la(x_1-ty_1)+(1-\la)(x_0-ty_0)\big\}\\
 &=\la E_{C_1}(t)+(1-\la)E_{C_0}(t).
\end{align*}
As $\phi_2$ was already shown to be affine, this implies that $\phi_1,\phi_2,\phi_3$ are
affine.

We next prove that these bijections are homeomorphisms for the stated
topologies. For $C,D\in\CC$, the support-function estimate
$|h_C(u,v)-h_D(u,v)|\leq\sqrt{u^2+v^2}\,\distH(C,D)$ gives, for every $T>0$,
\begin{align}
 \sup_{0\leq t\leq T}|E_C(t)-E_D(t)|
 &\leq\sqrt{1+T^2}\,\distH(C,D).
 \label{eq:SupportCurveHausdorffContinuityInBijectionProof}
\end{align}
Thus $\phi_1$ is continuous. Since $\CC$ is compact and the compact-open
topology on $\CE$ is Hausdorff, the continuous bijection $\phi_1$ is a
homeomorphism. In particular, $\CE$ is compact.

To prove continuity of $\phi_2$, let $E_\alpha\to E$ uniformly on compact
sets. For every
$\varphi\in C_c^2([0,\infty))$, Fubini's theorem and integration by parts yield
\begin{align}
 \int_{[0,\infty)}\varphi(r)\dd\mu_E(r)
 &=-\int_0^\infty\varphi'(t)\big(1+E'_+(t)\big)\dd t
   =\varphi(0)+\varphi'(0)
   +\int_0^\infty\varphi''(t)E(t)\dd t.
 \label{eq:SmoothMeasureTestsInBijectionProof}
\end{align}
Here the first equality follows from
$\varphi(r)=-\int_r^\infty\varphi'(t)\dd t$ and the second uses $E(0)=1$
and absolute continuity of $E$. Hence
$\int\varphi\dd\mu_{E_\alpha}\to\int\varphi\dd\mu_E$.
Uniform approximation by functions in $C_c^2([0,\infty))$ extends this
convergence to every $\varphi\in C_c([0,\infty))$. Moreover, their first-moment bounds give
\begin{align*}
 \mu_{E_\alpha}((R,\infty)),\ \mu_E((R,\infty))\leq R^{-1},\qquad R>0.
\end{align*}
For $f\in C_b([0,\infty))$, choose $\chi_R\in C_c([0,\infty))$ with
$0\leq\chi_R\leq1$ and $\chi_R=1$ on $[0,R]$. The integrals of
$f\chi_R$ converge, whereas $|\int f(1-\chi_R)\dd\mu_{E_\alpha}|$ and $|\int f(1-\chi_R)\dd\mu_E|$ are bounded by $\frac{\|f\|_\infty}{R}$. Letting first $\alpha$ tend to its limit and then $R\to\infty$ proves
$\mu_\alpha\to\mu$ weakly.

Thus $\phi_2$ is continuous, and it is a
homeomorphism because $\CE$ is compact and the weak topology on~$\CP$
is Hausdorff. This implies that $\phi_1,\phi_2,\phi_3$ are homeomorphisms. In particular, $\CP$ is compact as well.

\medskip

\ref{item:ExtremeMeasuresAndSupportCurves} We determine $\ext\CP$ directly. Every $\delta_r$ with $0\leq r\leq1$
is extreme, since a convex decomposition of a point mass into
probability measures is necessarily trivial.
If $\mu\in\CP$ is not a point mass and its first moment $m_1(\mu)$ is strictly less than $1$, choose disjoint
Borel sets $A,B$ with positive $\mu$-measure and set
$h=\frac{\chi_A}{\mu(A)}-\frac{\chi_B}{\mu(B)}$.
Then $h$ is bounded, nonzero, and has integral zero. For sufficiently
small $\eps>0$, the distinct measures
$\mu_\pm=(1\pm\eps h)\mu$ are positive, have total mass one,
and still have first moment at most one. Thus
$\mu=\frac12(\mu_++\mu_-)$ is not extreme.

Suppose next that $m_1(\mu)=1$ and that $\supp\mu$ contains more than two points. Then there exist three disjoint Borel sets $A_1,A_2,A_3$
of positive measure, and real coefficients $c_1,c_2,c_3$,
not all zero, such that
\begin{align}
 \sum_{j=1}^3c_j\mu(A_j)=0,\qquad
 \sum_{j=1}^3c_j\int_{A_j}r\dd\mu(r)=0.
 \label{eq:MomentPreservingPerturbationInBijectionProof}
\end{align}
For $h\coloneq \sum_{j=1}^3c_j\chi_{A_j}$ and sufficiently small
$\eps>0$, the measures $(1\pm\eps h)\mu$ are
distinct probability measures with first moment one. As their average is $\mu$, we again see that $\mu$ is not extreme in this case.
The only remaining candidates for extreme points are convex combinations of two Dirac measures $\delta_a$, $\delta_b$, $a<b$. As the first moment is bounded by $1$, we need $0\leq a<1<b$, and the two weights are uniquely determined by the mass and first-moment constraints. Thus these candidates are precisely the measures $\nu_{a,b}$ defined in \eqref{eq:ExtremeTwoPointSlopeMeasure}. Conversely, in any convex decomposition of $\nu_{a,b}$ into
members of $\CP$, both measures must be supported on $\{a,b\}$.
Their means are at most one and average to one, so both means
equal one. Uniqueness of the weights then makes the decomposition
trivial. This proves the asserted description of $\ext\CP$.

As $\phi_3$ is an affine bijection, the extreme points of $\CC=\phi_3(\CP)$ follow from the formula for $C_\mu$ in part~\ref{item:RegionSupportHomeomorphism} as
\begin{align}
 C_{\delta_r}&=P_{(1-r,0)},\qquad 0\leq r\leq1,\nonumber\\
 C_{\nu_{a,b}}&=P_{v_{a,b}},\qquad
 v_{a,b}\coloneq \left(\frac{b(1-a)}{b-a},\frac{1-a}{b-a}\right).
 \label{eq:ExtremeMeasureParallelogramsInBijectionProof}
\end{align}
These are precisely all the $P_v$ with $v\in[0,1]^2$. The compactness of $\ext\CC$ follows by realising that $\ext\CC$ is the image of the compact unit square under the map $[0,1]^2\to\CC$, $v\mapsto P_v$, which is continuous because $\distH(P_v,P_w) \leq 2 \norm{v-w}$.

\medskip

\ref{item:SupportCurveOrderIsomorphism}
If $C\subseteq C'$, then $E_C\leq E_{C'}$ by definition of the support curve. As in part~\ref{item:RegionSupportHomeomorphism}, the symmetry of the region $C$ implies that $E_C\leq E_{C'}$ gives an inequality for the whole support functions, $h_C\leq h_{C'}$. This yields $C\subseteq C'$ by
\eqref{eq:CFromSupportFunction}.

The definition \eqref{eq:HockeyStickSpace} of $\CE$ implies that $t\mapsto(1-t)_+$ and $t\mapsto1$ are its minimal and maximal elements, respectively. The pointwise supremum of a nonempty family in $\CE$ is convex and lies between $(1-t)_+$ and $1$. These bounds also give continuity at zero, hence the supremum belongs to $\CE$ and is the join. The pointwise
infimum has $(1-t)_+$ as a convex minorant. The supremum of all its convex minorants is convex, lies between $(1-t)_+$ and $1$, and is still a minorant. It therefore belongs to $\CE$ and is the meet.
\end{proof}

We refer to \cite[Chapter~3]{Strasser:1985}, \cite[Chapter~10]{Torgersen:1991}, \cite[Section~4, Corollary~3 and Propositions~3 and~5]{GushchinBorzykh:2017} for closely related results in the literature.

As the topology on $\CC$ is metric, so are the topologies on $\CE$ and $\CP$. One can check that the metrics on these spaces that make the above homeomorphisms isometries are
\begin{align*}
 d_{\CE}(E,F)
 &\coloneq \sup_{t\geq0}\frac{\abs{E(t)-F(t)}}{\sqrt{1+t^2}},\\
 d_{\CP}(\mu,\nu)
 &\coloneq \sup_{t\geq0}\frac{1}{\sqrt{1+t^2}}
   \left|\int_{[0,\infty)}\min\{r,t\}\dd\mu(r)
         -\int_{[0,\infty)}\min\{r,t\}\dd\nu(r)\right|.
\end{align*}

\section{Proof of Proposition~\ref{prop:ContinuousAffineFunctionals}}
\label{appendix:AffineFunctionalsProof}

\begin{proof}
\ref{item:ContinuousAffineRegionRepresentation}
Let $g\in\CG$. Since $g$ is continuous and $g(r)/r$ vanishes as $r \to \infty$, there exists $c > 0$ such that $|g(r)| \leq c + r$. Because $\mu \in \CP$ is a probability measure whose first moment $m_1(\mu)$ is bounded by 1, the integral \eqref{eq:ContinuousAffineIntegral} is finite, and it is clear that $F_g$ is affine.

If $g$ is bounded, $F_g$ is continuous by definition of the (weak) topology on $\CP$. For unbounded $g\in\CG$, let $\eps>0$ and choose $R>0$ such that $|g(r)|\leq\eps r$ for $r\geq R$. Choose any bounded continuous function $\chi_R \colon \Rl_+\to[0,1]$ that is equal to one on $[0,R]$ and equal to zero on $[R+1,\infty)$, and compute
\begin{align*}
|F_g(\mu)-F_{\chi_R g}(\mu)| = \left| \int_{[0,\infty)} g(r) \dd\mu(r) - \int_{[0,\infty)} \chi_R(r) g(r)\dd\mu(r) \right| \leq \int_{(R,\infty)} \eps r \dd\mu(r) \leq \eps m_1(\mu) \leq \eps .
\end{align*}
Taking the supremum over all $\mu \in \CP$, we see that $F_g$ is a uniform limit of weakly continuous functions, and therefore weakly continuous.

Conversely, let $F \colon \CP\to\Rl$ be continuous and affine. We construct a function $g\in\CG$ such that $F = F_g$ by evaluating $F$ on suitable extremal measures, namely on $\delta_r$ for $r \in [0,1]$ and $\nu_{0,r}$ for $r \in (1,\infty)$, where $\nu_{a,b}$ is the measure defined in \hyperref[theorem:GeometricBijections]{Theorem~\ref*{theorem:GeometricBijections}}~\ref{item:ExtremeMeasuresAndSupportCurves}, equation~\eqref{eq:ExtremeTwoPointSlopeMeasure}. This yields the unique candidate function $g \colon \Rl_+ \to \Rl$ given by
\begin{align}
g(r) \coloneq \begin{cases} F(\delta_r) & r \in [0,1] , \\ r F(\nu_{0,r}) - (r-1) F(\delta_0) & r \in (1,\infty) . \end{cases}
\label{eq:RecoveryOfAffineIntegrand}
\end{align}
Since $F$ is continuous and $\nu_{0,r} = (r-1)/r \delta_0 + 1/r \delta_r$ converges weakly to $\delta_1$ as $r \downarrow 1$, $g$ is also continuous. Moreover, because $\nu_{0,r}$ converges weakly to $\delta_0$ as $r \to \infty$, we obtain $\lim_{r \to \infty} g(r)/r = 0$ and it follows that $g \in \CG$.

By construction, the continuous affine function $F - F_g$ vanishes on $\delta_r$ for $r \in [0,1]$, and on $\nu_{0,b}$ for $b > 1$. For $0 < a < 1 < b$, the identity $(b-a) \nu_{a,b} + (1-a)(b-1) \delta_0 = (b-1) \delta_a + (1-a) b \nu_{0,b}$ and affinity of $F - F_g$ also yield $(F - F_g)(\nu_{a,b}) = 0$, such that $F - F_g$ vanishes on $\ext\CP$. Since $\CP$ is compact and convex in the locally convex space of finite signed measures with the weak topology, the Krein--Milman theorem \cite[Thm.~3.23]{Rudin:1991} implies $F = F_g$ on all of $\CP$.

\ref{item:MonotoneAffineRegionRepresentation}
Since the diagonal $\Di = P_{(1/2,1/2)}$ is a (degenerate) parallelogram, $F(\Di)$ is finite. Using \hyperref[theorem:GeometricBijections]{Theorem~\ref*{theorem:GeometricBijections}}, we consider the functional $H \equiv F \circ \phi_1^{-1} - F(\Di)$ on $\CE$ instead of $F$. Then $H$ is affine, monotonous, i.e. increasing with respect to the order on $\CE$, lower semicontinuous and finite for $v\in(0,1)^2$ on the curves $E_{P_v}(t) = (v_1-t v_2)_+ + (1-v_1-t (1-v_2))_+$ corresponding to parallelograms. Moreover, since $\Di$ is the smallest element in $\CC$ with support curve $E_{\Di}(t) = (1-t)_+$, $H$ is nonnegative with $H((1-\cdot)_+) = 0$.

To show \eqref{eq:MonotoneAffineRegionSupportRepresentation}, we would like to apply the Riesz--Markov theorem, which however only applies to linear functionals. We thus first construct a suitable linear space. For this, consider for every $E \in \CE$ the support curves
\begin{align}
E_n(t) \coloneq \max\left\{ (1-t)_+, E(t) - \frac{1+t}{n} \right\} .
\end{align}
Since $(1-t)_+ \leq E(t) \leq 1$ and $E$ is convex, we see that $E_n(t) - (1-t)_+$ vanishes outside of a compact subset of $(0,\infty)$. Moreover, $E_n \uparrow E$ locally uniformly as $n \to \infty$. By monotonicity of $H$, we thus obtain $\lim_{n \to \infty} H(E_n) \leq H(E)$, and by lower semicontinuity $H(E) \leq \liminf_{n \to \infty} H(E_n)$, hence $H(E) = \lim_{n \to \infty} H(E_n)$ (including the case $H(E) = + \infty$). Using monotone convergence, it is therefore sufficient to show \eqref{eq:MonotoneAffineRegionSupportRepresentation}, or equivalently
\begin{align}
\label{eq:MonotoneAffineRegionProofMeasureRepresentation}
H(E) = \int_{(0,\infty)} \delta E(t) \dd\nu(t) , \quad \delta E(t) \coloneq E(t) - (1-t)_+ .
\end{align}
for $\delta E$ compactly supported in $(0,\infty)$. Since $(1-\cdot)_+$ is the smallest element in $\CE$, $\delta E$ is nonnegative, and moreover $1 \in \supp \delta E$ if it is not identically 0. Namely, suppose that $\delta E(1) = E(1) = 0$. Since $E(0) = 1$, convexity shows that $E(t) \leq 1-t$ for $t \in [0,1]$ and $E(t) = 0$ for $t \in (1,\infty)$. Hence $\delta E(t) = E(t) - (1-t)_+ = 0$ for all $t \in [0,\infty)$, and we obtain a contradiction.

We thus consider $\supp \delta E \subseteq [a,b]$ for some $0 < a < 1 < b < \infty$. Convexity of $E$ shows that it lies below the support curve corresponding to the extremal measure $\nu_{a,b}$~\eqref{eq:ExtremeTwoPointSlopeMeasure}, or equivalently the parallelogram $P_{v_{a,b}}$~\eqref{eq:ExtremeMeasureParallelogramsInBijectionProof}. Since $F$ is finite on parallelograms $P_v$ with $v\in(0,1)^2$, $H$ is finite on the corresponding support curve, and since $H$ is monotonically increasing, $H(E)$ is also finite. Moreover, because $H$ is affine and satisfies $H( (1-\cdot)_+ ) = 0$, the map $E - (1-\cdot)_+ \mapsto H(E)$ extends uniquely to a linear functional $L$ on the span of all such compactly supported perturbations $\delta E$. Namely, since these perturbations form a convex set containing zero, every element of their span can be written as $\la (E_1 - E_2)$ with $\la > 0$. While this decomposition is not unique, since $H$ is affine the value $L(\la (E_1 - E_2)) \coloneq \la ( H(E_1) - H(E_2) )$ is independent of the decomposition, hence well-defined and linear, and monotonicity of $H$ shows that $L$ is positive.

By the Hahn--Banach theorem for positive linear functionals~\cite[Theorem 2.3.7]{buehlersalamon2018}, we obtain a {positive linear} extension of $L$ to the space of compactly supported continuous functions $C_\mathrm{c}((0,\infty))$ if every such function is majorised by a function in the span of the compactly supported $\delta E$. The majorising function can be obtained as follows: for $h \in C_\mathrm{c}((0,\infty))$ with $\supp h \subset (a,b)$ for some $0 < a < 1 < b < \infty$, consider the support curve $E$ corresponding to the parallelogram $P_{v_{a,b}}$~\eqref{eq:ExtremeMeasureParallelogramsInBijectionProof}, which satisfies $E(t) > (1-t)_+$ on $(a,b)$ and $\supp \delta E \subseteq [a,b]$. Since $\supp h$ is compact, there exists $\la > 0$ such that $|h| \leq \la \delta E$, and the Hahn--Banach theorem applies. We can now apply the Riesz--Markov theorem to $L$, which gives a Radon measure $\nu$ such that $L(h) = \int_{(0,\infty)} h(t) \dd \nu(t)$ for every $h \in C_\mathrm{c}((0,\infty))$. Choosing $h = \delta E$, we obtain
\begin{align}
H(E) = L(\delta E) = \int_{(0,\infty)} \delta E(t) \dd\nu(t) = \int_{(0,\infty)} \left[ E(t) - (1-t)_+ \right] \dd\nu(t)
\end{align}
for every compactly supported $\delta E$. It remains to show uniqueness.

Suppose thus that $\nu_1$ and $\nu_2$ both represent $H$. For the support curve $E$ corresponding to the parallelogram $P_{v_{a,b}}$~\eqref{eq:ExtremeMeasureParallelogramsInBijectionProof} with $0 < a < 1 < b < \infty$, this gives
\begin{align}
\label{eq:MonotoneAffineRegionProofMeasureEquality}
(b-1) \int_{(0,1]} (t-a)_+ \dd(\nu_1-\nu_2)(t) + (1-a) \int_{(1,\infty)} (b-t)_+ \dd(\nu_1-\nu_2)(t) = 0 .
\end{align}
We now take two distributional derivatives with respect to $a$ and use that $\partial_a^2 (t-a)_+ = \delta_a(t)$. Since $a \in (0,1)$ was arbitrary, we obtain $(b-1) (\nu_1-\nu_2) \rvert_{(0,1)} = 0$, and since $b > 1$ it follows that $\nu_1$ and $\nu_2$ coincide on $(0,1)$. Analogously, taking two distributional derivatives with respect to $b$ shows that they coincide on $(1,\infty)$. Using this, \eqref{eq:MonotoneAffineRegionProofMeasureEquality} reduces to $(b-1) (1-a) (\nu_1-\nu_2)(\{1\}) = 0$, which, with the given restrictions on $a$ and $b$, also yields $\nu_1(\{1\}) = \nu_2(\{1\})$.

Conversely, for any positive Radon measure $\nu$ on $(0,\infty)$ the representation~\eqref{eq:MonotoneAffineRegionProofMeasureRepresentation} of $H$ is well-defined, affine and increasing, lower semicontinuous by Fatou's lemma, and finite on the support curves $E_{P_v}$ of parallelograms with $v\in(0,1)^2$ since $E_{P_v} - (1-\cdot)_+$ is compactly supported in $(0,\infty)$ and $\nu$ is locally finite.

To obtain the second representation~\eqref{eq:MonotoneAffineRegionSlopeRepresentation}, define
\begin{align}
f_\nu(r) = \int_{(0,1)} (t-r)_+ \dd\nu(t) + \int_{[1,\infty)} (r-t)_+ \dd\nu(t) ,
\label{eq:StateRegionAnchoredProfile}
\end{align}
which is nonnegative and convex in $r$ because the integrands are. Moreover, for every $r \in (0,\infty)$, the integrands vanish outside the compact interval with endpoints $r$ and $1$, and since $\nu$ is locally finite, it follows that $f_\nu$ is finite on $(0,\infty)$. The second distributional derivative of $f_\nu$ is the measure~$\nu$, and $f_\nu$ clearly vanishes at $r=1$ \cite{Dudley:1977}. The monotone convergence theorem shows that
\begin{align}
f_\nu(0) = \lim_{r \downarrow 0} f_\nu(r) = \int_{(0,1)} t \dd\nu(t), \quad (f_\nu)_\infty = \lim_{r \to \infty} \frac{f_\nu(r)}{r} = \nu([1,\infty)) ,
\end{align}
and both limits may be infinite.

Using the representation \eqref{eq:SupportCurveFromSlopeMeasure} of the support curve $E_C$ in terms of the slope measure $\mu_C$ and using the identities $\min \{r,t\} = t - (t-r)_+ = r - (r-t)_+$, we obtain
\begin{align}
E_C(t) = \begin{cases} 1-t + \int_{[0,\infty)} (t-r)_+ \dd\mu_C(r) & t \in [0,1) , \\ m_1^\perp(\mu_C) + \int_{[0,\infty)} (r-t)_+ \dd\mu_C(r) & t \in [1,\infty) .
\end{cases}
\end{align}
It follows that
\begin{align*}
H(E_C) &= \int_{(0,\infty)} \left[ E_C(t) - (1-t)_+ \right] \dd\nu(t) \\
&= \int_{(0,1)} \int_{[0,\infty)} (t-r)_+ \dd\mu_C(r) \dd\nu(t) + \int_{[1,\infty)} \left[ m_1^\perp(\mu_C) + \int_{[0,\infty)} (r-t)_+ \dd\mu_C(r) \right] \dd\nu(t) \\
&= \int_{[0,\infty)} \int_{(0,1)} (t-r)_+ \dd\nu(t) \dd\mu_C(r) + m_1^\perp(\mu_C) \int_{[1,\infty)} \dd\nu(t) + \int_{[0,\infty)} \int_{[1,\infty)} (r-t)_+ \dd\nu(t) \dd\mu_C(r) \\
&= \int_{[0,\infty)} f_\nu(r) \dd\mu_C(r) + m_1^\perp(\mu_C) (f_\nu)_\infty ,
\end{align*}
where we used Tonelli's theorem to interchange the integrations. If $m_1^\perp(\mu_C) = 0$, the last term vanishes even if $(f_\nu)_\infty = \infty$.

Clearly, any other convex function $f \colon (0,\infty) \to \Rl$ satisfying $f'' = \nu$ and $f(1) = 0$ differs from $f_\nu$ by a multiple of $r-1$, which gives the same representation for $H(E_C)$ on account of the fact that $\mu_C$ is a probability measure.
\end{proof}

\section*{Acknowledgements}
This work has been funded by the Deutsche Forschungsgemeinschaft (DFG, German Research Foundation) --- project no. 463380247 within the Heisenberg grant LE 2222/3-1 (``Quantenfelder und Operatoralgebren''), and project no. 574438490 (``Modular Hamiltonian and relative entropy in interacting quantum field theories'').

\subsection*{AI usage statement}

For the preparation of this manuscript, the OpenAI GPT-6 Astra and GPT-6.2 Sol LLMs were used for literature search, mathematical discussion, production of all figures, and proof checking. The entire manuscript was written by the authors.

\end{document}